\documentclass[trackchanges, twocolumn]{aastex701}
\usepackage{amsmath, amssymb, bm, multirow, booktabs}

\begin{document}

\title{The SNU-Penn Collaboration I: How Sensitive Are Reverberation-Mapping Lags to Continuum and Transfer-Function Assumptions?}

\correspondingauthor{Jong-Hak Woo}\email{jhwoo@snu.ac.kr}

\author[0000-0003-0334-8742]{Hyungsuk Tak}
\affiliation{Department of Statistics,  Pennsylvania State University, University Park, PA 16802, USA}
\affiliation{Department of Astronomy and Astrophysics,  Pennsylvania State University, University Park, PA 16802, USA}
\affiliation{Institute for Computational and Data Sciences,  Pennsylvania State University, University Park, PA 16802, USA}
\affiliation{The Research Institute of Basic Sciences, Seoul National University, Seoul 08826, Republic of Korea}
\email{tak@psu.edu}
\author[0000-0002-8055-5465]{Jong-Hak Woo}
\affiliation{Department of Physics and Astronomy, Seoul National University, Seoul 08826, Republic of Korea}
\affiliation{SNU Astronomy Research Center, Seoul National University, Seoul 08826, Republic of Korea}
\email{jhwoo@snu.ac.kr}
\author{Yasaman Homayouni}
\affiliation{Department of Astronomy and Astrophysics,  Pennsylvania State University, University Park, PA 16802, USA}
\email{yasaman.homayouni@gmail.com}
\author[orcid=0009-0009-5870-4266]{Sungho Jung}
\affiliation{Department of Physics and Astronomy, Seoul National University, Seoul 08826, Republic of Korea}
\email{eric2912@snu.ac.kr}
\author{Junhee Myong}
\affiliation{Department of Physics and Astronomy, Seoul National University, Seoul 08826, Republic of Korea}
\email{r136a136@gmail.com}

%\affiliation{Institute for Gravitation and the Cosmos, The Pennsylvania State University, University Park, PA 16802, USA}


% This file is a compiling replacement for the Abstract, geometry-method
% section, and Mrk 1310 application section in an AASTeX v7 manuscript.
% Required packages already loaded by the user's manuscript:
% \usepackage{amsmath,amssymb,bm,multirow}
%
% The numerical entries for the geometry-enabled fits are intentionally
% marked \nodata because no console output from compare_models() for those
% fits was available in the supplied text. Replace those entries only after
% extracting them from the final geometry-enabled run.

\begin{abstract}
Reverberation-mapping lag estimates can vary substantially
across existing methods, making it difficult to identify
the sources of disagreement.
Differences in continuum and transfer-function assumptions
among parametric methods may contribute to such disagreement,
but their effects are difficult to isolate because these
methods may also differ in detrending, prior specifications,
and model-fitting procedures.
To address this challenge, we introduce a unified Bayesian
framework combining continuous-time autoregressive
moving-average (CARMA) continuum models with Dirac delta,
top-hat, Gaussian, and right-skewed Gaussian-mixture
transfer functions.
The Python package \texttt{SNUPENN} enables
evidence-guided lag estimation and controlled
comparisons of continuum and transfer-function
assumptions.
Our simulation study shows that Bayesian evidence
can guide accurate lag estimation even when the
generating model combination is not recovered
or lag estimates are highly sensitive to modeling assumptions. 
Well-sampled, high-quality light curves can also
help distinguish symmetric from right-skewed
transfer functions, providing information about
the temporal response beyond a single lag estimate.
Analyses of four real data sets illustrate robustness
to both modeling assumptions, sensitivity to either
assumption alone, and sensitivity to both.
One example demonstrates how changing the continuum
assumption can reproduce previously discrepant lag
estimates and how Bayesian evidence can help
reconcile them.
In two examples, evidence-supported right-skewed transfer functions suggest that previously reported discrepant lags may reflect different characteristic delays of the same temporal response.
\end{abstract}


\section{Introduction}
\label{sec:introduction}
Reverberation mapping (RM) provides a powerful means of probing spatially
unresolved structures in active galactic nuclei (AGNs) through their temporal
variability \citep{Blandford1982,Peterson1993,cackett2021}.
In broad-line RM, variations in the ionizing continuum are followed by
corresponding variations in broad emission lines after a characteristic time
delay associated with the light-travel time across the broad-line region
(BLR). Estimation of this reverberation lag therefore provides a characteristic
physical scale of the BLR and forms the basis for studies of BLR structure,
black hole mass estimation, and empirical relations between AGN luminosity
and BLR size \citep{PetersonEtAl2004,BentzEtAl2013, Wang_2024, Woo_2026}.
In continuum RM, time delays between continuum light curves observed at
different wavelengths provide complementary information about the spatial
structure of continuum-emitting regions, particularly accretion disks \citep{Fausnaugh_2016, cackett2021, Mandal_2025,Jung_2026}.

A central statistical challenge in RM is that both the driving continuum
and response light curves are typically irregularly sampled and measured
with observational uncertainties. Moreover, the response
light curve is not generally expected to be an exact time-shifted copy
of the driving continuum. Instead, variations arising at different
locations within the responding region may have different delays.
This relationship is conventionally represented through a transfer
function, or response function, $\Psi(u)$,  whose shape describes the distribution of delays associated
with the structure and response properties of the responding region
\citep{Horne2004, skielboe2015, mangham2019, Myong_2026}. The latent response light curve is often modeled as a
scaled, delayed, and smoothed version of the driving
continuum through convolution with $\Psi(u)$.
Traditional approaches to lag estimation, such as the
interpolated cross-correlation function (ICCF)
\citep{GaskellPeterson1987,PetersonEtAl1998},
estimate lags from the cross-correlation between the
observed light curves without explicitly modeling
the underlying stochastic processes or the transfer
function.
In contrast, parametric model-based approaches
require assumptions about both the stochastic
behavior of the latent continuum and the transfer
function relating the continuum to the response.

Several parametric approaches to RM lag inference
have been developed with different choices for
these two components.
\texttt{JAVELIN} \citep{ZuEtAl2016}, developed from the SPEAR
framework \citep{ZuEtAl2011}, models the continuum as a damped random
walk (DRW) and adopts a top-hat transfer function. \texttt{MICA} and \texttt{MICA2} \citep{li2016} also use a DRW
continuum but represent the transfer function as a weighted sum of
Gaussian components, with a single Gaussian as a special case.
More recently, \texttt{EzTao} \citep{YuRichards2022} and 
\texttt{LITMUS} \citep{2026PASA...43...18M} also adopt the DRW but with the Dirac-delta transfer function, and \texttt{EzTaoX} \citep{YuEtAl2026} has expanded the range of
stochastic models used to describe AGN variability to include
continuous-time autoregressive moving-average (CARMA) processes
\citep{KellyEtAl2014}.
Table~\ref{tab:model_grid} summarizes the continuum-model and
transfer-function combinations implemented by these methods.

When existing methods produce substantially different
lag estimates, two related questions arise:
Which modeling assumptions contribute to such
discrepancies, and which lag estimate is most strongly
supported by the data?
Statistical model comparison using information criteria
or Bayesian evidence may help address the latter
question.
However, existing methods may differ not only in
their continuum models and transfer functions but also
in their detrending strategies, prior specifications,
and model-fitting procedures.
These differences complicate comparisons of Bayesian
evidence and make it difficult to isolate the effects
of individual modeling assumptions on lag inference.

\begin{table}
\centering
\caption{Continuum-model and transfer-function combinations implemented
in JAVELIN  \citep{ZuEtAl2016}, MICA/MICA2 \citep{li2016}, \texttt{LITMUS} \citep{2026PASA...43...18M}, and EzTaoX \citep{YuEtAl2026}. The Gaussian-basis representation includes a single Gaussian
as a special case. The Python package \texttt{SNUPENN} can fit the modeling combinations
in this table, including those not covered by the
methods listed here.}
\label{tab:model_grid}
\begin{tabular}{lccc}
\hline\hline
 & \multicolumn{3}{c}{Transfer function} \\
\cline{2-4}
 & Dirac-delta & Top-hat & Gaussian-basis \\
\hline
\multirow{2}{*}{DRW}
  & EzTaoX & \multirow{2}{*}{JAVELIN} & MICA \\

  & LITMUS &  & MICA2 \\
CARMA$(2,0)$
  & EzTaoX &  &  \\
CARMA$(2,1)$
  & EzTaoX &  &  \\
\hline
\end{tabular}
\end{table}

We aim to address these questions by focusing on the effects of
continuum-model and transfer-function assumptions on lag estimation.
For this purpose, we have developed a Python package,
\texttt{SNUPENN}, that enables controlled comparisons of these
assumptions under consistent detrending, prior specification,
and nested-sampling procedures for Bayesian inference. We consider DRW, CARMA$(2,0)$, and CARMA$(2,1)$
continuum models, together with five transfer functions:
Dirac delta, top-hat, Gaussian, and two Gaussian-mixture
representations of right-skewed responses. These combinations
cover all the cells of Table~\ref{tab:model_grid}, including
those not implemented by the methods listed therein, and yield analytically
tractable covariance functions for multi-output Gaussian
processes, as in JAVELIN and MICA/MICA2.
The resulting framework enables us to identify the model
combinations most strongly supported by the data, quantify
the sensitivity of lag estimates to continuum and transfer-function
assumptions, and investigate how these assumptions affect
lag-estimation accuracy, posterior inference, and the
scientific interpretation of reverberation lags.

Through an extensive simulation study involving 900 data sets
and 13,500 model fits, we investigate how lag-estimation accuracy,
model recovery, and sensitivity to modeling assumptions
vary with observing conditions.
Our results show that Bayesian evidence can guide accurate
lag estimation even when the generating model combination
is not recovered or lag estimates are highly sensitive
to modeling assumptions.
Moreover, sensitivity can depend on the interaction between
the underlying continuum process and transfer function
and does not necessarily decrease with improved observing
conditions.
Sufficiently informative light curves can also help
distinguish symmetric from right-skewed transfer functions,
providing information about the temporal response beyond
a single lag estimate.

Analyses of four real data sets illustrate distinct patterns
of sensitivity to continuum and transfer-function assumptions
and their implications for the interpretation of reverberation
lags.
In one example, changing the continuum model alone
reproduces substantially different, previously
reported lag estimates, with Bayesian evidence
strongly favoring one of the competing lag solutions.
In two other examples, Bayesian evidence favors right-skewed
transfer functions, suggesting that previously reported
discrepant lag estimates may reflect different characteristic
delays of the same temporal response.
Together, these findings illustrate how controlled
comparisons of modeling assumptions, guided by
Bayesian evidence, can help reconcile discrepant
lag estimates and inform the scientific
characterization of the temporal response.

%The remainder of this
This paper is organized as follows.
Section 2 introduces the Bayesian modeling framework.
Section 3 investigates lag recovery, model recovery,
and sensitivity to modeling assumptions through
simulations, and Section 4 illustrates their implications
using four real data sets.
Section 5 discusses our findings, limitations,
and future research directions.

\section{Methodology}
\label{sec:method}

We adopt the multi-output Gaussian process framework for parametric
reverberation-mapping (RM) lag estimation
\citep[see, e.g.,][]{das2026}, in which the latent response light
curve is modeled as a scaled, delayed, and smoothed version of
the driving continuum:
\begin{equation}
X_r(t)
=
\alpha\int_{-\infty}^{\infty} \Psi(u) X_c(t-u)\,du,
\label{eq:convolution}
\end{equation}
where $X_c(t)$ and $X_r(t)$ denote the latent zero-mean continuum
and response processes at time $t$, respectively, $\alpha~(>0)$ controls
the overall response amplitude, and $\Psi(u)$ is a transfer
function describing the relative contributions of continuum
variations at different delays $u$. The transfer function is
normalized to have unit integral, so that its mean represents
the mean reverberation lag.
In a parametric approach, the choice of stochastic process
for the driving continuum and the shape of the transfer function
are important because their combination determines the stochastic
properties of the response and the dependence between the
two processes \citep{das2026}.

In this work, we consider CARMA$(p, q)$ processes with autoregressive  order $p$ and moving average order $q$ \citep{KellyEtAl2014} to describe the stochastic variability
of the continuum. This family includes the popular DRW process
\citep{KellyEtAl2009,MacLeodEtAl2010}, commonly used in RM studies
\citep{2019ApJ...884..119L,2020MNRAS.491.6045Y}.
Specifically, we adopt three low-order models, CARMA$(1,0)$
(i.e., DRW), CARMA$(2,0)$, and CARMA$(2,1)$, which have been
used in AGN variability studies
\citep{2019PASP..131f3001M,YuRichards2022, 2025ApJ...992..130Y}
and RM lag estimation methods
\citep{ZuEtAl2011,ZuEtAl2016,YuEtAl2026,li2016}.

\begin{figure}
\begin{center}
\includegraphics[width=\columnwidth]{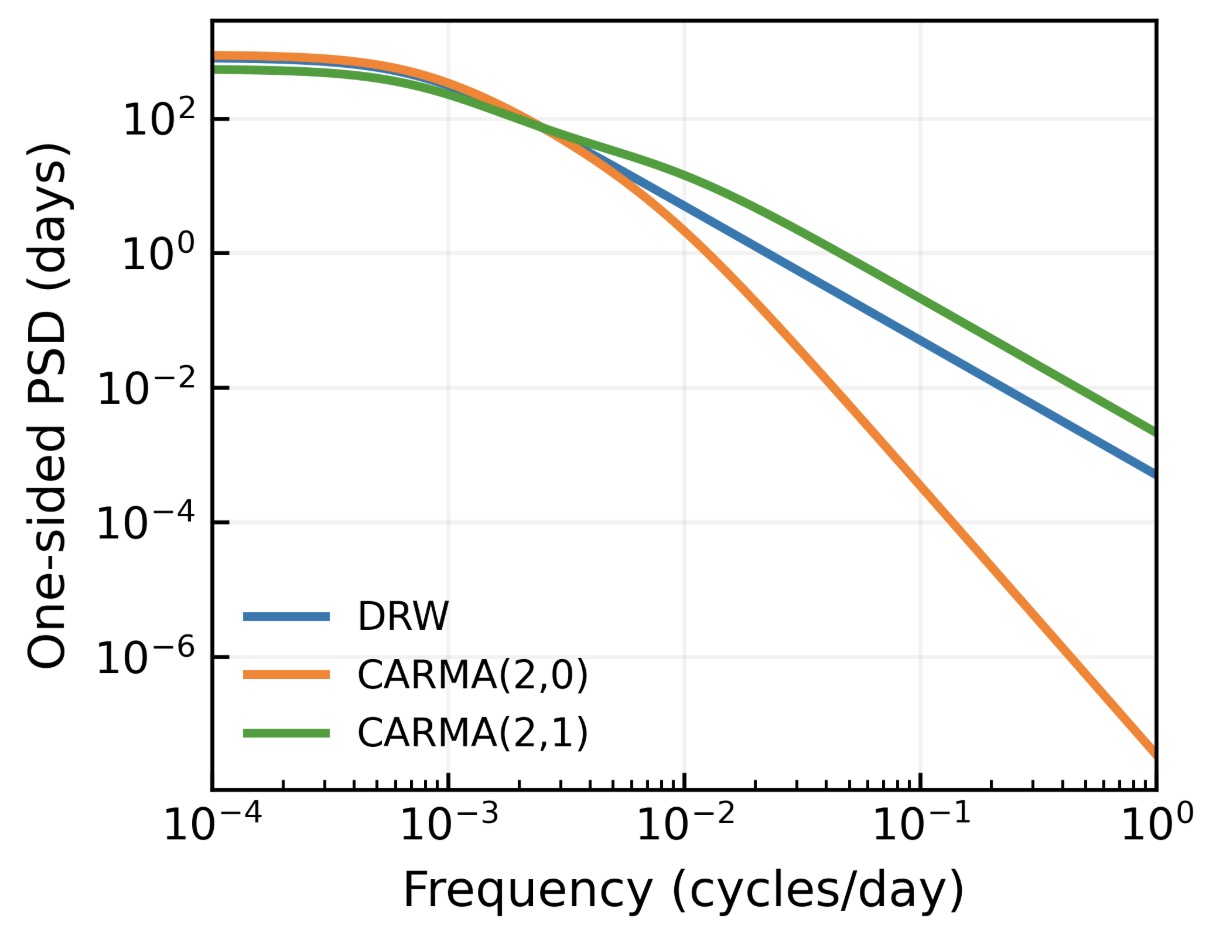}
\caption{
Illustrative power spectral densities of 
three 
%the DRW, CARMA$(2,0)$, and CARMA$(2,1)$ 
continuum models,
showing 
different spectral shapes and
high-frequency decay rates.}
\label{fig:psds}
\end{center}
\end{figure}

Figure~\ref{fig:psds} shows illustrative power spectral densities
(PSDs), $P(f)$, for the three continuum models.
The DRW process has one characteristic timescale corresponding
to a break frequency in its PSD (blue curve), beyond which
the power decays asymptotically as $f^{-2}$.
The CARMA$(2,0)$ process can accommodate two distinct
characteristic timescales when its autoregressive roots
are real and distinct, potentially producing two breaks
in its PSD (orange curve), with an asymptotic decay rate
of $f^{-4}$.
This implies less variability at high frequencies than
under the DRW model, all else being equal.
The CARMA$(2,1)$ process provides additional flexibility
through its moving-average component, which modifies the
shape of the PSD and results in an asymptotic decay rate
of $f^{-2}$, as in the DRW process.
Second-order CARMA processes can also accommodate damped
oscillatory behavior when the roots of the autoregressive
polynomial are complex, potentially producing a peak in
the PSD at a nonzero frequency \citep{KellyEtAl2014, meyer2023, schmidlkofer2026mcarma}. These differences in spectral properties may affect
how the continuum and response light curves are aligned
at different candidate lags, motivating our investigation
of sensitivity to continuum-model assumptions.
 
We consider five transfer-function families: the Dirac delta
function \citep{YuEtAl2026,2026PASA...43...18M},
the top-hat function \citep{ZuEtAl2011,ZuEtAl2016},
the Gaussian function, and two right-skewed Gaussian-mixture
families.
The inclusion of asymmetric transfer functions is motivated
by physical models of the BLR.
Geometric and dynamical models, such as CARAMEL
\citep{pancoast2014}, allow for asymmetric temporal
responses arising from the geometry and response
properties of the BLR.
A recent study based on the failed radiatively
accelerated dusty outflow (FRADO) model further
highlights the distinction between the mean and peak
delays of asymmetric transfer functions
\citep{naddaf2025}.
Motivated by these studies, we investigate temporal
response asymmetry without imposing a specific physical
model of the BLR.

\begin{figure}
\begin{center}
\includegraphics[width=\columnwidth]{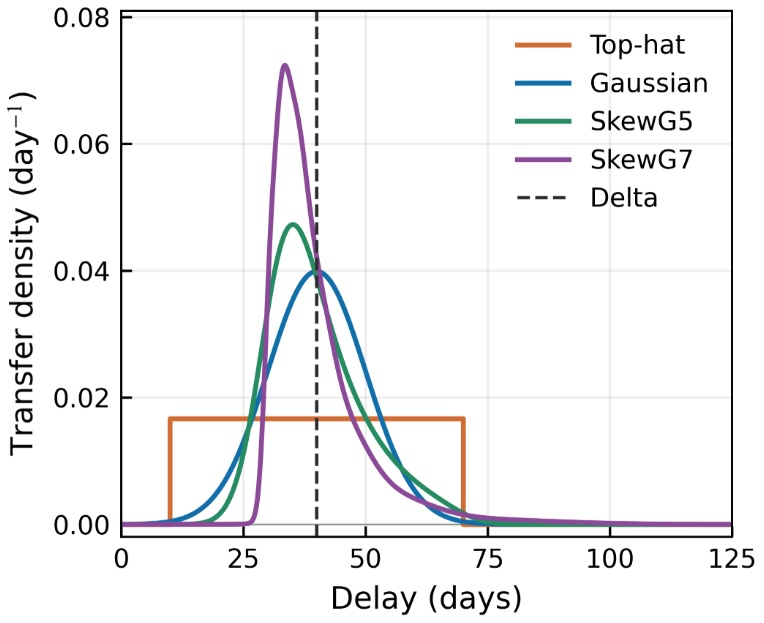}
\caption{
Illustrative shapes of the five transfer functions. %considered
%in this work: Dirac delta, top-hat, Gaussian, SkewG5, and SkewG7. 
The two Gaussian-mixture families accommodate
asymmetric responses with different degrees of right skewness.
}
\label{fig:tfs}
\end{center}
\end{figure}

Building on Gaussian-basis representations \citep{li2016},
we construct a five-component Gaussian mixture to
represent moderately right-skewed shapes (SkewG5)
resembling skew-normal distributions
\citep{o1976bayes,azzalini1985class}, and a seven-component
Gaussian mixture to represent more strongly right-skewed
shapes (SkewG7) resembling inverse-gamma distributions.
Both families are parameterized by the mean, standard
deviation, and a shape parameter controlling the skewness
of the transfer function.
These families allow the mean, median, and mode of the
temporal response to differ, enabling us to investigate
whether different characteristic delays provide
complementary information about the response.
Figure~\ref{fig:tfs} illustrates the five transfer functions
for selected parameter values.
The mathematical formulations of the transfer functions
are provided in Appendix~\ref{appendixa}.

\subsection{Likelihood function}
\label{sec:likelihood}

Let $\boldsymbol{x}_c=(x_{c1},\ldots,x_{cn})^\top$
denote the $n$ observed continuum fluxes measured at times
$\boldsymbol{t}_c=(t_{c1},\ldots,t_{cn})^\top$.
We model each observation as
$$
x_{ci}=\mu_c+X_c(t_{ci})+\epsilon_{ci},
$$
where $\mu_c$ denotes the unknown mean continuum flux,
$X_c(t_{ci})$ is the latent zero-mean continuum process,
and $\epsilon_{ci}\sim\mathcal{N}(0,\sigma_{ci}^2)$
represents the Gaussian measurement error with known
variance $\sigma_{ci}^2$.

To account for possible differences in long-term trends
between the continuum and response light curves
\citep{tak2017bayesian}, we model the $m$ observed response
fluxes, $\boldsymbol{x}_r=(x_{r1},\ldots,x_{rm})^\top$,
measured at times
$\boldsymbol{t}_r=(t_{r1},\ldots,t_{rm})^\top$, as
$$
x_{rj}=Q(t_{rj})+X_r(t_{rj})+\epsilon_{rj},
$$
where $Q(t)=\beta_0+\beta_1\widetilde{t}$ is a linear
mean function, with $\widetilde{t}$ denoting the centered
and standardized observation time, $X_r(t)$ is the latent
response process defined in Eq.~\eqref{eq:convolution},
and $\epsilon_{rj}\sim\mathcal{N}(0,\sigma_{rj}^2)$
represents the Gaussian measurement error with known
variance $\sigma_{rj}^2$.
All measurement errors are assumed to be mutually
independent and independent of the latent processes.

\begin{table*}
\centering
\caption{
Prior distributions for the continuum-process, response-amplitude,
and transfer-function parameters. All nonfixed parameters listed in the table are assigned independent priors. A log-uniform prior denotes a
uniform distribution on the natural logarithm of the parameter. Here, $T$ denotes the time baseline of the combined
continuum and response observations.
The quantities $d_{\min}$ and $d_{25}$ denote the minimum
and 25th percentile of the positive continuum sampling
intervals, respectively, each bounded below by $10^{-3}$ days.
The quantity $d_{\mathrm{med}}$ denotes the median of the
pooled positive sampling intervals from the continuum and
response observations.
We define $L=1/\max(10T,100)$ and
$U=1/\max(d_{\min}/5,10^{-3})$.
All time-related quantities are expressed in days.
Extended TFs are transfer functions with nonzero width, including the top-hat,
Gaussian, SkewG5, and SkewG7 functions.}
\label{tab:priors}
\begin{tabular}{lllllc}
\hline\hline
Model & Parameter & Prior & Lower bound & Upper bound & Value, if fixed\\
\hline
DRW
& $\sigma$
& Log-uniform
& $10^{-4}$
& $10^2$ \\

DRW
& $\tau_{\mathrm{DRW}}$
& Log-uniform
& $\max(0.1,d_{25})$
& $T$ \\

CARMA$(2,0~\textrm{or}~1)$
& $\sigma$
& Log-uniform
& $10^{-6}$
& $10^4$ \\

CARMA$(2,0~\textrm{or}~1)$
& $a_0$
& Log-uniform
& $\max(L^2,10^{-12},T^{-2})$
& $\min\{\max(U^2,10^{-6}),d_{25}^{-2}\}$ \\

CARMA$(2,0~\textrm{or}~1)$
& $a_1$
& Log-uniform
& $\max(2L,10^{-8},0.2/T)$
& $\min\{\max(10U,10^{-4}),5/d_{25}\}$ \\

CARMA$(2,1)$
& $b_1$
& Log-uniform
& $\max(d_{\min}/100,10^{-6},0.5d_{25})$
& $T$ \\

All
& $\alpha$
& Log-uniform
& $10^{-4}$
& $10^4$ \\

All
& $\tau$
& Uniform
& $-0.02T$
& $0.5T$ \\

Extended TFs
& $\omega$
& Log-uniform
& $\max(0.01,0.001d_{\mathrm{med}})$
& $0.5T$ \\

SkewG5
& $q$
& Uniform
& 0.363216 & 0.5 & $0.5$\\

SkewG7
& $a$
& Uniform
& 4&12 & 4 \\
\hline
\end{tabular}

\end{table*}

Let $\boldsymbol{x}=(\boldsymbol{x}_c^\top,
\boldsymbol{x}_r^\top)^\top$ denote the combined
observation vector of length $N=n+m$.
Marginalizing over the latent continuum and response
processes, we obtain a multivariate Gaussian distribution
for the observations:
$$
\boldsymbol{x}\mid\boldsymbol{\beta},\boldsymbol{\theta}
\sim
\mathcal{N}\left(
H\boldsymbol{\beta},~ \Sigma_{\boldsymbol{\theta}}
\right),
$$
where $\boldsymbol{\beta}=(\mu_c,\beta_0,\beta_1)^\top$
is the vector of mean-related parameters, and $H$ is
the corresponding design matrix accounting for the
constant continuum mean and the linear response mean.
The covariance matrix is 
$$
\Sigma_{\boldsymbol{\theta}}
=
\begin{pmatrix}
K_{cc} & K_{cr}\\
K_{rc} & K_{rr}
\end{pmatrix}
+\Sigma_{\mathrm{err}},
$$
where $K_{cr}=\mathrm{Cov}\{X_c(\boldsymbol{t}_c),~
X_r(\boldsymbol{t}_r)\}$ is the cross-covariance matrix,
with $K_{cc}$, $K_{rc}$, and $K_{rr}$ similarly defined,
and
$$
\Sigma_{\mathrm{err}}
=
\mathrm{diag}(\sigma_{c1}^2,\ldots,\sigma_{cn}^2,
\sigma_{r1}^2,\ldots,\sigma_{rm}^2).
$$
The parameter vector $\boldsymbol{\theta}$ consists of
the continuum-process parameters, the response amplitude $\alpha$ in Eq.~\eqref{eq:convolution},
and the transfer-function parameters.
Analytic expressions for the covariance matrices under
the different continuum and transfer-function combinations
are provided in Appendix~\ref{appendixb}.

The resulting log-likelihood function of
$\boldsymbol{\beta}$ and $\boldsymbol{\theta}$ is
\begin{equation}
\begin{split}
\ell(\boldsymbol{\beta}, \boldsymbol{\theta})
=-\frac{1}{2}\big[
&N\log(2\pi)
+\log|\Sigma_{\boldsymbol{\theta}}|\\
&+(\boldsymbol{x}-H\boldsymbol{\beta})^\top
\Sigma_{\boldsymbol{\theta}}^{-1}
(\boldsymbol{x}-H\boldsymbol{\beta})
\big].
\end{split}
\label{eq:loglik}
\end{equation}

This observation model is shared across all 15 model
combinations, with the effects of different continuum
and transfer-function assumptions entering through
the covariance matrix $\Sigma_{\boldsymbol{\theta}}$.

\subsection{Prior distributions}
\label{sec:prior}

We specify proper prior distributions for all model parameters, $\boldsymbol{\beta}$ and $\boldsymbol{\theta}$, 
using a consistent strategy across the continuum and
transfer-function combinations, both to ensure posterior
propriety \citep{tak2018how} and to avoid undefined normalizing
constants in Bayesian evidence computation.

For the mean-related parameters
$\boldsymbol{\beta}=(\mu_c,\beta_0,\beta_1)^\top$,
we assign independent Gaussian prior distributions:
$$
\mu_c \!\sim\! \mathcal{N}(\bar{x}_c,10^2s_c^2),~~
\beta_0 \!\sim\! \mathcal{N}(\bar{x}_r,10^2s_r^2),~~
\beta_1 \!\sim\! \mathcal{N}(0,10^2s_r^2),
$$
where $\bar{x}_c$ and $s_c$ denote the sample mean and
standard deviation of the observed continuum fluxes,
respectively, with $\bar{x}_r$ and $s_r$ similarly defined
for the response fluxes. Because Bayesian evidence can
be sensitive to excessive prior dispersion \citep{kass1995bayes}, we specify
the prior hyperparameters relative to the observed flux
levels and variability scales rather than using arbitrarily
diffuse Gaussian priors. These weakly informative, data-dependent priors
are shared across all model combinations for a given
pair of light curves and facilitate analytical
marginalization over the mean-related parameters,
as described in Section~\ref{sec:nested}.

For the continuum-process parameters, we start with the
most general continuum model in this work, CARMA$(2,1)$,
whose autoregressive and moving-average polynomials are
$a(z)=z^2+a_1z+a_0$ and $b(z)=1+b_1z$, respectively,
with $\sigma$ denoting the scale of the driving Gaussian
white noise. The roots of the autoregressive polynomial
are related to the characteristic timescales of the process.
The CARMA$(2,0)$ model corresponds to setting $b_1=0$,
while the DRW model has polynomials $a(z)=z+a_1$ and
$b(z)=1$, with a characteristic timescale
$\tau_{\mathrm{DRW}}=1/a_1$.
We assign independent log-uniform priors to the positive
continuum-process parameters, as summarized in
Table~\ref{tab:priors}, ensuring the stationarity and
invertibility conditions of the CARMA processes
\citep{KellyEtAl2014, meyer2023, schmidlkofer2026mcarma, schmidlkofer2026mcarma2}. For parameters related to characteristic
timescales, the prior bounds are informed by the observational
design, such as the time baseline and sampling cadence,
allowing the models to accommodate a broad range of
variability timescales while accounting for the temporal
coverage and resolution of the observations.

We assign independent priors to the parameters governing
the latent response. For the response amplitude $\alpha$,
we assign a broad log-uniform prior. All five transfer
functions are parameterized by their mean lag $\tau$,
for which we assign a common uniform$(-0.02T,~ 0.5T)$ prior,  where $T$ is the time baseline of the combined continuum
and response observations. The upper bound extends the
lag-search limit of approximately $0.3T$ adopted by
\citet{2024ApJ...962...67W}, allowing us to explore a
wider range of candidate lags. Although negative mean
lags are not generally expected under the physical picture
of reverberation mapping, we allow a small negative range
to avoid artificially truncating the posterior distribution
at zero when the data are consistent with a negligible lag close to zero.

For all transfer functions except the Dirac delta function,
we assign a common log-uniform prior to the width parameter
$\omega$, which represents the full width of the top-hat
transfer function or the standard deviation of the
Gaussian-based transfer functions.
This prior induces identical prior densities on their
standard deviations over the overlapping support,
although their prior bounds differ.
The bounds on $\omega$ are determined by the observational
baseline and sampling cadence.

Although \texttt{SNUPENN} allows users to estimate the
shape parameters of the two right-skewed transfer functions
under uniform priors, we fix them in this work to represent
two distinct degrees of right skewness. Specifically,
we set $q=0.5$ for SkewG5 and $a=4$ for SkewG7,
corresponding to the least and most strongly right-skewed
shapes within their respective families. Fixing these shape parameters allows us to compare
symmetric and right-skewed transfer functions with
the same number of free parameters, so that Bayesian
model comparison can focus more directly on the
appropriateness of transfer-function asymmetry
without introducing an additional free parameter.

\subsection{Nested sampling}
\label{sec:nested}

Let $\mathcal{M}$ denote a particular combination of
continuum model and transfer function, and let
$\boldsymbol{\theta}$ denote the unknown model parameters
other than the mean-related parameters $\boldsymbol{\beta}$.
The components of $\boldsymbol{\theta}$ are listed
in Table~\ref{tab:priors}.
Also, let $g(\boldsymbol{x}\mid\boldsymbol{\beta},
\boldsymbol{\theta},\mathcal{M})$ denote the likelihood
function corresponding to Eq.~\eqref{eq:loglik}.
Combining this likelihood with the prior distributions
in Section~\ref{sec:prior}, we obtain the joint posterior
distribution:
$$
\pi(\boldsymbol{\beta},\boldsymbol{\theta}
\mid\boldsymbol{x},\mathcal{M})
=
\frac{
g(\boldsymbol{x}\mid\boldsymbol{\beta},
\boldsymbol{\theta},\mathcal{M})
\pi(\boldsymbol{\beta})
\pi(\boldsymbol{\theta}\mid\mathcal{M})
}{
Z_{\mathcal{M}}
},
$$
where the normalizing constant $Z_{\mathcal{M}}$,
known as the Bayesian evidence, is given by
$$
Z_{\mathcal{M}}
=\iint g(\boldsymbol{x}\mid\boldsymbol{\beta},
\boldsymbol{\theta},\mathcal{M})
 \pi(\boldsymbol{\beta})
\pi(\boldsymbol{\theta}\mid\mathcal{M})
\,d\boldsymbol{\beta}\,d\boldsymbol{\theta}.
$$

To reduce the dimension of the parameter space explored
numerically, we analytically marginalize over the
mean-related parameters $\boldsymbol{\beta}$.
Under the Gaussian likelihood and Gaussian priors
specified in the preceding subsections, the marginal
likelihood
$$
\tilde{g}(\boldsymbol{x}\mid\boldsymbol{\theta},\mathcal{M})
=
\int
g(\boldsymbol{x}\mid\boldsymbol{\beta},
\boldsymbol{\theta},\mathcal{M})
\pi(\boldsymbol{\beta})\,d\boldsymbol{\beta}
$$
is available in closed form; see Appendix~\ref{appendixc}
for mathematical  details.
This marginalization reduces the dimension of the
parameter space by three without introducing any
approximation. The resulting marginal posterior
distribution is
$$
\pi(\boldsymbol{\theta}\mid\boldsymbol{x},\mathcal{M})
=
\frac{
\tilde{g}(\boldsymbol{x}\mid\boldsymbol{\theta},\mathcal{M})
\pi(\boldsymbol{\theta}\mid\mathcal{M})
}{
Z_{\mathcal{M}}
},
$$
where the Bayesian evidence can now be expressed as
$$
Z_{\mathcal{M}}
=
\int
\tilde{g}(\boldsymbol{x}\mid\boldsymbol{\theta},\mathcal{M})
\pi(\boldsymbol{\theta}\mid\mathcal{M})
\,d\boldsymbol{\theta}.
$$

We use nested sampling \citep{skilling2006nested}, implemented
through MultiNest \citep{2009MNRAS.398.1601F}
and its Python interface PyMultiNest \citep{2016ascl.soft06005B},
to explore the target posterior distribution $\pi(\boldsymbol{\theta}\mid\boldsymbol{x},\mathcal{M})$ and
estimate the Bayesian evidence $Z_{\mathcal{M}}$ simultaneously.
Nested sampling progressively explores regions of
increasing likelihood while accounting for the associated
prior volume. Its ability to explore multimodal posterior
distributions is particularly useful in RM lag estimation,
where irregular sampling and seasonal gaps may give rise
to multiple plausible lags.

For the numerical studies in this work, we adopt 250,
300, and 350 live points for the DRW, CARMA$(2,0)$,
and CARMA$(2,1)$ continuum models, respectively.
We enable multimodal sampling and use standard nested
sampling rather than importance nested sampling.
All these settings are user-adjustable.
\texttt{SNUPENN} provides several summaries of the marginal
posterior distribution of the mean lag parameter $\tau$,
including its posterior mean, standard deviation, median, and
16th and 84th percentiles, with the latter two forming
a 68\% credible interval.

For model comparison, we use the logarithm of the
estimated Bayesian evidence, $\log \hat{Z}_{\mathcal{M}}$.
Bayesian evidence accounts for both the goodness of
fit and model complexity through integration over
the prior parameter space.
In \texttt{SNUPENN}, the estimated log evidence is
reported as \texttt{logZ}.
For two competing models $\mathcal{M}_i$ and
$\mathcal{M}_j$, the difference in their estimated log-evidence
values,
\begin{equation}
\delta\log \hat{Z}_{ij}
=
\log \hat{Z}_{\mathcal{M}_i}-\log \hat{Z}_{\mathcal{M}_j},
\label{eq:delta_log_evidence}
\end{equation}
provides an estimate of the log Bayes factor in favor of
$\mathcal{M}_i$ over $\mathcal{M}_j$.
Throughout our analyses, small differences in estimated
log evidence are interpreted cautiously in light of
numerical uncertainty.
Among the model combinations considered, we identify
the model with the largest estimated log evidence as
the model most strongly supported by the data under
the specified priors.
By examining these log-evidence values alongside
the model-specific posterior lag distributions,
we investigate when continuum and transfer-function
assumptions matter for lag inference and whether
Bayesian evidence can help distinguish among
competing lag estimates.

\section{Simulation Studies}\label{sec:simulation}

We conduct a simulation study to investigate how continuum-model
and transfer-function assumptions affect reverberation lag
estimation under various observing conditions. In particular,
we aim to address three questions. First, to what extent can
Bayesian evidence guide us toward accurate lag estimates under
different observing conditions? Second, how well can the observed light curves distinguish
among different continuum models and transfer functions?
Is accurate model recovery necessary for accurate lag
estimation, and can scientifically relevant features
of the underlying models be recovered even when their
exact functional forms cannot be identified? Third, under what
circumstances are lag estimates robust or sensitive to
continuum-model and transfer-function assumptions, and can
Bayesian evidence guide lag estimation when the sensitivity
to these assumptions is substantial?

To address these questions, we adopt a  factorial experimental
design that varies the generating continuum model, transfer
function, observing baseline, sampling cadence, and
signal-to-noise ratio (SNR). For each simulated pair of observed
continuum and response light curves, we fit all 15 model
combinations (3 continuum models and 5 transfer functions) using \texttt{SNUPENN}. This design allows us to
investigate not only the accuracy of evidence-selected lag
estimates and the distinguishability of competing models,
but also the extent to which lag estimates vary across
different modeling assumptions while keeping other modeling
choices and model-fitting procedures consistent.

\subsection{Simulation Settings}\label{sec:simulation_settings}

\begin{table}
\centering
\caption{
True parameter values of the generating continuum models
and transfer functions, illustrated in
Figures~\ref{fig:psds} and~\ref{fig:tfs}, respectively.
The quantities $\tau_1$ and $\tau_2$ denote the characteristic
timescales associated with the roots of the autoregressive
polynomial and determine the corresponding autoregressive
coefficients.  The DRW model is parameterized by its
characteristic timescale rather than its autoregressive
coefficient.
Given the autoregressive and moving-average coefficients,
the driving-noise coefficient $\sigma$ is determined by
requiring each continuum process to have unit stationary
variance before flux rescaling.
The width parameter $\omega$ denotes the full width of the
top-hat function or the standard deviation of the Gaussian,
SkewG5, and SkewG7 functions.
All timescales, lags, and widths are expressed in days.
A dash indicates that the parameter is not applicable.}
\label{tab:simulation_parameters}

\setlength{\tabcolsep}{4pt}

\begin{tabular}{lccccc}
\hline
\hline
\multicolumn{6}{c}{(a) Generating continuum models}\\
\hline
Param. & DRW & \multicolumn{2}{c}{CARMA$(2,0)$} & \multicolumn{2}{c}{CARMA$(2,1)$} \\
\hline
$\sigma$ & 0.1 & \multicolumn{2}{c}{0.005244} & \multicolumn{2}{c}{0.004114}\\
$a_0$    & --  & \multicolumn{2}{c}{0.00025}  & \multicolumn{2}{c}{0.00025}\\
$a_1$    & --  & \multicolumn{2}{c}{0.055}    & \multicolumn{2}{c}{0.055}\\
$b_1$    & --  & \multicolumn{2}{c}{--}        & \multicolumn{2}{c}{50}\\
$\tau_1$    & 200 & \multicolumn{2}{c}{200}      & \multicolumn{2}{c}{200} \\
$\tau_2$    & --  & \multicolumn{2}{c}{20}       & \multicolumn{2}{c}{20}\\
\hline
\multicolumn{6}{c}{(b) Generating transfer functions}\\
\hline
Param. & delta & Top-hat & Gaussian & SkewG5 & SkewG7 \\
\hline
$\tau$ & 40 & 40 & 40 & 40  & 40 \\
$\omega$    & -- & 60 & 10 & 10  & 10 \\
$q$    & -- & -- & -- & 0.5 & -- \\
$a$    & -- & -- & -- & --  & 4 \\
\hline
\end{tabular}

\end{table}

Rather than randomly drawing the generating parameters
from their prior distributions, we fix them at selected
values to control the stochastic properties of the
latent processes and the shapes of the transfer functions.
This is particularly important for the CARMA family
because the identifiability of different CARMA models
can depend strongly on their parameter values and the
range of frequencies accessible under a given observing
condition \citep{schmidlkofer2026mcarma, schmidlkofer2026mcarma2}. For example, a higher-order CARMA process may
exhibit stochastic variability that is nearly
indistinguishable from that of a DRW process over a
limited frequency range. Our choice of generating
parameters allows us to investigate the implications
of such limited identifiability for both model recovery and lag estimation.

For the driving continuum, we consider three generating
models: DRW, CARMA$(2,0)$, and CARMA$(2,1)$.
Their generating parameters are summarized in
Table~\ref{tab:simulation_parameters}(a), and their
corresponding PSDs are
shown in Figure~\ref{fig:psds}.
The three models represent different patterns of
stochastic variability, ranging from a single
characteristic timescale of DRW to more complicated frequency-dependent
variability beyond DRW. In particular, the generating CARMA$(2,1)$
model provides an opportunity to investigate whether
accurate lag estimation is possible when the underlying
continuum process is difficult to distinguish from
a simpler model (e.g., DRW).

For the response process, we consider all five transfer
functions introduced in Section~\ref{sec:method}:
Dirac delta, top-hat, Gaussian, SkewG5, and SkewG7.
We fix the true mean lag at $\tau_{\rm true}=40$ days
for all five transfer functions, while allowing their
widths and shapes to differ, as specified in
Table~\ref{tab:simulation_parameters}(b). The generating top-hat transfer function has
a standard deviation of $60/\sqrt{12}\approx 17.3$ days,
whereas the Gaussian and two right-skewed transfer functions
have a common standard deviation of 10 days.
This difference is intentional, allowing us to investigate
whether the observed light curves contain sufficient
information to distinguish transfer functions with
distinct shapes and dispersions.
Throughout the simulation study, we fix the shape
parameters at $q=0.5$ for SkewG5 and $a=4$ for SkewG7
in both data generation and model fitting, so that all
four transfer functions with nonzero width have the same number
of free parameters, as discussed in Section~\ref{sec:prior}.
The generative transfer functions are shown
in Figure~\ref{fig:tfs}.
These settings allow us to investigate the effects of
different response shapes on lag estimation while
keeping the true mean lag identical across the
generating models.

\begin{figure*}
\begin{center}
\includegraphics[width=\textwidth]{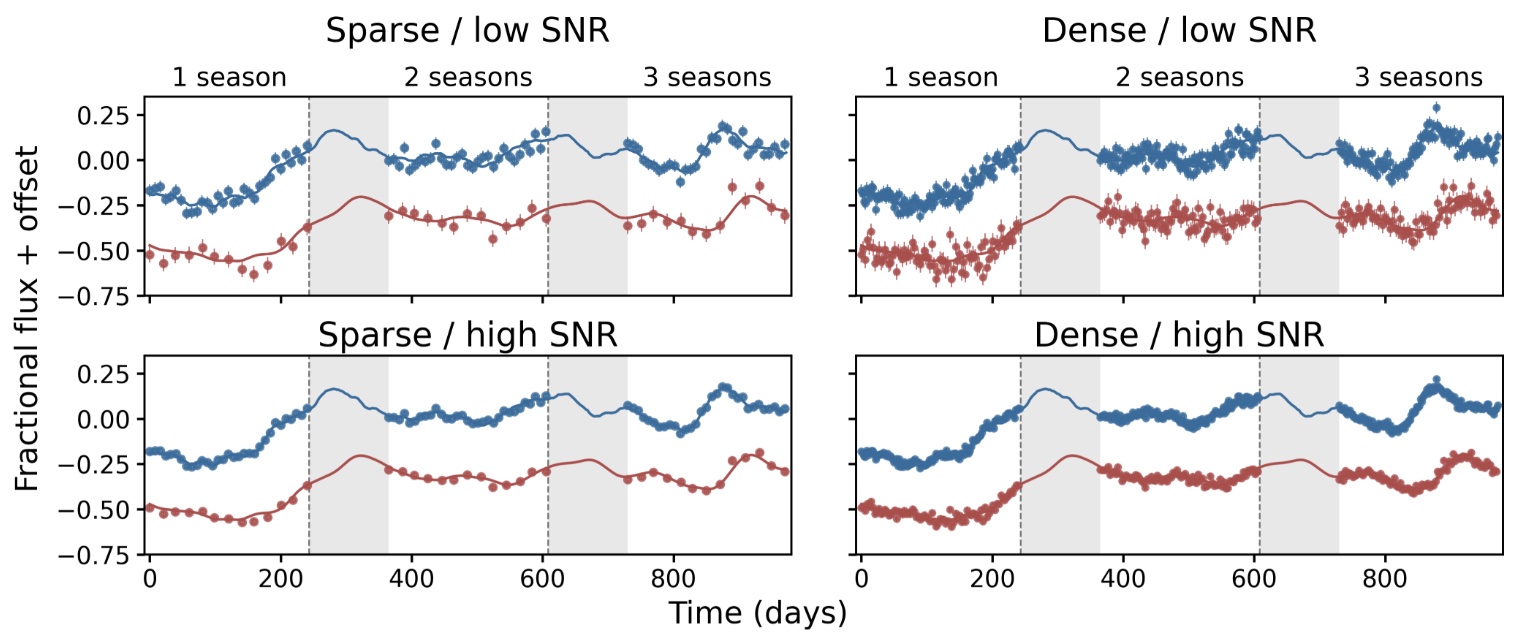}
\caption{
Illustration of the paired simulation design using
one replicate generated under a CARMA$(2,0)$ continuum
model and a Gaussian transfer function with a true
mean lag of 40 days.
The blue and red solid curves represent the latent
continuum and response processes, respectively,
and the points with error bars represent their
observed measurements.
The response light curves are vertically shifted
for visual clarity.
The four panels correspond to the factorial
combination of two sampling cadences and two SNR
levels.
The shaded regions indicate seasonal gaps, and
the vertical dashed lines indicate the endpoints
of the one- and two-season observing baselines.
All 12 observing conditions share the same
underlying realization of the latent processes.}
\label{fig:sim_data}
\end{center}
\end{figure*}

We consider 12 observing conditions arising from
three observing baselines (one, two, and three
observing seasons), two sampling cadences (dense
and sparse), and two SNR levels (high and low).
In choosing these settings, we use selected
reverberation-mapping data sets as observational
references: RM~840 from the SDSS-RM project \citep{shen2024},
HST observations of Mrk~817 from the AGN STORM~2
campaign \citep{2023ApJ...948...85H}, and 32 data sets
from the Seoul National University AGN Monitoring
Project \citep{2024ApJ...962...67W}.
Rather than reproducing the observing conditions
of these particular data sets, we aim to construct
a realistic yet contrasting range of observing
conditions for our controlled simulation study.

Each observing season spans approximately two-thirds
of a year (243 days), with consecutive seasons
separated by a 122-day seasonal gap.
Relative to the true mean lag of 40 days, a single
season provides a baseline of approximately six times
the lag, while the seasonal gap is approximately
three times the lag.
Increasing the number of observing seasons allows us
to investigate how extending the temporal coverage,
despite substantial seasonal gaps, improves the
recovery of the lag and the underlying stochastic
properties of the continuum process.

For the dense sampling cadence, the nominal sampling
intervals of the continuum and response light curves
are 2 and 3 days, respectively, comparable to the
approximately two-day median sampling intervals
of the HST observations of Mrk~817.
These intervals provide temporal resolution
substantially finer than the true mean lag of 40 days.
For the sparse sampling cadence, we increase these
intervals to 8 and 20 days, respectively, representing
less favorable sampling conditions than those
typically observed in the SAMP data sets, whose
median sampling intervals across the 32 data sets
are approximately 4 and 14 days for the continuum
and response, respectively.
In particular, the sparse response sampling interval
corresponds to half the true mean lag, potentially
making it difficult to distinguish different
transfer-function shapes.

For the high SNR level, we set the continuum and
response SNRs at 80 and 60, respectively, motivated
by high-quality observations such as those of
Mrk~817, whose median SNRs are approximately
128 and 80, respectively.
For the low SNR level, we reduce these values to
30 and 20, respectively, comparable to the lower
end of the SNR distributions among the 32 SAMP
data sets.
These two SNR levels allow us to investigate how
measurement uncertainties affect the information
available for distinguishing competing continuum
models and transfer functions.
The detailed observing conditions are summarized
in Table~\ref{tab:observing_conditions}.

\begin{table}[t]
\centering
\caption{
Observing conditions considered in the simulation study.
The factorial combination of three observing baselines,
two sampling cadences, and two SNR levels produces
12 observing conditions.
The reported baselines and sampling intervals are
nominal values.
The abbreviations cont.\ and resp.\ denote the
continuum and response light curves, respectively.}
\label{tab:observing_conditions}
\begin{tabular}{lll}
\hline\hline
Factor & Level & Specification \\
\hline
Observing & 1 season   & 243 days (2/3 of a year)\\
                   baseline & 2 seasons  & 608 days (122-day seasonal gap)\\
                   & 3 seasons  & 973 days (two 122-day gaps)\\
\hline
Sampling   & Dense  & 2 days (cont.), 3 days (resp.) \\
   cadence        & Sparse & 8 days (cont.), 20 days (resp.)\\
\hline
SNR 
                   & High   & 80 (cont.), 60 (resp.) \\
                 & Low    & 30 (cont.), 20 (resp.)\\
\hline
\end{tabular}
\end{table}

For each of the three generating continuum models,
we independently simulate five realizations of the
latent continuum process on a common, densely sampled
time grid with a spacing of 0.5 days spanning three
observing seasons.
For each continuum realization, we generate five
corresponding latent response processes by numerically
convolving the continuum with the five generating
transfer functions, with the convolution weights
normalized to sum to one.
We set the mean flux levels such that the ratio of
the stationary standard deviation to the mean flux
is 0.15 for the continuum, and the ratio of the
empirical standard deviation to the mean flux
is 0.10 for the response.

To generate irregularly sampled observations, we
randomly perturb regularly spaced observing times
under the dense sampling condition by up to
12\% of the nominal cadence in either direction,
using a uniform distribution.
The sparse observing times are selected from the
dense observing times by choosing those closest to
the nominal sparse observing times.
The latent fluxes at these irregular observing times
are obtained by linear interpolation.
We then add Gaussian measurement errors with constant
standard deviations within each light curve, determined
by dividing the specified mean flux levels by the
corresponding SNRs.

Each pair of latent processes is used to generate
12 observed pairs of light curves by applying the
corresponding observing windows, sampling cadences,
and measurement noise levels.
The standardized measurement errors at shared
observing times are identical across observing
conditions, with their amplitudes adjusted according
to the SNRs.
Figure~\ref{fig:sim_data} illustrates this paired
simulation design. 
By sharing the underlying latent processes,
observing times, and standardized measurement
errors where applicable,  we can investigate the effects of observing
conditions while controlling for realization-to-realization
variability.

The 15 generating model combinations with five replicates
each produce 75 pairs of latent processes.
Observing each pair under 12 different conditions
yields a total of 900 simulated data sets.
For each data set, we fit all 15 model combinations,
resulting in a total of 13,500 model fits.
All model fits use the consistent detrending,
prior specification, and nested-sampling procedures
described in Section~\ref{sec:method}, allowing us
to focus on the effects of continuum and
transfer-function assumptions.

\begin{figure*}
\begin{center}
\includegraphics[width=0.95\textwidth]{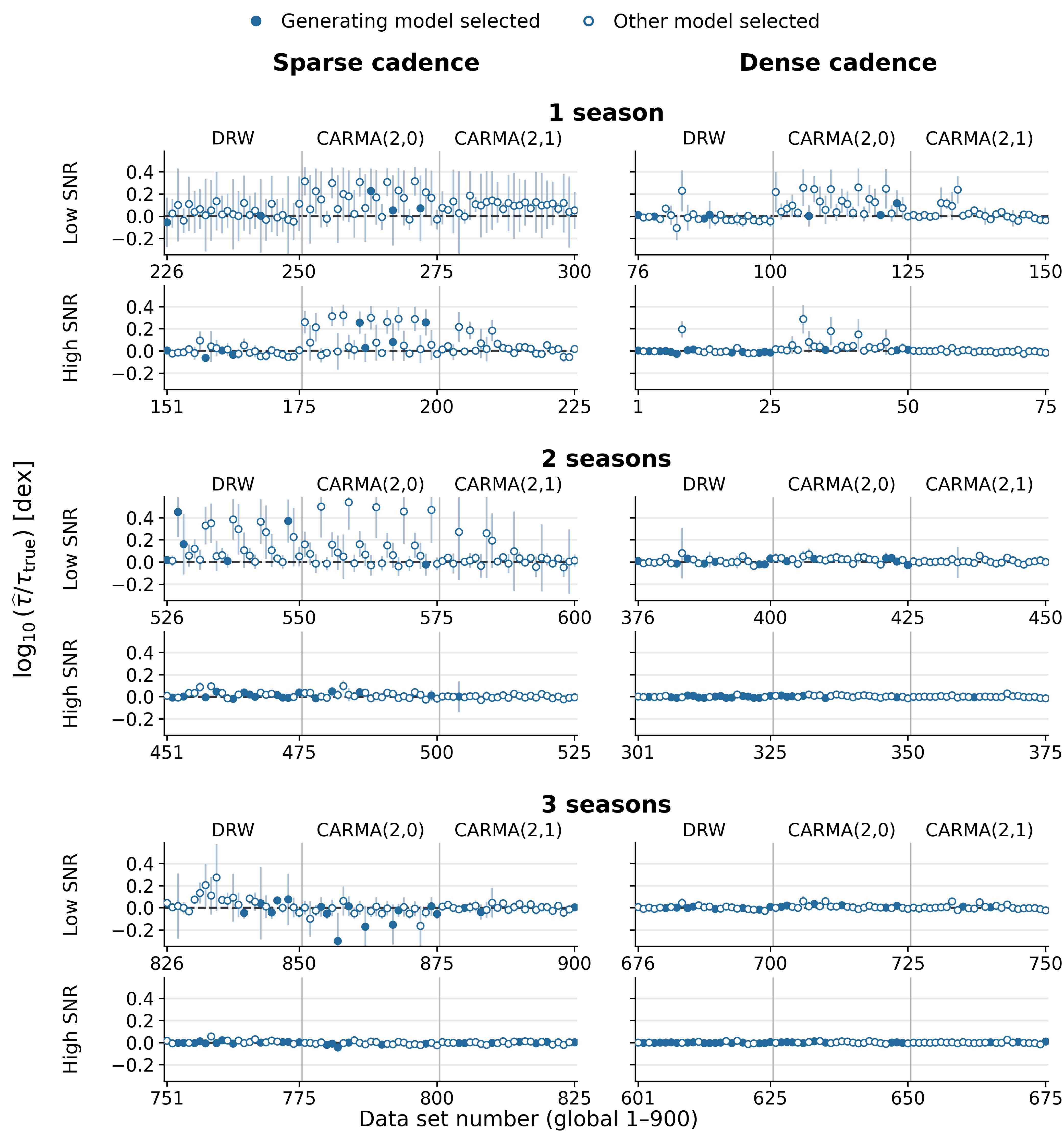}
\caption{
Recovery of the true mean lag under the model with the
highest Bayesian evidence for each of the 900 simulated
data sets. The 12 panels correspond to the factorial
combination of three observing baselines, two sampling
cadences, and two SNR levels.
Each panel contains 75 data sets, grouped by the
generating continuum model in the order of DRW,
CARMA$(2,0)$, and CARMA$(2,1)$, as separated by
the vertical solid lines.
Within each continuum model, the 25 data sets are
ordered by the generating transfer function
(Dirac delta, top-hat, Gaussian, SkewG5, and SkewG7),
with five consecutive replicates per transfer function.
The points represent the logarithmic ratios of the
posterior mean lag estimates to the true mean lag
($\tau_{\rm true}=40$ days). The error bars represent one posterior standard
deviation on the logarithmic scale, approximated
using the delta method and clipped at the plot boundaries.
Filled circles indicate that the evidence-selected
model coincides with the generating model, whereas
open circles indicate otherwise.
The horizontal dashed lines indicate perfect lag
recovery.}
\label{fig:sim_result1}
\end{center}
\end{figure*}

\subsection{Lag Recovery}\label{sec:lag_recovery}

For each of the 900 simulated data sets, we select
the model combination with the largest estimated
Bayesian evidence among the 15 fitted combinations.
Let $\widehat{\tau}_{\rm best}$ denote the posterior
mean of the time lag $\tau$ under the evidence-selected
model. We assess the accuracy of lag recovery using
the logarithmic ratio $\log_{10}
\left(
\widehat{\tau}_{\rm best}/\tau_{\rm true}
\right),$
where $\tau_{\rm true}=40$ days.
A value of zero indicates exact recovery of the
generating mean lag, while positive and negative
values indicate overestimation and underestimation,
respectively.

\subsubsection{Effects of Observing Conditions}

Figure~\ref{fig:sim_result1} shows the resulting
lag estimates under the 12 observing conditions.
The filled circles indicate cases in which the
evidence-selected model combination coincides with
the generating model combination, whereas the open
circles indicate cases in which at least one of
the two modeling assumptions differs from its
generating counterpart.
The vertical bars represent the posterior standard
deviations on the logarithmic scale, approximated
using the delta method.
The paired simulation design allows us to directly
compare lag recovery across panels while controlling
for variability in the latent processes across replicates.
Within each observing baseline, comparisons between
the first and second rows reveal the effects of
increasing the SNR levels, whereas comparisons between
the first and second columns reveal the effects of
increasing the sampling cadence.
Similarly, comparisons across the three observing
baselines under the same cadence and SNR levels
reveal the effects of extending the temporal coverage.

As expected, lag recovery generally improves with
longer observing baselines, denser sampling, and
higher SNRs.
Table~\ref{tab:lag_recovery} quantifies these
improvements in terms of lag-estimation accuracy
and precision.
Averaged over the other observing factors, the mean
absolute error (MAE) decreases from 7.23 to 1.73 days
as the observing baseline increases from one to
three seasons, from 7.21 to 2.26 days as the sampling
cadence becomes denser, and from 7.01 to 2.45 days
as the SNR levels increase.
Similar improvements are observed in estimation
precision, as indicated by the average posterior
standard deviations.

With only one observing season, some lag estimates
are more than twice the true mean lag (approximately
0.3 dex), particularly under sparse sampling.
These discrepancies are especially noticeable for
data generated from the CARMA$(2,0)$ continuum model,
for which the MAE is 13.44 days, compared with
3.28 days for DRW and 4.98 days for CARMA$(2,1)$.
Under sparse sampling and low SNR, the MAE for
CARMA$(2,0)$ is consistently around 19 days across
all five generating transfer functions.
One possible explanation is that the CARMA$(2,0)$
continuum suppresses high-frequency variability more
strongly than the other two continuum models, as
reflected in its $f^{-4}$ rather than $f^{-2}$
asymptotic PSD decay (Figure~\ref{fig:psds}).
The resulting smoother continuum light curves may
provide fewer distinct temporal features for
constraining the lag, particularly with a short
observing baseline.
With three observing seasons, however, the MAE
for CARMA$(2,0)$ decreases to 4.45 days even under
sparse sampling and low SNR, comparable to the
MAE of 4.38 days across all generating model
combinations under the same observing condition.
Under the most favorable observing condition (three seasons, dense sampling, and high SNR), the overall MAE is only 0.44 days, with all 75 lag estimates within 2.47 days of the true mean lag.

However, under sparse sampling and low SNR,
extending the observing baseline from one to two
seasons increases the MAE from 11.39 to 16.49 days,
with the largest overestimation reaching 98.39 days
(0.539 dex).
Among the 75 data sets under this two-season observing
condition, 17 yield lag estimates that exceed the
true mean lag by more than 20 days.
These large discrepancies are concentrated in
particular replicates rather than particular
generating transfer functions.
For example, all five data sets generated using
the fourth replicate of the CARMA$(2,0)$ continuum
with different transfer functions yield
overestimations exceeding 74 days.
Moreover, in 14 of these 17 cases, the generating
continuum model is correctly selected by Bayesian
evidence, with the entire generating model
combination correctly selected in two cases.
These results suggest that particular realizations
of the latent processes under unfavorable observing
conditions can lead to large lag-estimation errors,
even when the generating continuum model and transfer
function are correctly identified.

\begin{table}[t]
\centering
\caption{
Lag-estimation accuracy and precision under the
12 observing conditions, each involving 75 simulated
data sets.
For the posterior mean lag estimates under the
evidence-selected models, we report the mean
absolute error (MAE) and maximum absolute error
(Max.\ Error) relative to the true mean lag of
40 days, together with the average posterior
standard deviation (Mean SD).
All reported statistics are expressed in days.
}
\label{tab:lag_recovery}
\setlength{\tabcolsep}{3.5pt}
\begin{tabular}{cllrrr}
\hline\hline
Seasons & Cadence & SNR & MAE & Max.\ Error & Mean SD \\
\hline
1 & Sparse & Low  & 11.39 & 42.73 & 24.51 \\
  & Dense  & Low  &  6.76 & 32.74 &  7.55 \\
  & Sparse & High &  8.13 & 44.02 &  7.61 \\
  & Dense  & High &  2.65 & 37.63 &  2.65 \\
\hline
2 & Sparse & Low  & 16.49 & 98.39 & 20.56 \\
  & Dense  & Low  &  1.88 &  8.21 &  2.89 \\
  & Sparse & High &  1.92 & 10.15 &  2.42 \\
  & Dense  & High &  0.63 &  2.83 &  0.73 \\
\hline
3 & Sparse & Low  &  4.38 & 35.26 &  7.97 \\
  & Dense  & Low  &  1.17 &  6.07 &  1.89 \\
  & Sparse & High &  0.94 &  5.58 &  1.63 \\
  & Dense  & High &  0.44 &  2.47 &  0.61 \\
\hline
\end{tabular}
\end{table}

\subsubsection{Relationship Between Lag and Model Recovery}

A particularly interesting finding is that accurate
lag recovery does not necessarily require accurate
model recovery.
Among the 900 simulated data sets, the generating
model combination is correctly selected for 183
data sets (20.3\%).
The MAE of the evidence-selected lag estimates is
2.85 days for these 183 data sets, compared with
5.21 days for the remaining 717 data sets.
Even among these 717 data sets, however, 532
lag estimates (74.2\%) are within 10\% of the true
mean lag, with an MAE of only 1.24 days across
these 532 estimates, as reflected by many open
circles near zero in Figure~\ref{fig:sim_result1}.
Under favorable observing conditions, the difference
in lag-estimation accuracy between the correctly
and incorrectly selected models becomes considerably
smaller.
For example, with two observing seasons, dense
sampling, and high SNR, the MAE is 0.66 days
for the correctly selected model combinations
and 0.62 days for the incorrectly selected ones.

Another notable example concerns data generated
from the CARMA$(2,1)$ continuum model, for which
the generating model combination is correctly
selected for only 17 of the 300 data sets, yet
83.4\% of the lag estimates under the incorrectly
selected models are within 10\% of the true mean lag.
Conversely, as discussed above, correct identification
of the generating model combination does not
necessarily guarantee accurate lag recovery,
particularly when the available observations
provide limited information about the lag.
These results suggest that the statistical information
required to estimate the mean lag may differ from
that required to distinguish the underlying continuum
models and transfer functions.
Consequently, limited ability to distinguish competing
models does not necessarily invalidate the corresponding
lag estimates.
Nevertheless, recovering the underlying continuum
properties and transfer-function shapes may itself
be scientifically informative, motivating our
investigation of model recovery in the following
subsection.

\subsection{Model Recovery}\label{sec:model_recovery}

We next investigate the ability of Bayesian evidence
to identify the generating continuum models and
transfer functions. For each simulated data set,
we examine whether the continuum model and transfer
function of the evidence-selected model combination
coincide with their respective generating counterparts.
Overall, the generating continuum model is correctly
identified in 529 of the 900 data sets (58.8\%),
while the generating transfer function is correctly
identified in 359 data sets (39.9\%).
The recovery rates, however, vary substantially
across generating models and observing conditions.
For the continuum models, the recovery rates of
the DRW and CARMA$(2,0)$ models are 80.0\% and
88.0\%, respectively, whereas that of the
CARMA$(2,1)$ model is only 8.3\%.
In particular, 91.0\% of the data sets generated
from the CARMA$(2,1)$ model favor a DRW continuum
model in terms of Bayesian evidence.
To understand this seemingly puzzling result,
we examine model recovery under individual
observing conditions.

\begin{figure*}[t]
\begin{center}
\includegraphics[width=\textwidth]{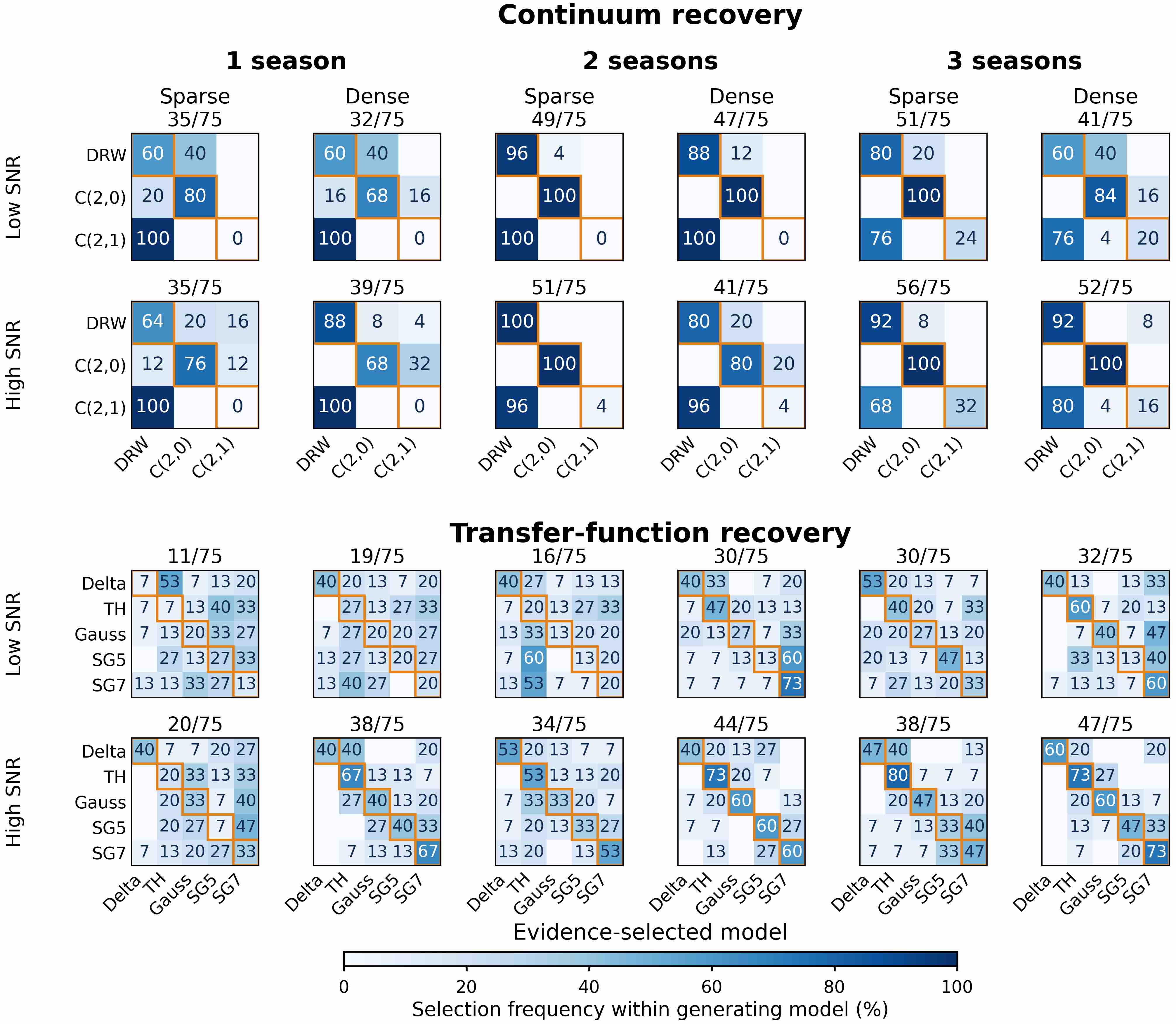}
\centering
\caption{
Recovery of the generating continuum models (upper
two rows) and transfer functions (lower two rows)
under the 12 observing conditions.
The three pairs of columns correspond to one, two,
and three observing seasons, with sparse and dense
sampling within each pair.
For both types of model recovery, the upper and lower
rows correspond to low and high SNR, respectively.
The rows and columns of each confusion matrix
represent the generating and evidence-selected
models, respectively.
The numbers and color intensities indicate the
selection frequencies in percentages, normalized
within each generating model.
The diagonal cells outlined in orange indicate
correct model recovery, and the numbers above each
matrix indicate the number of correctly recovered
models out of 75 data sets.
For brevity, C$(2,0)$ and C$(2,1)$ denote
CARMA$(2,0)$ and CARMA$(2,1)$, respectively,
and TH, Gauss, SG5, and SG7 denote top-hat,
Gaussian, SkewG5, and SkewG7, respectively.}
\label{fig:sim_result2}
\end{center}
\end{figure*}

The first two rows of panels in
Figure~\ref{fig:sim_result2} summarize continuum
model recovery under the 12 observing conditions.
The recovery of the generating CARMA$(2,1)$ model
is especially difficult with short observing
baselines: its recovery rate increases from
0\% with one observing season to 2\% with two
seasons and 23\% with three seasons, as shown
in the last row of each confusion matrix.

\begin{figure}
\begin{center}
\includegraphics[width=\columnwidth]{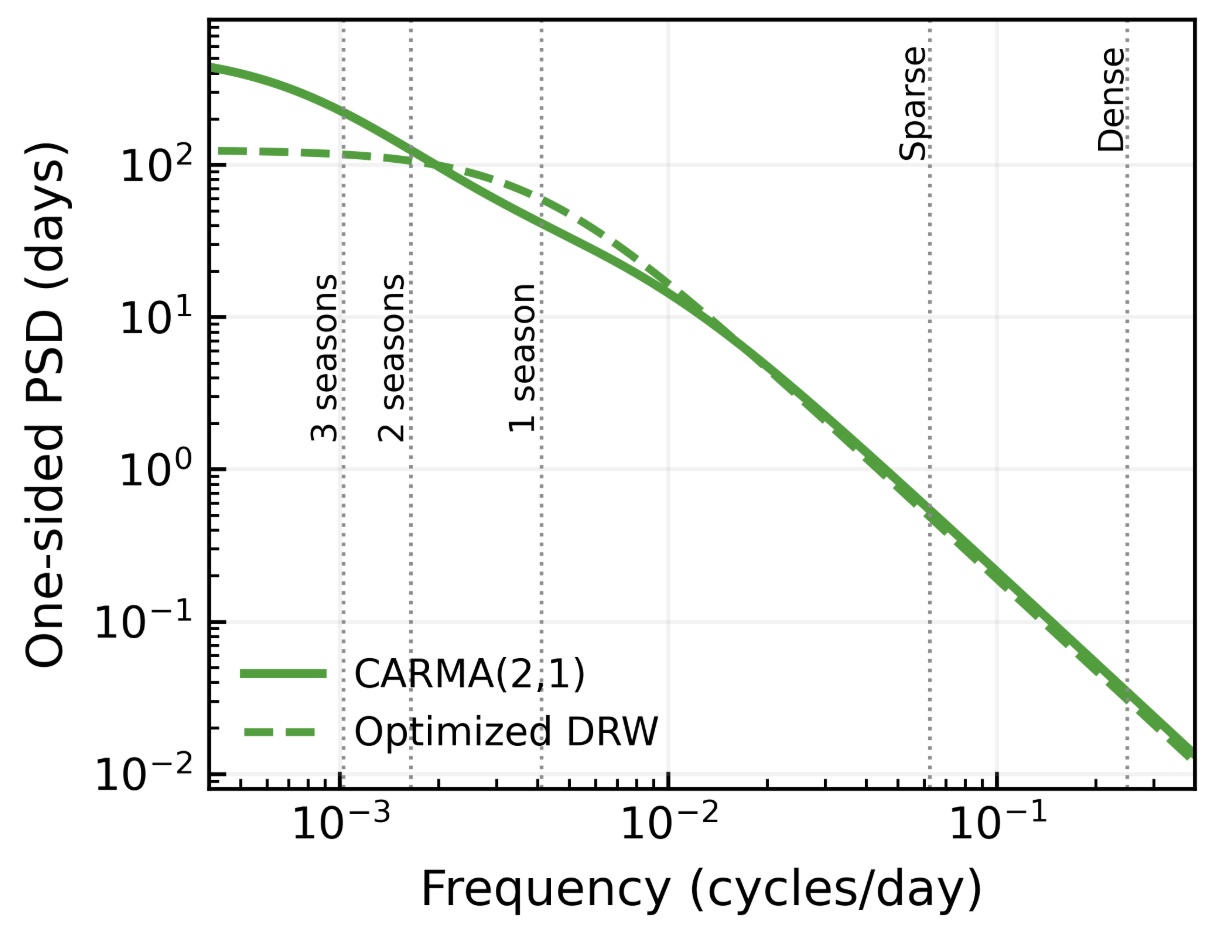}
\caption{
Comparison of the PSD of the generating CARMA$(2,1)$
process with that of its optimized DRW approximation.
The characteristic timescale and stationary variance
of the approximating DRW process are chosen to
minimize the sum of squared differences between the
two logarithmic PSDs over the nominal frequency range
corresponding to three observing seasons and dense
continuum sampling, using equally spaced frequencies
on the logarithmic scale.
The vertical lines indicate the nominal lower
frequency boundaries, $1/T$, for the three observing
baselines and the nominal upper frequency boundaries,
$1/(2\delta t)$, for the two continuum sampling
cadences, where $T$ is the observing baseline and
$\delta t$ is the sampling cadence.
The discrepancy between the two PSDs becomes more
pronounced toward lower frequencies, which are more
accessible with longer observing baselines.}
\label{fig:sim_result2psd}
\end{center}
\end{figure}

To investigate the reason for this pattern,
we compare the PSD of the generating CARMA$(2,1)$
process with that of a DRW process whose parameters
are chosen to approximate the CARMA$(2,1)$ PSD.
As shown in Figure~\ref{fig:sim_result2psd},
the two PSDs are similar over a substantial
range of frequencies accessible under the
observing conditions considered here.
Their discrepancies become more pronounced
toward lower frequencies, which can be better constrained by longer observing baselines.
This provides a possible explanation for the
improved recovery of the generating CARMA$(2,1)$
model with three observing seasons.

When the available observations provide little
information to distinguish these two continuum
models, Bayesian evidence may favor the simpler
DRW model, which has two fewer model parameters,
because the additional flexibility of the
CARMA$(2,1)$ model does not necessarily lead
to a sufficiently large improvement in its
description of the observed variability.
The low recovery rate of the generating
CARMA$(2,1)$ model should therefore be interpreted
in light of its particular generating parameters
and the observing conditions, rather than as
a general limitation of higher-order CARMA
models or Bayesian model comparison.

The recovery of the generating transfer function
is generally more challenging than that of the
generating continuum model.
Across all observing conditions, the recovery rates
are 41.7\%, 47.2\%, 35.0\%, 29.4\%, and 46.1\%
for the Dirac delta, top-hat, Gaussian, SkewG5,
and SkewG7 transfer functions, respectively.
As shown in the last two rows of panels in
Figure~\ref{fig:sim_result2}, transfer-function
recovery generally improves with more favorable
observing conditions.
For example, averaging over the remaining observing
conditions, the recovery rate increases from
29.3\% with one observing season to 49.0\%
with three seasons.

\begin{figure}
\begin{center}
\includegraphics[width=\columnwidth]{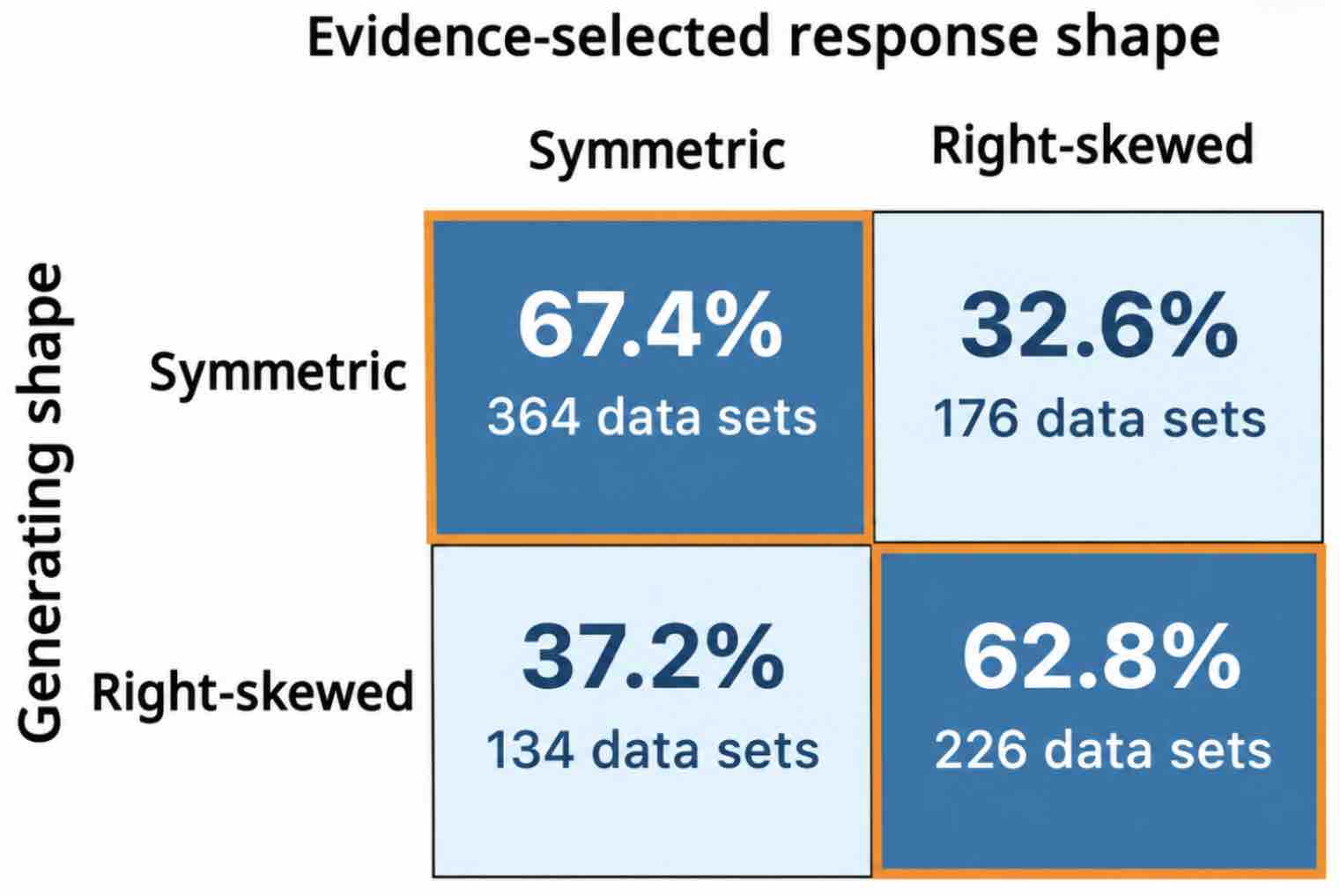}
\caption{
Recovery of symmetric and right-skewed transfer
functions across all 900 simulated data sets.
The Dirac delta, top-hat, and Gaussian transfer
functions are grouped into the symmetric category,
while SkewG5 and SkewG7 are grouped into the
right-skewed category.
The rows and columns represent the generating
and evidence-selected response shapes, respectively.
The percentages are normalized within each
generating category, with the corresponding
numbers of data sets shown below them.
The diagonal cells outlined in orange indicate
correct identification of the response category.}
\label{fig:sim_result2asym}
\end{center}
\end{figure}

A particularly interesting finding concerns the
recovery of right-skewed transfer functions.
Although the two right-skewed transfer functions
are frequently selected in place of one another,
Bayesian evidence can identify right-skewed responses
even when the exact right-skewed transfer function
is not recovered.
Among the 360 data sets generated with either
SkewG5 or SkewG7, the exact generating transfer
function is recovered in only 37.8\% of the
data sets, whereas either of the two right-skewed
transfer functions is selected in 62.8\% of
the data sets.
However, as shown in Figure~\ref{fig:sim_result2asym},
a right-skewed transfer function is also incorrectly
selected for 32.6\% of the data sets generated
with symmetric transfer functions.

The ability to distinguish between symmetric and
right-skewed transfer functions generally improves
with longer observing baselines, denser sampling,
and higher SNR. All three factors increase
the correct identification rate of right-skewness
while decreasing its false identification rate
on average.
Under the most favorable observing condition
(three seasons, dense sampling, and high SNR),
these rates are 86.7\% and 13.3\%, respectively.
These results suggest that, under the generating models considered here, the asymmetry of the transfer function can be more reliably recovered than its exact functional form.

The ability to recover transfer-function asymmetry
is of potential astrophysical interest because
the shape of the transfer function can reflect
the geometry and viewing inclination of the
reprocessing region.
For example, under a flat accretion-disc model,
increasing the inclination can produce a broader
and more skewed transfer function without changing
the mean lag \citep{2023MNRAS.519.2754S}.
Thus, recovering the asymmetry of the transfer
function may provide complementary information
about the geometry and spatial distribution of
the reprocessing material beyond that provided
by the mean lag alone \citep{li2016}.
However, different physical configurations can
produce similar distributions of time delays,
and interpreting the recovered asymmetry generally
requires additional physical assumptions
\citep{mangham2019}.

The preceding results illustrate that distinguishing
a CARMA$(2,1)$ continuum from a DRW continuum
can be challenging and that recovering the exact
functional form of a right-skewed transfer function
can be more difficult than recovering its asymmetry.
These findings raise a question of practical
importance: To what extent do lag estimates
depend on modeling assumptions that the observed
light curves cannot readily distinguish?

\subsection{Sensitivity of Lag Estimates to Modeling Assumptions}
\label{sec:sensitivity}

To investigate the practical consequences of
departing from the generating modeling assumptions,
we quantify the variability of lag estimates
across all 15 model combinations fitted to each
simulated data set.

Let $\widehat{\tau}_{ij}$ denote the posterior mean
of the time lag under the $i$th continuum model
and the $j$th transfer function, where $i=1,2,3$
and $j=1,\ldots,5$.
Treating the continuum model and transfer function
as two factors in a balanced factorial design
\citep{Montgomery2019}, we define two sensitivity
measures based on the notion of total effects in
variance-based sensitivity analysis
\citep{HommaSaltelli1996}:
\begin{align}
S_C &=
\left\{
\frac{1}{15}
\sum_{i=1}^{3}\sum_{j=1}^{5}
(\widehat{\tau}_{ij}-\widehat{\tau}_{\cdot j})^2
\right\}^{1/2},
\label{eq:continuum_sensitivity}\\
S_T &=
\left\{
\frac{1}{15}
\sum_{i=1}^{3}\sum_{j=1}^{5}
(\widehat{\tau}_{ij}-\widehat{\tau}_{i\cdot})^2
\right\}^{1/2},
\label{eq:transfer_sensitivity}
\end{align}
where $\widehat{\tau}_{\cdot j}$ and
$\widehat{\tau}_{i\cdot}$ denote the averages
of $\widehat{\tau}_{ij}$ over the continuum models
and transfer functions, respectively. These measures assign equal weight to the competing
model combinations, regardless of their Bayesian
evidence, because our objective is to quantify how
lag estimates change across modeling assumptions
rather than to account for uncertainty in model
selection.

Unlike posterior standard deviations, which quantify
lag-estimation uncertainty conditional on a particular
model, $S_C$ and $S_T$ quantify the variability of
posterior mean lag estimates across competing models. The first measure, $S_C$, quantifies the variability
in lag estimates across continuum models while
holding the transfer function fixed, by taking
the square root of the average variance across
all five transfer functions.
Similarly, $S_T$ quantifies the variability in
lag estimates across transfer functions while
holding the continuum model fixed.
In terms of a factorial variance decomposition,
these measures can be expressed as
$S_C=\sqrt{V_C+V_{CT}}$ and
$S_T=\sqrt{V_T+V_{CT}}$, where $V_C$ and $V_T$
denote the variance contributions of the continuum
and transfer-function main effects, respectively,
and $V_{CT}$ denotes that of their interaction.
Both measures incorporate the interaction effect
because the effect of changing one modeling
assumption may depend on the choice of the other.
Both measures are expressed in units of days,
making the magnitude of sensitivity directly
interpretable.

\begin{figure}
\begin{center}
\includegraphics[width=\columnwidth]{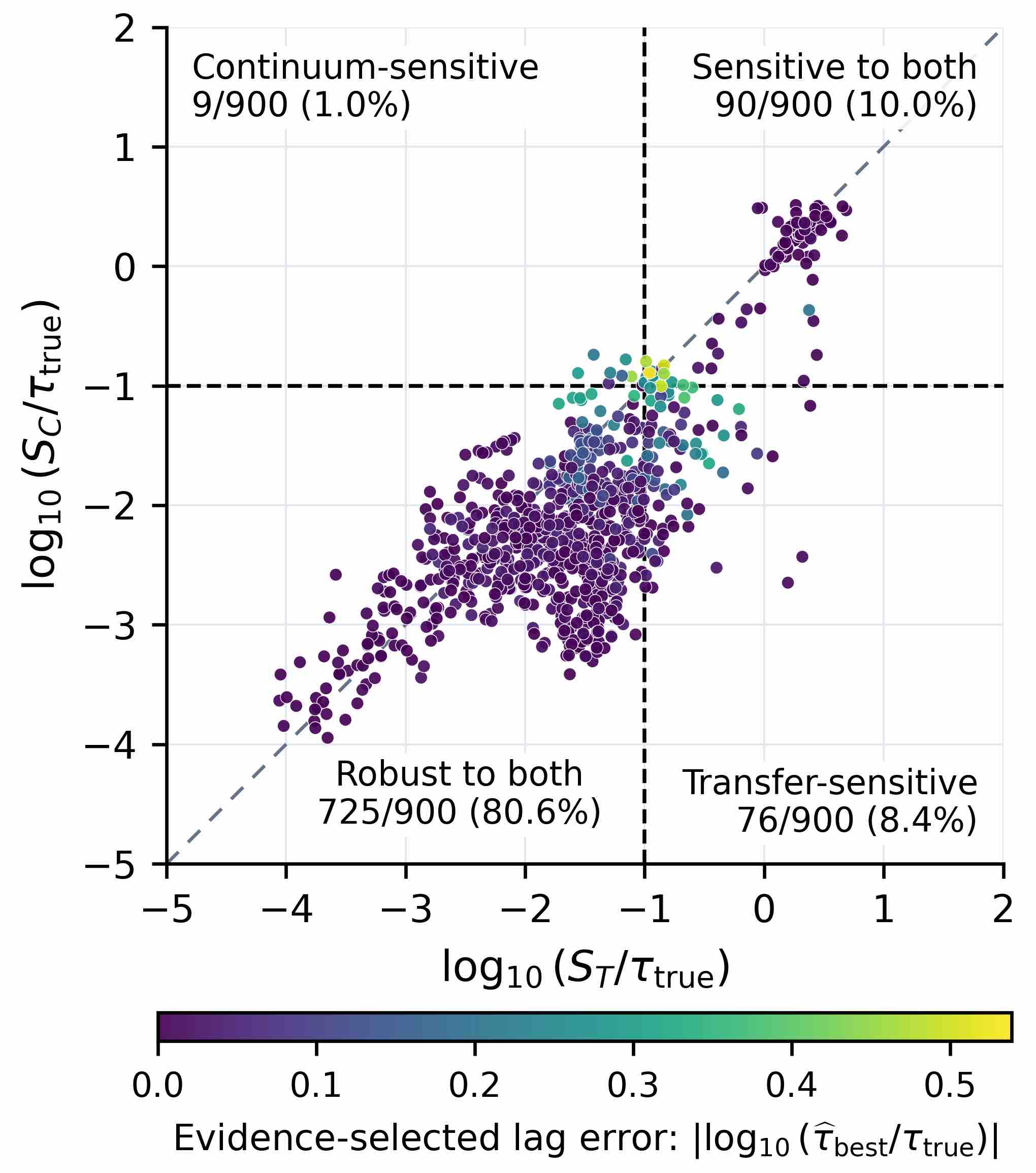}
\caption{
Sensitivity of posterior mean lag estimates to
continuum-model and transfer-function assumptions
across all 900 simulated data sets.
Each point represents one data set, with the
horizontal and vertical coordinates indicating
the transfer-function sensitivity $S_T$ and
continuum sensitivity $S_C$, respectively,
on a logarithmic scale relative to the true
mean lag $\tau_{\rm true}=40$ days.
The horizontal and vertical dashed lines
correspond to a sensitivity threshold of
$0.1\tau_{\rm true}=4$ days, dividing the
data sets into four sensitivity categories.
The number and percentage of data sets in
each category are shown within the corresponding
quadrant.
The diagonal dashed line indicates equal
sensitivity to the two modeling assumptions.
The color of each point represents the absolute
logarithmic error of the posterior mean lag
estimate under the evidence-selected model,
$|\log_{10}(\widehat{\tau}_{\rm best}/
\tau_{\rm true})|$,
with darker colors indicating more accurate
lag estimates.
}
\label{fig:sim_result3}
\end{center}
\end{figure}

\begin{table}[t]
\centering
\caption{
Summary of sensitivity, generating and observing
properties, and lag estimation performance across
the four sensitivity categories.
Panel A summarizes the number of data sets and
their sensitivities within each category.
Entries in Panels B and C are percentages
normalized within each row.
Panel D summarizes the performance of
evidence-based lag estimation and model selection
within each category.
Lag sensitivities and absolute lag errors are
expressed in days.
An accurate lag estimate is defined as a
posterior mean lag within four days of the
true mean lag.
Boldface highlights selected results discussed
in the text.
}
\label{tab:sim_result3summary}
\small
\setlength{\tabcolsep}{3.5pt}
\begin{tabular}{lrrrr}
\hline\hline
 & \multicolumn{4}{c}{Sensitivity category}\\
\cline{2-5}
 & Neither & $C$ only & $T$ only & Both\\
\hline
\multicolumn{5}{l}{\textit{A. Overall summary}}\\[2pt]
Number of data sets & 725 & 9 & 76 & 90\\
Percentage          & 80.6 & 1.0 & 8.4 & 10.0\\
Median $S_C$        & 0.17 & 4.85 & 1.06 & 65.52\\
Median $S_T$        & 0.88 & 2.58 & 6.55 & 74.53\\
\hline
\multicolumn{5}{l}{\textit{B. Generating properties (\%)}}\\[2pt]
\multicolumn{5}{l}{Continuum model}\\
\quad DRW          & 79.7 & 2.0 & 7.3 & 11.0\\
\quad CARMA$(2,0)$ & \textbf{87.0} & 0.3 & 7.0 & \textbf{5.7}\\
\quad CARMA$(2,1)$ & 75.0 & 0.7 & 11.0 & 13.3\\[2pt]
\multicolumn{5}{l}{Transfer function}\\
\quad delta    & 89.4 & 2.2 & 1.7 & 6.7\\
\quad Top-hat  & \textbf{49.4} & 0.6 & \textbf{31.7} & \textbf{18.3}\\
\quad Gaussian & 86.7 & 1.1 & 4.4 & 7.8\\
\quad SkewG5   & 86.7 & 0.6 & 3.3 & 9.4\\
\quad SkewG7   & 90.6 & 0.6 & 1.1 & 7.8\\
\hline
\multicolumn{5}{l}{\textit{C. Observing properties (\%)}}\\[2pt]
\multicolumn{5}{l}{Observing baseline}\\
\quad One season   & 81.7 & 1.0 & 14.7 & 2.7\\
\quad Two seasons  & 76.7 & 1.7 & 7.0 & \textbf{14.7}\\
\quad Three seasons& 83.3 & 0.3 & 3.7 & \textbf{12.7}\\[2pt]
\multicolumn{5}{l}{Sampling cadence}\\
\quad Sparse & 86.2 & 1.6 & 10.0 & 2.2\\
\quad Dense  & 74.9 & 0.4 & 6.9 & \textbf{17.8}\\[2pt]
\multicolumn{5}{l}{Signal-to-noise ratio}\\
\quad Low  & 87.1 & 1.6 & 7.3 & 4.0\\
\quad High & 74.0 & 0.4 & 9.6 & \textbf{16.0}\\
\hline
\multicolumn{5}{l}{\textit{D. Lag and model recovery}}\\[2pt]
Median abs.~error   & 1.28 & 27.31 & 7.33 & \textbf{0.60}\\
Mean abs.~error     & 3.13 & 28.45 & 14.57 & 6.93\\
Accurate lag (\%)   & \textbf{80.0} & 11.1 & 42.1 & \textbf{87.8}\\
Exact model (\%)    & 19.2 & 33.3 & 14.5 & 33.3\\
\hline\hline
\end{tabular}
\end{table}

Figure~\ref{fig:sim_result3} summarizes the
sensitivity of lag estimates across all 900
simulated data sets using the logarithmically
transformed relative sensitivity measures,
$\log_{10}(S_T/\tau_{\rm true})$ and
$\log_{10}(S_C/\tau_{\rm true})$.
We classify a data set as robust to a modeling
assumption if the corresponding sensitivity measure
does not exceed $0.1\tau_{\rm true}$, corresponding to four days. This threshold is also used to define the other three categories: sensitive exclusively to
the continuum-model assumption, sensitive
exclusively to the transfer-function assumption,
and sensitive to both assumptions.
The threshold is chosen arbitrarily to facilitate
interpretation rather than to serve as a
formal statistical decision rule.

The majority of the simulated data sets
(725 out of 900, or 80.6\%) are robust to
both modeling assumptions.
Among the remaining data sets, sensitivity
exclusively to the transfer-function assumption
(8.4\%) is more common than sensitivity
exclusively to the continuum-model assumption
(1.0\%), while 10.0\% are sensitive to both.
The median values of $S_C$ and $S_T$ across
all data sets are 0.24 and 1.19 days,
respectively.
These results indicate that, under the
generating models and observing conditions
considered here, mean lag estimates tend to
be more sensitive to transfer-function
assumptions than to continuum-model assumptions.

Table~\ref{tab:sim_result3summary} summarizes
the generating and observing properties of
the four sensitivity categories, along with
their lag and model recovery performance.
The proportion of data sets robust to both
modeling assumptions varies moderately across
the three generating continuum models, ranging
from 75.0\% for CARMA$(2,1)$ to 87.0\% for
CARMA$(2,0)$.
A more pronounced difference emerges across
the generating transfer functions.
While approximately 87--91\% of the data sets
generated with the Dirac delta, Gaussian,
SkewG5, and SkewG7 transfer functions are
robust to both modeling assumptions, the
corresponding proportion is only 49.4\%
for the top-hat transfer function.
Moreover, the top-hat transfer function
accounts for 75.0\% of the data sets sensitive
exclusively to transfer-function assumptions.
These findings motivate a closer examination
of how the characteristics of the generating
continuum model and transfer function jointly
affect the sensitivity of lag estimates.

The relationship between observing conditions
and sensitivity is somewhat unexpected.
Although sensitivity exclusively to the
transfer-function assumption becomes less
common as the observing baseline increases,
sensitivity to both modeling assumptions is
more prevalent under longer observing baselines,
denser sampling, and higher SNRs.
In particular, 67 of the 90 data sets sensitive
to both assumptions arise from two- or
three-season observations with dense sampling
and high SNRs.
Thus, observing conditions favorable for accurate lag estimation do not necessarily lead to lower sensitivity to modeling assumptions.

The increased prevalence of sensitivity to both
assumptions under favorable observing conditions
depends strongly on the generating continuum model.
With two or three observing seasons, dense sampling,
and high SNR, the proportion of data sets sensitive
to both assumptions is 52\% for DRW and 66\%
for CARMA$(2,1)$, compared with only 16\%
for CARMA$(2,0)$.
This contrast is particularly pronounced when
the generating transfer function is a top-hat,
with the corresponding proportions being 90\%,
100\%, and 10\%, respectively.
Moreover, among the data sets sensitive to both
assumptions, the median proportion of the total
variance attributable to the interaction between
the fitted continuum models and transfer functions
(i.e., $V_{CT}/(V_C+V_T+V_{CT})$)
is 41.9\% under these favorable observing conditions,
compared with 17.5\% under the remaining conditions.
These results suggest that the effect of observing
conditions on lag sensitivity depends on the
combination of generating continuum model and
transfer function, and that the increased sensitivity
is associated with a stronger interaction between
the fitted continuum models and transfer functions.

\begin{figure}
\begin{center}
\includegraphics[width=\columnwidth]{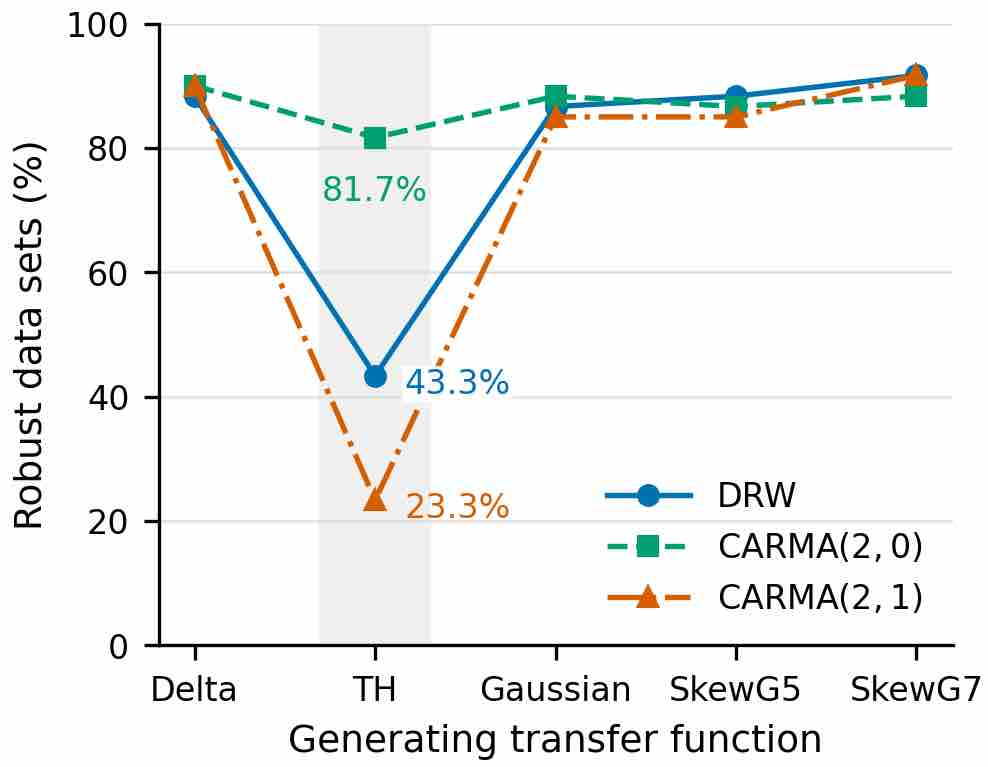}
\caption{
Proportion of simulated data sets robust to both
modeling assumptions for each combination of the
generating continuum model and transfer function.
Each point summarizes 60 data sets across
12 observing conditions and five replicates.
The shaded region highlights the top-hat transfer
function, for which the proportion of robust
data sets varies substantially across the three
generating continuum models.}
\label{fig:sim_result3interaction}
\end{center}
\end{figure}

To further investigate the interaction between
the generating continuum model and transfer
function, we examine the proportion of data sets
robust to both modeling assumptions for each
combination of the two generating factors in
Figure~\ref{fig:sim_result3interaction}.
A pronounced interaction between the two
generating factors emerges for the top-hat
transfer function.
Among the data sets generated with the other
four transfer functions, the proportions robust
to both modeling assumptions are remarkably
similar across the three continuum models,
ranging from 87.9\% to 88.8\%.
For the top-hat transfer function, however,
the corresponding proportions are 43.3\%,
81.7\%, and 23.3\% for DRW, CARMA$(2,0)$,
and CARMA$(2,1)$, respectively.
Thus, the differences in robustness across
the generating continuum models observed in
Table~\ref{tab:sim_result3summary} are largely
attributable to their interaction with the
top-hat transfer function.

These findings suggest that the sensitivity
associated with the top-hat transfer function
depends strongly on the stochastic properties
of the underlying continuum.
One possible explanation is the stronger
suppression of short-timescale variability
by the CARMA$(2,0)$ process compared with
the other two generating continuum processes,
as reflected in its steeper high-frequency
PSD decay, $f^{-4}$, in Figure~\ref{fig:psds}.
This suppression may reduce the differences
among responses generated under competing
transfer functions.

\begin{figure*}
\begin{center}
\includegraphics[width=0.95\textwidth]{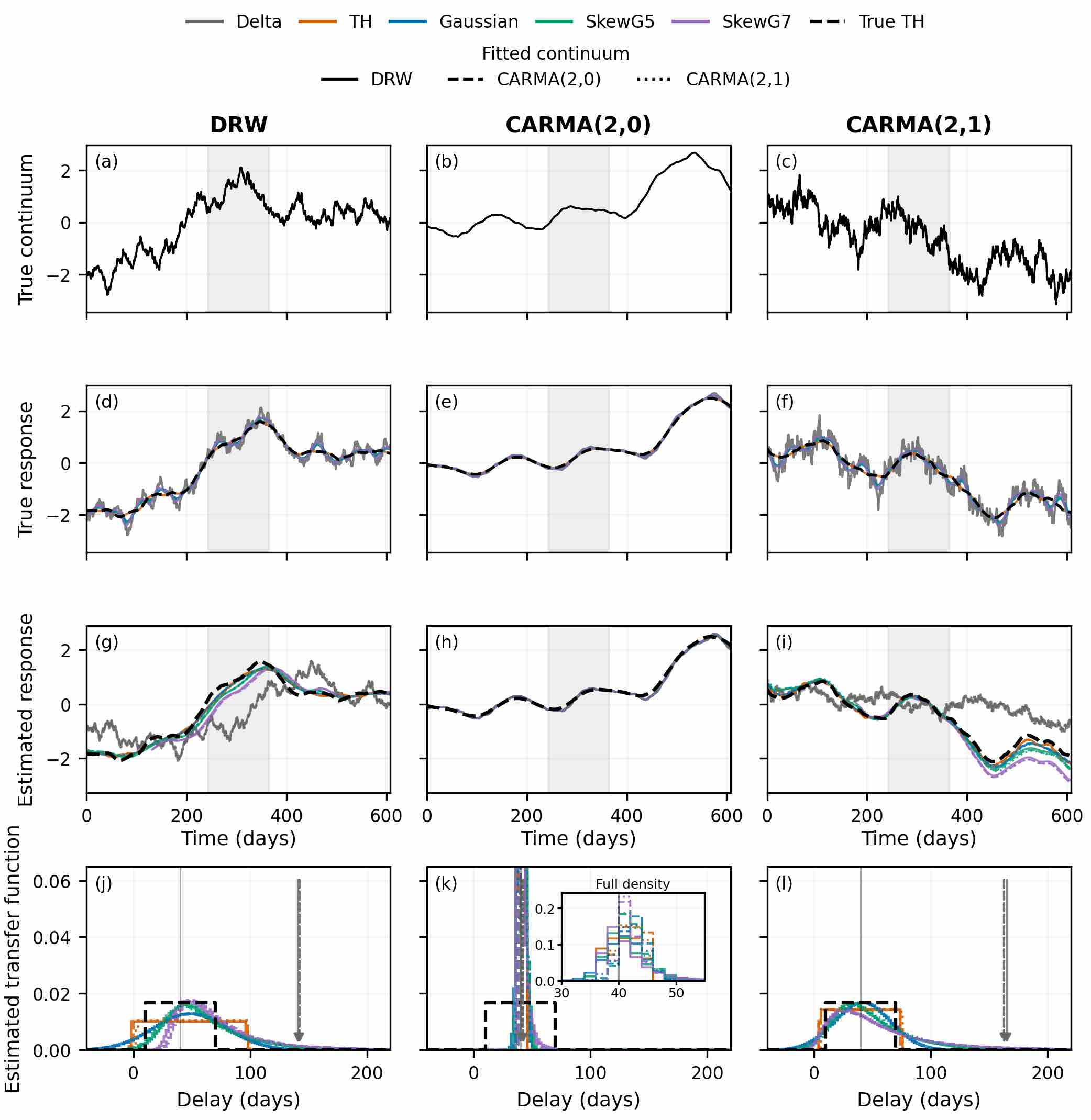}
\caption{
Illustration of the interaction between the
generating continuum model and transfer function
using three data sets generated with the top-hat
transfer function under identical observing
conditions (two seasons, dense cadence, and low S/N).
The columns correspond to the three generating
continuum models.
The first row shows the true continuum curves,
and the second row shows the five response curves
obtained by applying the five generating transfer
functions to the true continuum in each column.
The third row shows the 15 estimated response
curves obtained by convolving the true continuum
with the estimated transfer functions and scaling
by the estimated response amplitudes.
The fourth row shows the corresponding estimated
transfer functions in units of day$^{-1}$,
with arrows representing the Dirac delta
transfer functions.
The estimated quantities are constructed using
posterior mean parameter estimates from the
15 competing models fitted to each data set.
Colors distinguish the transfer functions,
and line styles in the bottom two rows
distinguish the fitted continuum models.
Black dashed curves in the bottom three rows
represent the true top-hat response or transfer
function.
The inset in panel (k) shows the full heights
of the estimated extended transfer functions.
The gray shaded regions indicate the seasonal gap.
}
\label{fig:sim_result3delta}
\end{center}
\end{figure*}

To illustrate this explanation,
Figure~\ref{fig:sim_result3delta} presents
three data sets generated with the top-hat
transfer function under identical observing
conditions but different continuum models.
These examples are selected such that the
lag estimates are robust to both modeling
assumptions under the generating CARMA$(2,0)$
model but sensitive only to the transfer-function
assumption under the other two generating
continuum models.
The first two rows show the true continuum
and the five response curves obtained by
applying the five generating transfer functions
to the same continuum within each column.
The differences among the five response
curves are considerably smaller under
CARMA$(2,0)$ than under DRW or CARMA$(2,1)$,
illustrating how the smoothness of the
underlying continuum can reduce the impact
of the transfer-function assumption on
the resulting response.

The third and fourth rows show the estimated
responses and transfer functions, respectively,
under the 15 competing models fitted to each
top-hat-generated data set.
The estimated responses are obtained by convolving
the true continuum with the estimated transfer
functions and scaling by the estimated response
amplitudes.
Under the generating CARMA$(2,0)$ model,
the estimated responses closely follow the
true top-hat response, although the estimated
transfer functions are substantially narrower
than the true top-hat transfer function.
In particular, even the three models combining
the Dirac delta transfer function with the
DRW, CARMA$(2,0)$, and CARMA$(2,1)$ continuum
models yield lag estimates close to the true
mean lag of 40 days.
In contrast, the corresponding models under
the generating DRW and CARMA$(2,1)$ processes
produce estimated responses that deviate
substantially from the true top-hat responses
(gray curves in panels (g) and (i)).
These discrepancies are accompanied by
substantial overestimation of the mean lag,
as indicated by the vertical downward arrows
in panels (j) and (l).
These examples suggest that smoother continuum
variability may facilitate robust estimation
of the mean lag while making the temporal
extent and shape of the transfer function
more difficult to resolve.

An important question is whether sensitivity to
modeling assumptions necessarily leads to poor
lag estimation.
The results in Table~\ref{tab:sim_result3summary}
suggest otherwise.
Among the 90 data sets sensitive to both
assumptions, the median values of $S_C$ and
$S_T$ are 65.52 and 74.53 days, respectively,
both exceeding the true mean lag of 40 days.
Nevertheless, the median absolute error of
the evidence-selected lag estimates is only
0.60 days, the smallest among the four
sensitivity categories.
Conversely, 20.0\% of the data sets classified
as robust to both modeling assumptions yield
evidence-selected lag estimates that deviate
from the true lag by more than four days.
These results highlight that robustness to
modeling assumptions and lag estimation
accuracy are distinct properties.

\begin{figure}
\begin{center}
\includegraphics[width=\columnwidth]{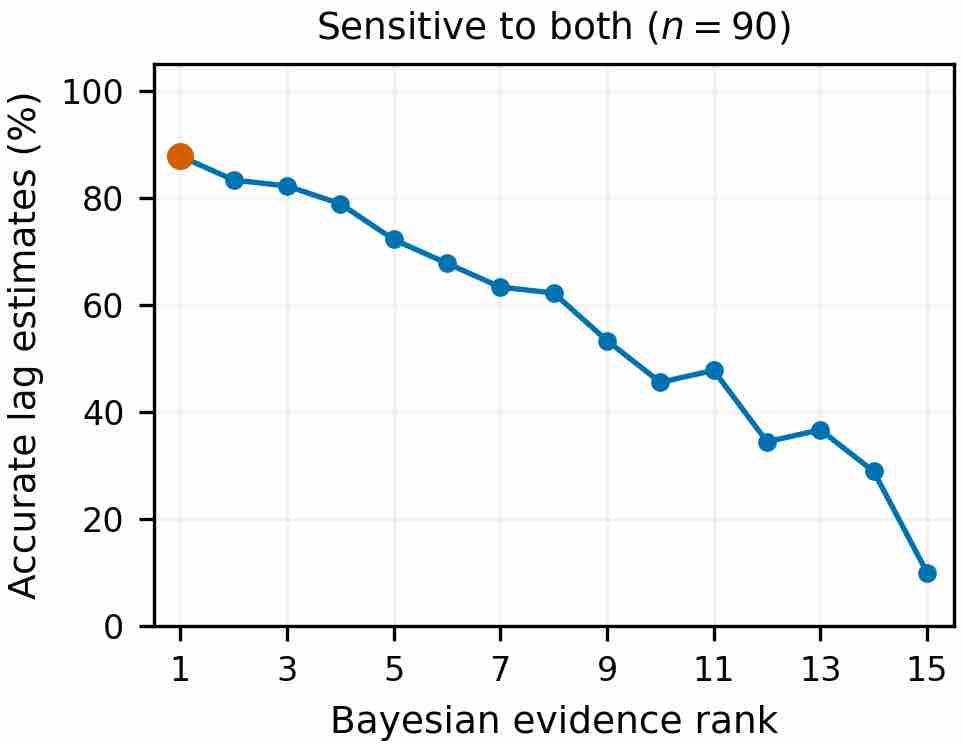}
\caption{
Proportion of accurate lag estimates by
Bayesian evidence rank among the 90 data
sets sensitive to both modeling assumptions.
Rank 1 corresponds to the model with the
highest Bayesian evidence.
A lag estimate is considered accurate if
its posterior mean is within four days of
the true mean lag.
The proportion generally decreases from
87.8\% at rank 1 to 10.0\% at rank 15.}
\label{fig:sim_result3sensitivity}
\end{center}
\end{figure}

The high accuracy of the evidence-selected lag
estimates among the data sets sensitive to both
assumptions motivates a closer investigation
of the role of Bayesian evidence in identifying
accurate lag estimates.
Specifically, we examine lag estimation accuracy
across the 15 competing models ranked according
to their Bayesian evidence.
Figure~\ref{fig:sim_result3sensitivity}
shows that the proportion of accurate lag estimates
among the 90 data sets sensitive to both modeling
assumptions generally decreases from 87.8\% for
the highest-ranked models to 10.0\% for the
lowest-ranked models.
Among the 80 data sets for which at least one
competing model yields an accurate lag estimate,
Bayesian evidence identifies such a model in
79 cases (98.8\%).
The relationship between evidence rank and
lag estimation accuracy is considerably
weaker in the other three sensitivity
categories.
These results suggest that Bayesian evidence
can be useful for identifying
accurate lag estimates when competing
modeling assumptions yield substantially
different estimates.
\\

Taken together, the simulation results highlight
the importance of distinguishing lag-estimation
accuracy, model recovery, and robustness to
modeling assumptions.
Although the first two cannot be directly assessed
in real data sets, we can quantify the sensitivity
of lag estimates to modeling assumptions and
compare the Bayesian evidence of competing models.
Examining the sensitivity measures, Bayesian
evidence, and model-specific posterior lag
distributions together may help us assess the
reliability of lag estimates and understand the
sources of disagreement among competing models.
We investigate these possibilities in the
following section using four real data sets.

\section{Real Data Analyses}\label{sec:real}

%Guided by the findings of the simulation study,
%we analyze four RM data sets
%to investigate how continuum-model and
%transfer-function assumptions affect lag
%estimation in real observations.

Guided by the findings of the simulation study, we investigate how continuum-model and transfer-function assumptions affect lag
estimation using data sets from previous broad-line RM studies. 
Unlike in the simulation study, neither the
true mean lag nor the underlying continuum model
and transfer function are known.
We therefore examine the sensitivity of lag
estimates to modeling assumptions, the marginal
posterior distributions of the mean lag, and
the Bayesian evidence of competing models.

We select four data sets obtained under different observing conditions (Table~\ref{tab:realdata})
%The four data sets are selected 
to illustrate the four sensitivity categories introduced
in Section~\ref{sec:sensitivity}.
%rather than to characterize their prevalence among AGNs.
%These example involve broad-line reverberation
%mapping under different observing conditions,
%as summarized in Table~\ref{tab:realdata}.
For each data set, we fit the same 15 competing
models considered in the simulation study.

\begin{table}[t]
\centering
\caption{
Observational properties of the four AGNs.
%considered in Section~\ref{sec:real}.
RM840 is from the SDSS-RM campaign \citep{shen2024} 
and the other objects are from the SAMP campaign
\citep{2024ApJ...962...67W}.
The continuum light curve of RM840 combines
intercalibrated observations from multiple optical bands,
with outliers removed by \citet{shen2024}.
%The baseline is measured from the earliest to the latest
%observation across the continuum and response light curves.
The median cadence is the median of consecutive observation
time differences.
%Both the baseline and median cadence are in days.
%The median cadence and median signal-to-noise ratio (S/N)
%are reported separately for each light curve.
}
\label{tab:realdata}
\setlength{\tabcolsep}{4.5pt}
\begin{tabular}{lrrrr}
\hline\hline
 & J0801 & RM840 & J1217 & J1456 \\
% & J0801+512 & RM840 & J1217+333 & J1456+380 \\
\hline
Continuum & $B$ & Merged & $B$ & $B$ \\
Response & H$\beta$ & H$\beta$ & H$\beta$ & H$\beta$ \\
\hline
Continuum baseline & (days) & (days) & (days) & (days) \\
                   & 2014.8 & 4034.9 & 2067.0 & 2041.0 \\
\hline
Number of epochs &  &  &  &  \\
\quad Continuum & 213 & 978 & 247 & 271 \\
\quad Response  & 31  & 90 & 60 & 79 \\
\hline
Median cadence & (days) & (days) & (days) & (days) \\
\quad Continuum & 5.97 & 0.94 & 4.02 & 4.00 \\
\quad Response  & 25.00 & 11.97 & 15.00 & 15.00 \\
\hline
\multicolumn{5}{l}{Median S/N} \\
\quad Continuum & 22.5 & 25.6 & 38.1 & 35.5 \\
\quad Response  & 30.0 & 49.4 & 13.0 & 23.9 \\
\hline
\end{tabular}
\end{table}

\begin{figure}
\begin{center}
\includegraphics[width=\columnwidth]
{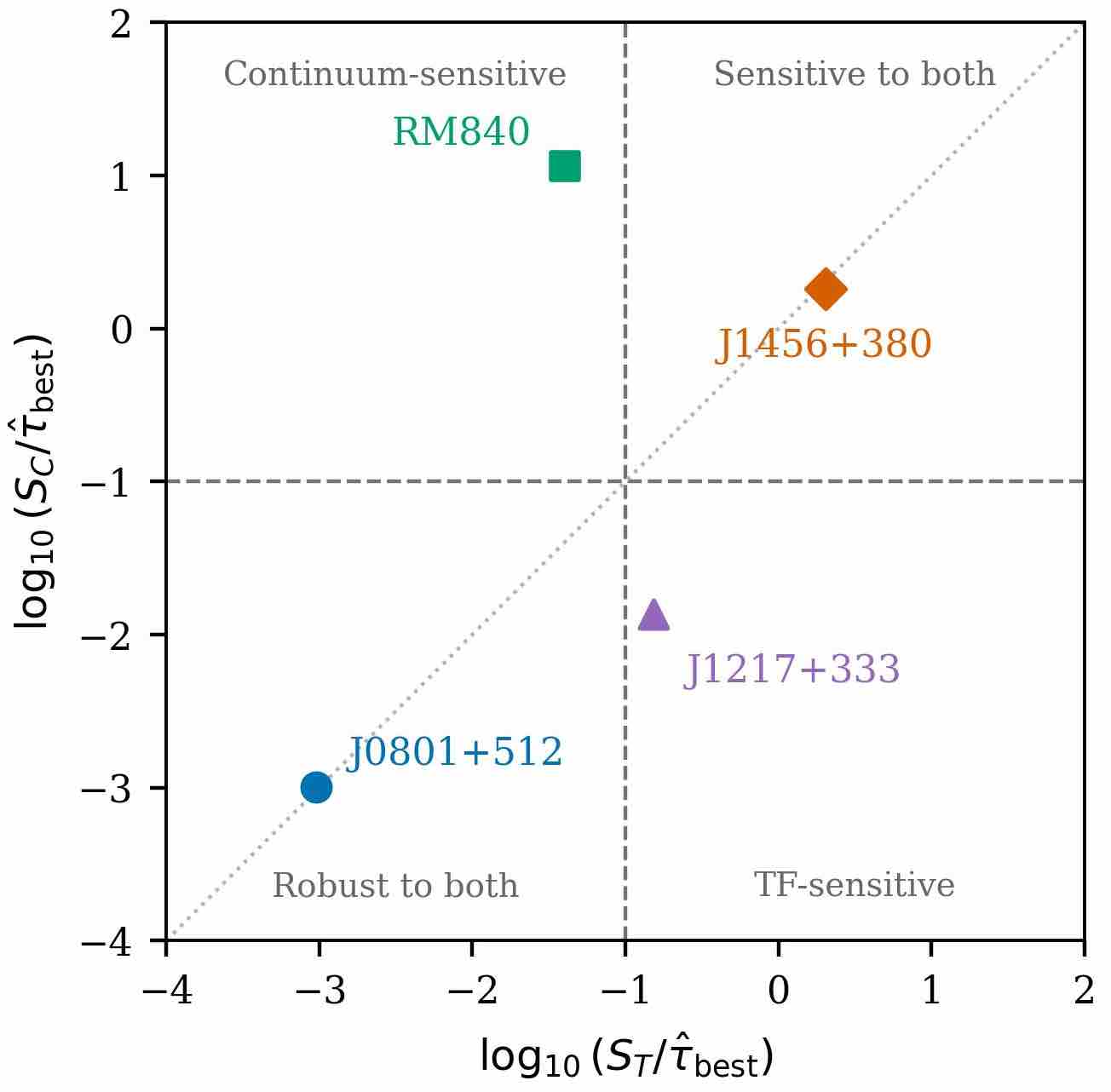}
\caption{
Sensitivity of lag estimates to continuum-model
and transfer-function assumptions for the four
selected real data sets.
The sensitivity measures $S_C$ and $S_T$
are normalized by $\hat{\tau}_{\rm best}$,
the posterior median of the mean lag under
the model with the largest Bayesian evidence.
The dashed lines indicate the 10\% sensitivity
thresholds used in the simulation study,
and the dotted diagonal indicates equal
sensitivity to the two modeling assumptions.}
\label{fig:real0result}
\end{center}
\end{figure}

In Figure~\ref{fig:real0result}, we present
%positions 
the four data sets in the sensitivity
quadrants introduced in the simulation study.
Because the true mean lag is unknown for
real data, we normalize $S_C$ and $S_T$ by
$\hat{\tau}_{\rm best}$, the posterior median
of the mean lag under the model with the
largest Bayesian evidence.
J0801+512 is robust to both modeling
assumptions, whereas RM840 and J1217+333
are sensitive primarily to continuum-model
and transfer-function assumptions,
respectively.
J1456+380 exhibits substantial sensitivity
to both modeling assumptions.
In the following subsections we examine the
distinct inferential implications of
these four sensitivity patterns.

Throughout this section, we summarize posterior
distributions of characteristic delays using
their medians and 68\% posterior credible
intervals, while retaining the posterior
mean-based sensitivity measures for the
mean lag defined in Section~\ref{sec:sensitivity}.

\subsection{Robustness to Both Modeling Assumptions}
\label{sec:real_robust}

\begin{figure}
\begin{center}
\includegraphics[width=\columnwidth]{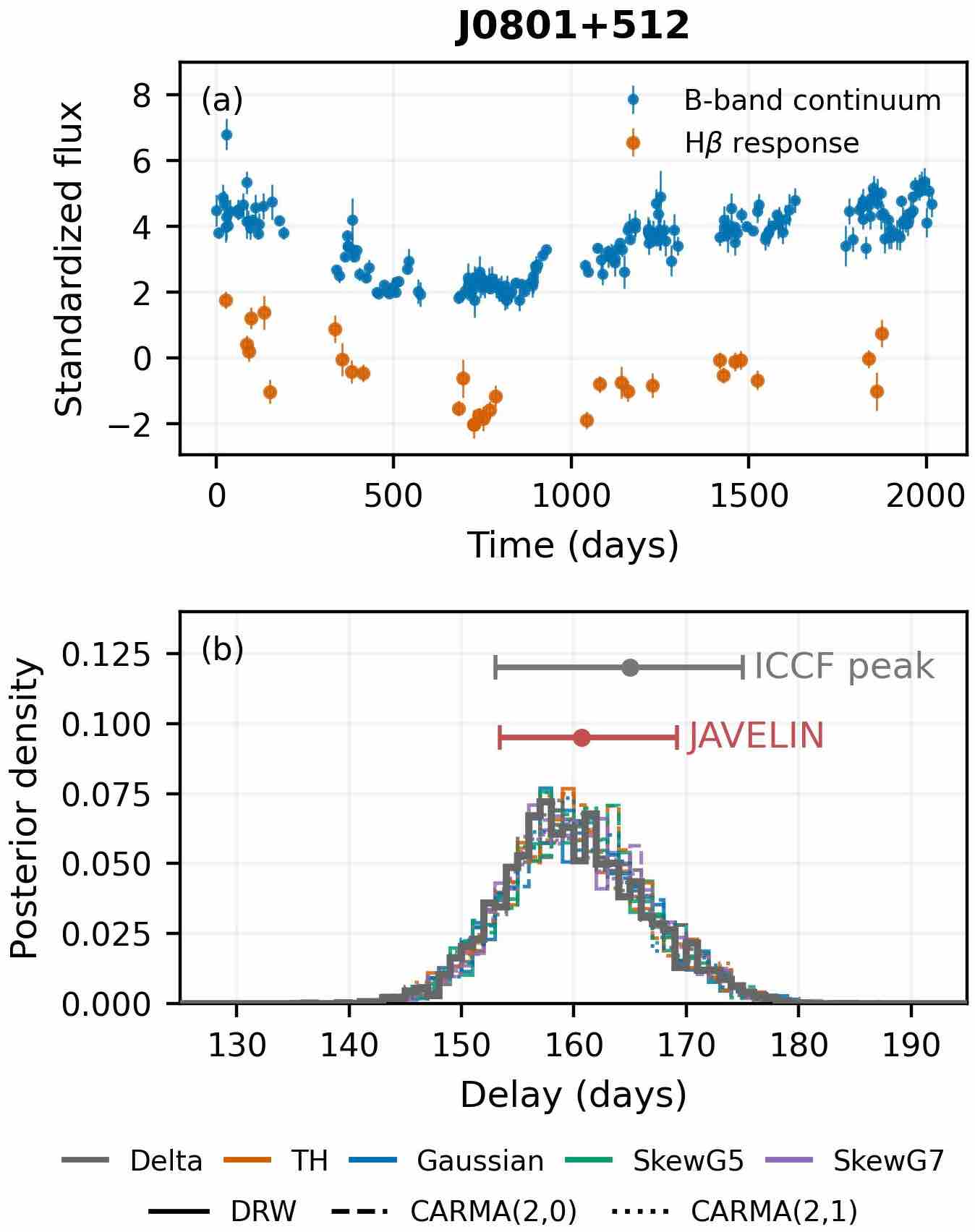}
\caption{
RM analysis of J0801+512.
(a) The observed $B$-band continuum (blue) and
H$\beta$ response light curves (orange),
with their fluxes standardized separately and
vertically shifted for visualization.
(b) The marginal posterior distributions of the
mean lag under the 15 competing models.
Colors distinguish the transfer functions,
and line styles distinguish the continuum models.
The thicker curve represents the model with
the largest Bayesian evidence.
The horizontal error bars indicate the previously
reported ICCF peak and JAVELIN lag estimates
and their associated uncertainty intervals.}
\label{fig:real1result}
\end{center}
\end{figure}

We first consider J0801+512 from the SAMP campaign
\citep{2019JKAS...52..109W,2024ApJ...962...67W} as an example for which lag
estimates are robust to both continuum-model and
transfer-function assumptions.
We present the observed data set of the target along with 
%shows the observed $B$-band continuum and H$\beta$
%response light curves, and the lower panel shows
the marginal posterior distributions of the mean
lag under the 15 competing models
in Figure~\ref{fig:real1result}.

Despite the different modeling assumptions,
the posterior distributions are remarkably similar,
with posterior median lag estimates ranging from
159.45 to 160.30 days.
The model combining the DRW continuum with the
Dirac delta transfer function yields the largest
Bayesian evidence with 
%a lag estimate of
$\hat{\tau}_{\rm best}=
159.54_{-5.57}^{+7.01}$ days, while 
the sensitivity measures $S_C$ and $S_T$ are
0.16 and 0.15 days, respectively, each corresponding
to approximately 0.1\% of $\hat{\tau}_{\rm best}$.
These sensitivities are negligible relative to
the posterior uncertainty, as reflected by the
widths of the 68\% posterior credible intervals,
ranging from 11.88 to 13.05 days, indicating 
that the choice among the 15 competing models
has little impact on either the estimated lag
or its posterior uncertainty.
The previously reported ICCF peak and JAVELIN
lag estimates of $165.0_{-12.0}^{+10.0}$ and
$160.7_{-7.3}^{+8.5}$ days, respectively
\citep{2024ApJ...962...67W}, are also consistent
with our lag estimates, as shown in
Figure~\ref{fig:real1result}(b), suggesting that the
robustness extends beyond the modeling assumptions
considered here.

\begin{figure}
\begin{center}
\includegraphics[width=0.95\columnwidth]{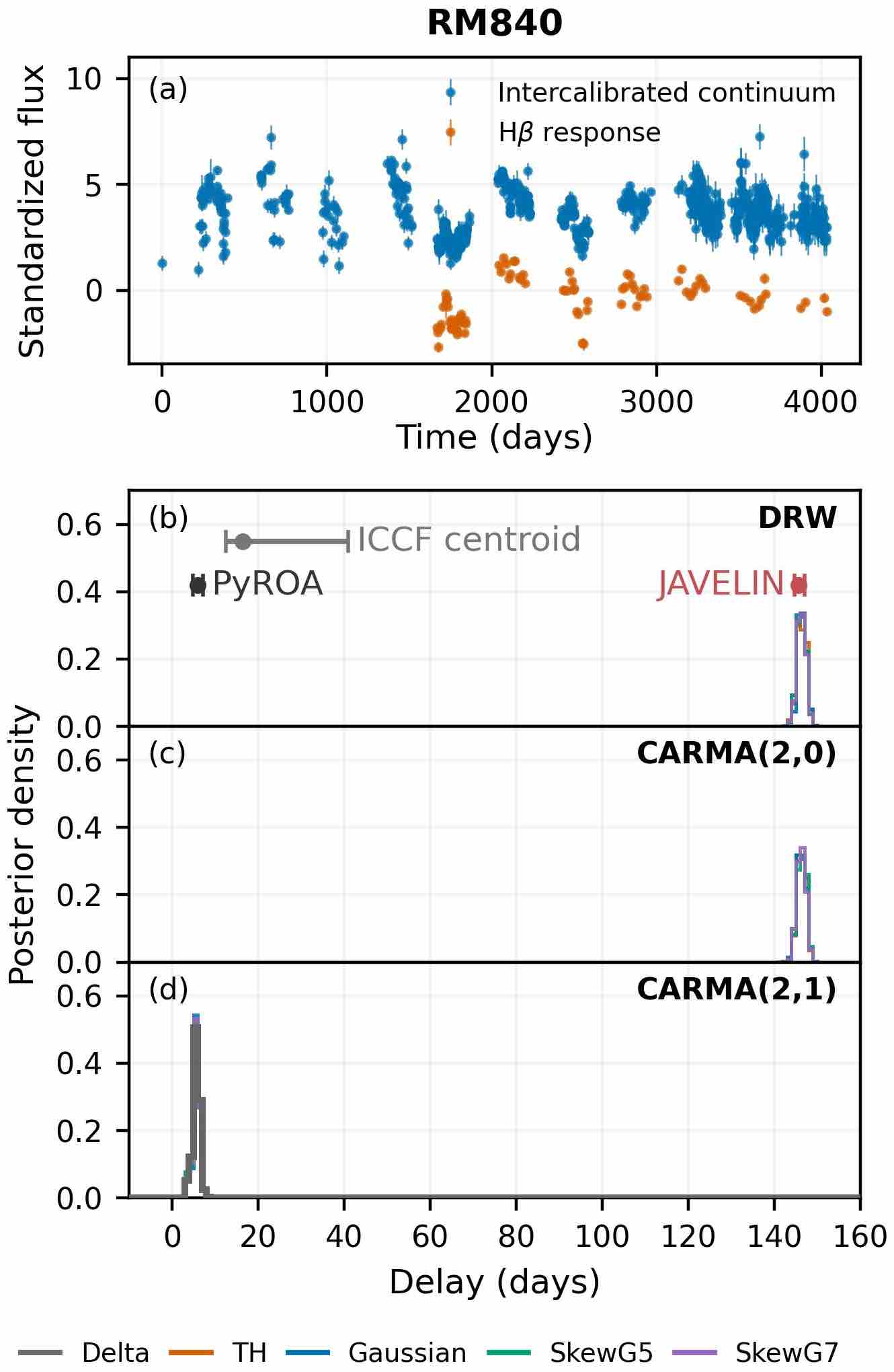}
\caption{
RM analysis of RM840.
(a) The intercalibrated continuum and H$\beta$
response light curves, with their fluxes
standardized separately and vertically shifted
for visualization.
The continuum light curve is taken from
\citet{shen2024}, with outliers already removed.
(b)--(d) The marginal posterior distributions of
the mean lag under the five transfer functions
for each of the three continuum models.
Colors distinguish the transfer functions,
and the thicker gray curve corresponds to
the model with the highest Bayesian evidence.
The horizontal error bars, shown only in panel (b)
for visual clarity, indicate the previously
reported ICCF centroid, JAVELIN, and PyROA lag
estimates and their associated uncertainty intervals.
The three posterior panels share the same
horizontal and vertical scales.}
\label{fig:real2result}
\end{center}
\end{figure}

\subsection{Sensitivity to Continuum Assumptions}
\label{sec4.2}

Our second example is RM840 from the SDSS-RM
project \citep{shen2024}, for which substantially
different H$\beta$ lag estimates have been reported
using different inferential methods.
We use the same continuum light curve as
\citet{shen2024}, with outliers already removed.
The previously reported ICCF centroid, JAVELIN,
and PyROA \citep{2021MNRAS.508.5449D} lag estimates
are $16.4_{-4.0}^{+24.6}$, $145.7_{-1.1}^{+1.3}$,
and $6.0_{-1.1}^{+1.2}$ days, respectively.

Figure~\ref{fig:real2result} shows the intercalibrated
continuum and H$\beta$ response light curves, together
with the posterior distributions of the mean lag
under the 15 competing models.
The lag estimates exhibit substantially greater
sensitivity to the continuum assumption than
to the transfer-function assumption, with
$S_C=66.19$ and $S_T=0.23$ days, corresponding
to 1148.4\% and 4.0\% of $\hat{\tau}_{\rm best}$,
respectively.
Under the DRW and CARMA(2,0) models, the posterior
distributions are concentrated around 146 days,
whereas under the CARMA(2,1) model, they are
concentrated around 6 days, regardless of the
transfer-function assumption.
Thus, changing the continuum model alone can
substantially alter the inferred lag, even when
the estimates are robust to the choice of
transfer function.

Interestingly, as shown in
Figure~\ref{fig:real2result}(b)--(d),
the posterior lag distributions
under the DRW model, including that with the
top-hat transfer function, closely agree with
the previously reported JAVELIN estimate,
whereas those under the CARMA(2,1) model
closely agree with the PyROA estimate.
Bayesian evidence favors the CARMA(2,1)+Delta
model among the 15 competing models, with a
log Bayes factor of 14.44 relative to the
best-supported DRW+Delta model.
Under the best-supported model, the posterior
median of the mean lag and its 68\% posterior
credible interval are summarized as
$5.76_{-0.94}^{+0.54}$ days.

Although the discrepancy between the previously
reported lag estimates may also reflect other
modeling and computational choices, this example
demonstrates that changing the continuum assumption
alone can produce a discrepancy of comparable
magnitude. Unlike a direct comparison of lag
estimates obtained from different inferential
methods, \texttt{SNUPENN} enables a controlled
comparison of competing model combinations and
their corresponding lag estimates within a common
inferential framework. This provides a principled
way to understand and reconcile discrepant lag
estimates by identifying the modeling assumptions
that can give rise to them and evaluating the
relative support for the competing models through
Bayesian evidence.

\subsection{Sensitivity to Transfer-Function Assumptions}
\label{sec:real_transfer}

%Our third example concerns the B-band continuum and H$\beta$ light curves of 
We present the third example, J1217+333 from
the SAMP campaign,
to illustrate how lag estimates
can vary systematically with the choice of
transfer function while remaining relatively
insensitive to the continuum-model assumption.

\begin{figure}
\begin{center}
\includegraphics[width=0.95\columnwidth]{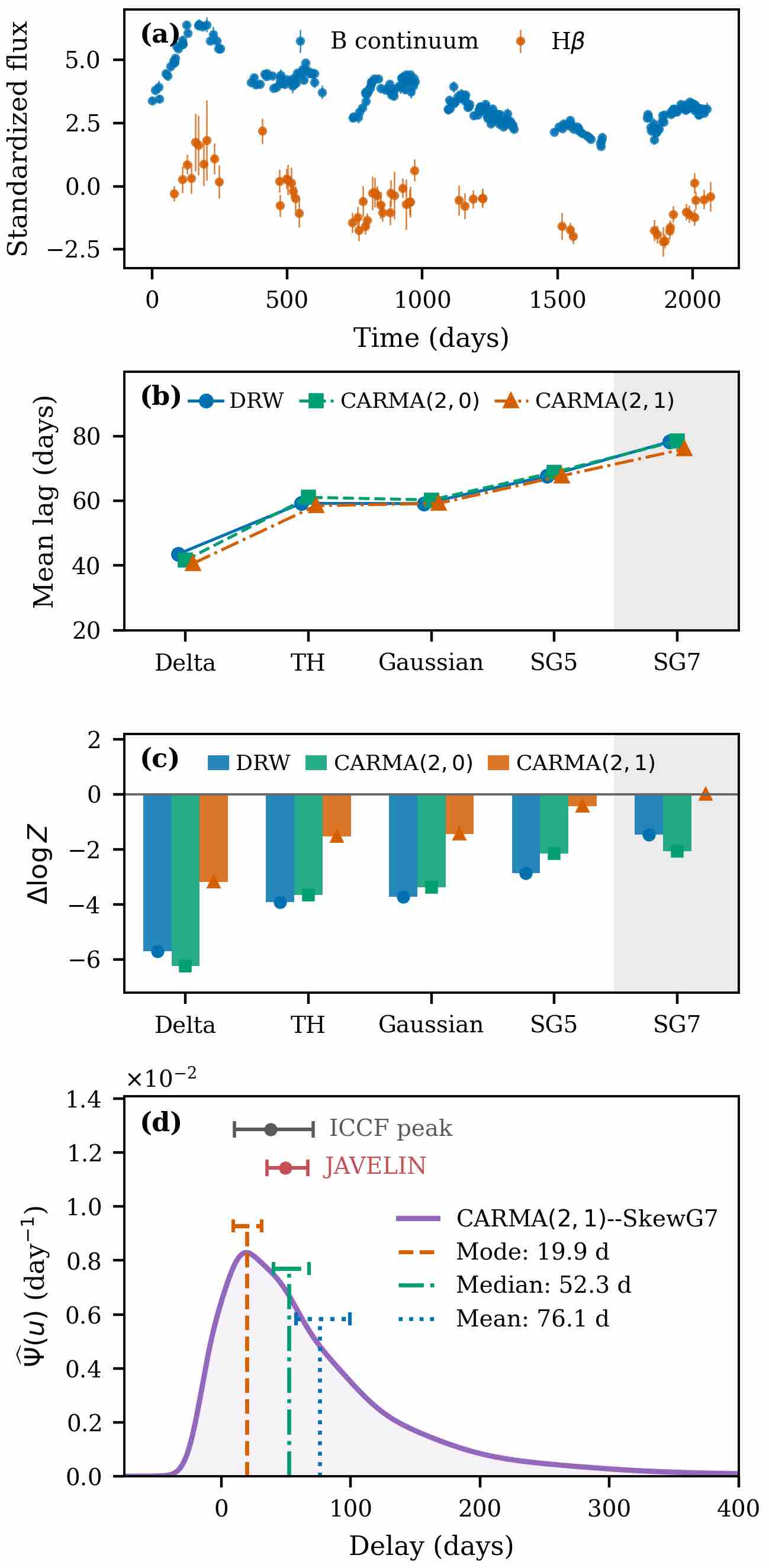}
\caption{
RM analysis of J1217+333.
(a): the observed light curves.
(b): the posterior median estimates
of the mean lag across the 15 models. 
(c): the relative log evidence.
The gray shaded regions highlight SkewG7,
which yields the highest Bayesian evidence
under each continuum model.
(d): the transfer function under
the best-supported CARMA$(2,1)$+SkewG7 model,
evaluated at the posterior median estimates
of its parameters.
The vertical lines indicate the separately
computed posterior median estimates of the
modal, median, and mean delays, and the
horizontal bars indicate their 68\% posterior
credible intervals.
The previously reported ICCF peak and JAVELIN
lag estimates and their uncertainties
\citep{2024ApJ...962...67W} are also shown.}
\label{fig:real3result}
\end{center}
\end{figure}

We obtain the sensitivity measures as
$S_C=1.03$ and $S_T=11.57$ days, corresponding
to 1.4\% and 15.2\% of
$\hat{\tau}_{\rm best}$, respectively.
In Figure~\ref{fig:real3result}
we show the observed light curves and
the posterior median estimates of the mean lag across the
15 competing models.

For each transfer function, the lag estimates
are remarkably similar across the three
continuum models.
In contrast, for each continuum model,
the lag estimates increase substantially
as we move from the delta transfer function
to the top-hat or Gaussian transfer function,
and then to SkewG5 and SkewG7.
Specifically, the posterior median estimates
of the mean lag range from 40.64 to 43.56
days under the delta transfer function
and from 76.08 to 78.57 days under SkewG7.
The nearly parallel patterns across the
three continuum models indicate that the
sensitivity to transfer-function assumptions
is largely independent of the choice of
continuum model.

As shown in Panel (c) of
Figure~\ref{fig:real3result},
the ranking of the five transfer functions
by Bayesian evidence is identical under
all three continuum models, with SkewG7
yielding the largest Bayesian evidence.
%followed by SkewG5, Gaussian, top-hat, and delta.
Although the differences in Bayesian
evidence between some competing models
are relatively small, the preference
for SkewG7 is consistent across all
three continuum models.

Under the best-supported CARMA$(2,1)$+SkewG7
model, the posterior median estimate of
the mean lag is $76.08_{-18.21}^{+23.54}$
days, which is larger than the previously
reported lag estimates, i.e.,
an ICCF peak lag of $38.0_{-27.5}^{+33.0}$ days
and a JAVELIN lag of $49.8_{-14.3}^{+17.4}$ days in the observed
frame \citep{2024ApJ...962...67W}.

The estimated transfer function shown in
panel (d) of Figure~\ref{fig:real3result}
exhibits substantial right skewness, with
posterior median estimates of the modal
and median delays of
$19.93_{-10.39}^{+11.51}$ and
$52.28_{-11.59}^{+15.80}$ days, respectively.  The median delay is close to the
previously reported JAVELIN lag estimate, while
the uncertainty interval of the ICCF peak lag
estimate encompasses both the modal and median
delay estimates. The distinction between different characteristic
delays of an asymmetric transfer function has
previously been discussed in the context of
physical BLR modeling \citep{naddaf2025}.
Our results suggest that this distinction may
also help interpret discrepancies among lag
estimates obtained using different inferential
methods.

The selection of an asymmetric transfer function
thus raises a further question: which characteristic
delay should be reported as the reverberation-mapping
lag?
For right-skewed transfer functions, the mean,
median, and modal delays can differ substantially,
providing complementary descriptions of the
same temporal response.
Apparently discrepant lag estimates may therefore
reflect different characteristic delays of the
same asymmetric temporal response.
When Bayesian evidence favors a skewed
transfer function, it may be desirable to
examine the entire estimated transfer function,
along with its modal, median, and mean delays
and their posterior uncertainties, particularly
when comparing lag estimates obtained from
different inferential methods.

\subsection{Sensitivity to Both Modeling Assumptions}
\label{sec:real_both}

Our final example is J1456+380 from
the SAMP campaign.
\citet{2024ApJ...962...67W} report substantially
different lag estimates for this object,
with an ICCF peak lag of
$58.0_{-16.5}^{+9.0}$ days and a JAVELIN
lag of $90.9_{-18.6}^{+13.6}$ days in
the observed frame.
This example illustrates how lag estimates can be
highly sensitive to both modeling assumptions,
yet become relatively consistent across continuum
models under a transfer function strongly favored
by Bayesian evidence.

\begin{figure}
\begin{center}
\includegraphics[width=\columnwidth]{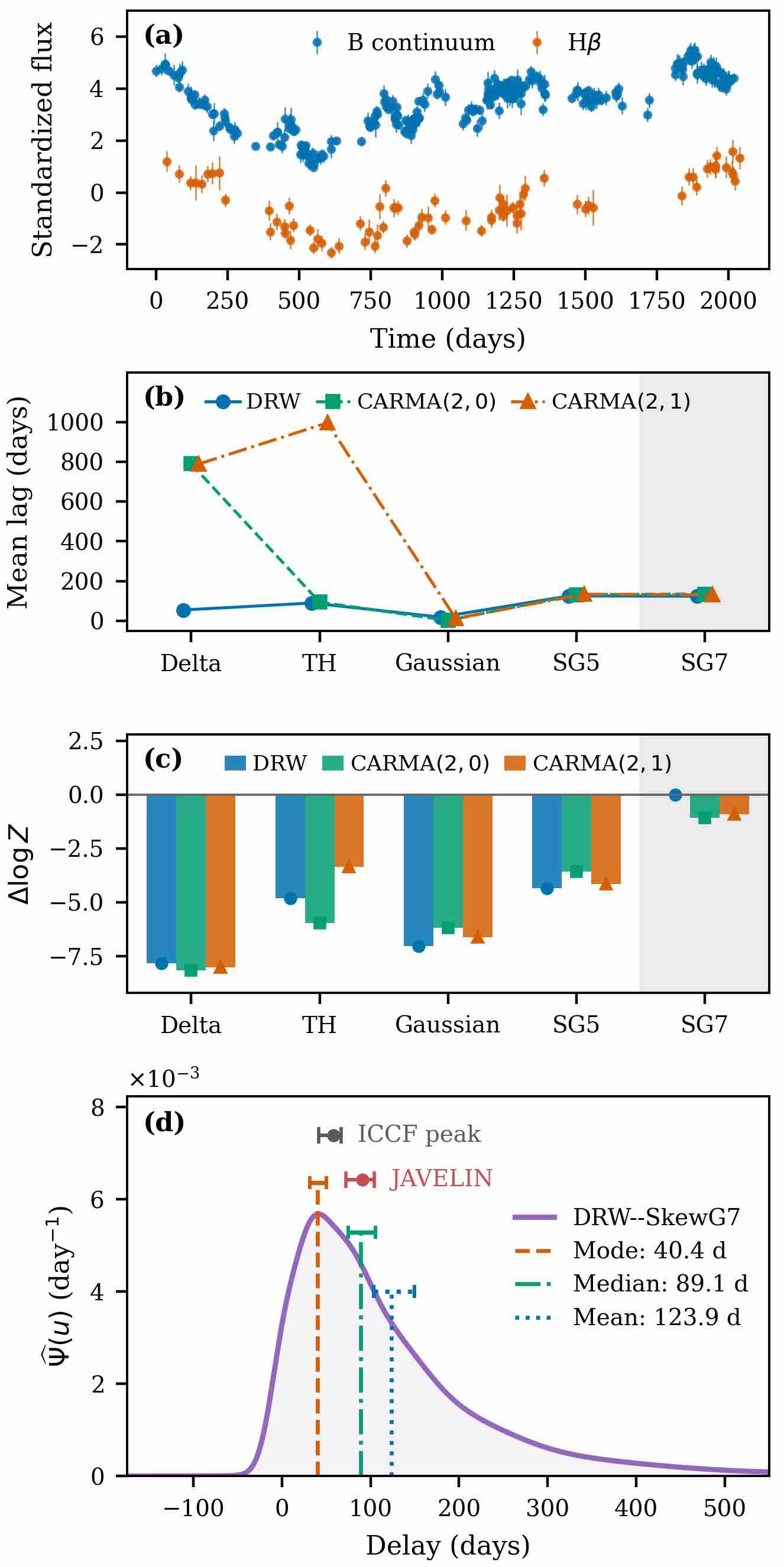}
\caption{
RM analysis of J1456+380.
(a): the observed light curves.
(b): the posterior median estimates
of the mean lag across the 15 models.
(c) the relative log evidence.
The gray shaded regions are same as Figure~\ref{fig:real3result}.
%highlight SkewG7,
%which yields the highest Bayesian evidence
%under each continuum model.
(d): the transfer function under
the best-supported DRW+SkewG7 model,
evaluated at the posterior median estimates
of its parameters.
The vertical lines are same as
Figure~\ref{fig:real3result}.
%indicate the separately
%computed posterior median estimates of the
%modal, median, and mean delays, and the
%horizontal bars indicate their 68\% posterior
%credible intervals.
The previously reported ICCF peak and JAVELIN
lag estimates and their uncertainties
\citep{2024ApJ...962...67W} are also shown.}
\label{fig:real4result}
\end{center}
\end{figure}

Among the four real data sets considered,
J1456+380 exhibits the largest sensitivity
to both modeling assumptions, with $S_C=224.95$ and $S_T=251.38$ days,
corresponding to 181.6\% and 202.9\% of
$\hat{\tau}_{\rm best}$, respectively.
As shown in panel (b) of
Figure~\ref{fig:real4result},
the posterior median estimates of the
mean lag range from 2.01 to 996.09 days
across the 15 competing models.
The lag estimates vary
substantially across the continuum models
under the delta and top-hat transfer functions,
whereas they are  similar under
each of the two right-skewed transfer functions.
Moreover, panel (c) shows that the three
SkewG7 models yield the three largest
Bayesian evidence values, with their posterior
median estimates of the mean lag ranging
from 123.88 to 134.90 days.

Under equal prior probabilities across the
15 competing models, the posterior probabilities
of the right-skewed transfer-function family
and SkewG7 alone are 97.2\% and 94.2\%,
respectively.
These results complement our simulation
findings in Figure~\ref{fig:sim_result2asym},
which suggest that Bayesian evidence can
help distinguish between symmetric and
right-skewed transfer-function families,
even when the exact generating transfer
function is not recovered.
Although the true transfer function is
unknown for J1456+380, the strong and
consistent preference for SkewG7 illustrates
the practical importance of including asymmetric
transfer functions among the competing models.

As in the preceding example, transfer-function
asymmetry provides a different perspective on
the interpretation of previously reported lag
estimates.
Under the best-supported DRW+SkewG7 model,
the posterior median estimates of the mean,
median, and modal delays are
$123.88_{-20.36}^{+25.97}$,
$89.11_{-14.45}^{+16.75}$, and
$40.42_{-8.96}^{+9.91}$ days, respectively.
These estimates and their 68\% posterior
credible intervals are shown in panel (d)
of Figure~\ref{fig:real4result}, alongside
the transfer function evaluated at the
posterior median estimates of its parameters. The previously reported
ICCF peak and JAVELIN lag estimates are
closest to our posterior median estimates
of the modal and median delays, respectively.
Although this correspondence does not imply that
ICCF peak and JAVELIN generally estimate
these particular characteristic delays,
it further illustrates how transfer-function
asymmetry may help explain apparently
discrepant lag estimates.

\section{Discussion}\label{sec:discussion}

A central finding of this work is that accurate lag
estimation, accurate model recovery, and robustness to
modeling assumptions are distinct inferential properties.
Our simulation study demonstrates that accurate lag
estimation is often possible without identifying the
generating model combination, whereas agreement among
competing models does not necessarily imply accurate
lag estimation.
Bayesian evidence can help identify models yielding
accurate lag estimates even when the estimates are
highly sensitive to modeling assumptions.
Assessing the reliability of reverberation lag estimates
may therefore benefit from examining both their sensitivity
to modeling assumptions and the relative support for
competing models.

Our real-data analyses further illustrate how
controlled comparisons of modeling assumptions
can help reconcile discrepant lag estimates.
Different continuum models can yield substantially
different lag solutions, whose relative support
can be assessed through Bayesian evidence,
while the transfer-function assumption can affect
the scientific interpretation of the inferred lag.
Previous studies based on physical BLR models have
highlighted the distinction between the mean and peak
delays of asymmetric transfer functions \citep{naddaf2025}.
Our analyses complement these studies by investigating
whether such asymmetry is supported by the observed
light curves through Bayesian model comparison and
whether it can help explain discrepancies among
previously reported lag estimates.

\subsection{Comparison with Existing Methods}
\label{sec:discussion_comparison}

The objective of the proposed framework is to isolate
the effects of continuum-model and transfer-function
assumptions rather than to evaluate the relative
performance of existing reverberation-mapping methods.
Because existing methods may also differ in other
modeling choices and computational procedures, direct
comparisons across methods do not necessarily isolate
these effects.

This distinction is particularly important when comparing
models using Bayesian evidence, which depends on the
specification of prior distributions.
As a simple illustration, consider a likelihood for a lag
parameter proportional to a Gaussian density with a mean
of 40 days and a standard deviation of two days.
Uniform priors over $[30,50]$, $[0,100]$, and $[0,1000]$
yield practically identical posterior distributions.
However, the Bayesian evidence under the third prior is
approximately 50 times smaller than that under the first
prior, corresponding to a difference of approximately
3.91 in log evidence.
Thus, substantial differences in Bayesian evidence may
arise from differences in prior specifications even when
the likelihood functions and posterior lag estimates are
essentially identical.

Differences in inferential procedures may further
complicate comparisons across existing methods.
Although different inferential strategies may offer
their own computational advantages, they introduce
additional considerations when interpreting
discrepancies in lag estimates across methods.
The proposed framework jointly infers the
continuum-model and transfer-function parameters
while keeping other modeling and computational
choices consistent across competing model combinations.
Using a common inferential procedure facilitates
comparisons of both lag estimates and Bayesian evidence.

Unlike parametric model-based approaches,
cross-correlation approaches such as the ICCF
do not explicitly specify a stochastic continuum
model or a parametric transfer function.
Although they provide useful lag estimates,
they do not directly address questions concerning
the relative support for competing parametric
descriptions of the continuum and temporal response.

The primary utility of \texttt{SNUPENN} therefore lies
in complementing existing reverberation-mapping methods
by enabling controlled comparisons of continuum-model
and transfer-function assumptions within a unified
inferential framework.
Such comparisons, together with Bayesian evidence,
provide a principled way to understand and reconcile
discrepant lag estimates and investigate their
implications for the scientific interpretation
of reverberation lags.

\subsection{Computational Considerations}
\label{sec:discussion_computation}

An important consideration in conducting controlled
comparisons of multiple model combinations is their
computational feasibility.
The proposed framework exploits closed-form covariance
functions for the joint Gaussian process representing
the continuum and response light curves.
As detailed in Appendix~\ref{appendixb}, these
covariance functions are derived for general stationary
CARMA continuum models with distinct autoregressive roots
combined with the Dirac delta, top-hat, and Gaussian-mixture
transfer functions, with the single Gaussian transfer
function arising as a special case of the Gaussian-mixture
representation.
The derivations also accommodate repeated autoregressive
roots for CARMA$(2,0)$ and CARMA$(2,1)$ processes.
Our covariance formulations extend the DRW-based
formulations of \citet{ZuEtAl2011} and \citet{li2016}
for top-hat and Gaussian-mixture transfer functions,
respectively, to general CARMA continuum processes.
The availability of closed-form covariance functions
avoids numerical integration of the transfer function
in each likelihood evaluation.
Furthermore, as detailed in Appendix~\ref{appendixc},
the regression coefficients associated with the mean
and trend functions are analytically marginalized,
reducing the dimension of the parameter space explored
by nested sampling.

\begin{table}
\centering
\caption{
Computational costs of fitting the 15 model combinations
in the simulation study in Section~\ref{sec:simulation}.
Each cell reports the median CPU time in minutes,
followed in parentheses by the number of parameters
explored by nested sampling and the median number
of likelihood evaluations in thousands.
Each median is computed over 900 model fits
spanning all generating models and observing conditions.
The numbers of live points are 250, 300, and 350
for DRW, CARMA$(2,0)$, and CARMA$(2,1)$,
respectively.}
\label{tab:computationalcost}
\setlength{\tabcolsep}{4pt}
\begin{tabular}{lrrr}
\hline\hline
 & \multicolumn{3}{c}{Continuum model} \\
\cline{2-4}
TF
 & \multicolumn{1}{c}{DRW} & \multicolumn{1}{c}{CARMA$(2,0)$} & \multicolumn{1}{c}{CARMA$(2,1)$} \\
\hline
delta
 & 0.20 (4, 11.3)
 & 0.93 (5, 17.4)
 & 1.35 (6, 23.5) \\
Top-hat
 & 0.36 (5, 14.2)
 & 2.43 (6, 22.5)
 & 3.28 (7, 29.9) \\
Gaussian
 & 0.57 (5, 14.1)
 & 2.26 (6, 22.8)
 & 3.26 (7, 30.8) \\
SkewG5
 & 3.28 (5, 14.0)
 & 6.94 (6, 22.7)
 & 9.60 (7, 30.2) \\
SkewG7
 & 5.62 (5, 14.1)
 & 18.29 (6, 22.5)
 & 24.76 (7, 30.3) \\
\hline
\end{tabular}
\end{table}

Table~\ref{tab:computationalcost} summarizes the
computational costs of the 13,500 model fits conducted
in the simulation study in Section~\ref{sec:simulation}.
All computations were performed using Python 3.10.12
on a computing server equipped with two AMD EPYC 9534
64-core processors and approximately 503 GiB of memory.
The median CPU time ranges from 0.20 minutes for
DRW+delta to 24.76 minutes for CARMA$(2,1)$+SkewG7.
For a given continuum model, the median numbers of
likelihood evaluations are remarkably similar across
the four transfer functions with nonzero width,
which have the same number of free parameters in
our simulation study.
Nevertheless, the Gaussian-mixture representations
require substantially more CPU time than the single
Gaussian transfer function.
The median CPU time per likelihood evaluation is
approximately three to six times greater for SkewG5
and seven to eleven times greater for SkewG7 than
for the single Gaussian transfer function, depending
on the continuum model.
These differences are consistent with the additional
covariance calculations required by the Gaussian-mixture
representations and illustrate the computational trade-off
associated with allowing more flexible descriptions
of asymmetric temporal responses.

Despite the availability of closed-form covariance
functions, the current implementation relies on a
Cholesky decomposition of the joint covariance matrix,
whose computational complexity is cubic in the total
number of observations.
For example, under dense sampling and high
signal-to-noise ratios, the median CPU time across
all model combinations increases from 3.82 minutes
for one observing season to 123.22 minutes for
three observing seasons.
This increase reflects both the computational cost
of individual likelihood evaluations and the
increasing number of likelihood evaluations.
Developing more scalable likelihood evaluations
would therefore facilitate applications of the
proposed framework to longer and more densely
sampled light curves.

\subsection{Future Research Directions}
\label{sec:discussion_future}

The continuum models and transfer functions considered
in this paper represent an initial collection of
competing modeling assumptions rather than an exhaustive
set of possible descriptions of AGN variability and
temporal responses.
An important direction for future methodological
development is to incorporate additional transfer-function
families motivated by physical models of responding
regions.
For example, although the transfer functions adopted
here facilitate analytically tractable covariance
calculations, they do not necessarily enforce
nonnegative delays.
Developing flexible transfer functions that respect
physical constraints while retaining computational
tractability would be a useful extension.
We envision \texttt{SNUPENN} as a framework that can
be expanded through collaborative efforts and welcome
contributions of scientifically motivated continuum
models and transfer functions to facilitate controlled
comparisons of alternative descriptions of temporal
responses.

Our simulation study considers selected parameter
configurations for the generating continuum models
and transfer functions to facilitate controlled
comparisons under different observing conditions.
The reported model recovery rates and sensitivity
patterns may therefore depend on these configurations.
Extending the simulation study to a broader range
of continuum timescales, transfer-function widths
and shapes, and mean lags would help establish
the generality of our findings.

From an astronomical perspective, an important direction
for future research is to apply the proposed framework
systematically to larger samples of AGNs, such as those
observed in the SAMP campaign \citep{2019JKAS...52..109W, 2024ApJ...962...67W}.
While the four real data sets analyzed in this paper
illustrate distinct sensitivity patterns, they do not
establish how prevalent these patterns are in the
broader AGN population.
Categorizing AGNs according to their sensitivity to
continuum-model and transfer-function assumptions
would provide an opportunity to investigate whether
different sensitivity patterns are associated with
observational conditions, inferred continuum variability
properties, characteristics of the estimated transfer
functions, or other physical properties of AGNs.
Such investigations may reveal systematic differences
among AGNs in the robustness of lag estimates,
the structure of their posterior distributions,
and the characteristics of their temporal responses
that would be difficult to identify through analyses
based on a single model combination.

It would also be worthwhile to extend the proposed
sensitivity analysis to other modeling choices,
including detrending and prior specifications,
which are held consistent across competing models
in the present study.
Ultimately, investigating sensitivity to modeling
assumptions may serve not only to assess the
robustness of reverberation lag estimates but also
to extract additional scientific information from
the temporal variability of AGNs.

\section*{Acknowledgements}

H.~Tak acknowledges partial support from the Brain Pool
Fellowship Program 2026--27 of the National Research Foundation
of Korea (RS-2026-25551883). J.-H.~Woo acknowledges support 
%from the same Brain Pool Fellowship Program (RS-2026-25551883) and
from the Basic Science Research Program through the National
Research Foundation of Korea  (RS-2026-25487266).

\software{
\texttt{SNUPENN} \citep[version 1.0.0,][]{snupenn2026},
publicly available on
\href{https://github.com/hyungsuktak/snupenn}{GitHub}
and the \href{https://pypi.org/project/snupenn/}{Python
Package Index (PyPI)}, and installable via
\texttt{pip install snupenn}.}

\appendix

%%%%%%%%%%%%%%%%%%%%%%%%%%%%%%%%%%%%%%%%%%%%%%%%%%%%%%%%%%%%%%%%%%%%%%%%%%
\section{Transfer Functions}\label{appendixa}

All five transfer-function families considered in this paper
have unit integral and mean delay $\tau$:
$$
    \int_{\mathbb{R}} \Psi(u)\,du = 1,
    \qquad
    \int_{\mathbb{R}} u\Psi(u)\,du = \tau.
$$
The parameter $\alpha$ separately controls the response amplitude.

\subsection{Symmetric Transfer Functions}

The Dirac-delta, top-hat, and Gaussian transfer functions are,
respectively, given by
$$
    \Psi_{\mathrm{D}}(u;\tau)
    = \delta(u-\tau),~~~~~
    \Psi_{\mathrm{TH}}(u;\tau, \omega)
    = \frac{1}{\omega}
    \mathbb{I}\left(\tau-\frac{\omega}{2}
    \leq u \leq \tau+\frac{\omega}{2}\right),  ~~~~~
    \Psi_{\mathrm{G}}(u;\tau,\omega)
    = \frac{1}{\sqrt{2\pi}\omega}
    \exp\left\{-\frac{(u-\tau)^2}{2\omega^2}\right\},
$$
where $\delta(\cdot)$ denotes the Dirac delta function,
$\mathbb{I}(\cdot)$ is the indicator function, and $\omega>0$.
All three transfer functions are symmetric about their mean delay
$\tau$. The parameter $\omega$ denotes the full width of the top-hat
transfer function and the standard deviation of the Gaussian
transfer function. Thus, their standard deviations are
$w/\sqrt{12}$ and $\omega$, respectively.

\subsection{Gaussian-mixture Representation}

To construct asymmetric transfer functions while retaining
analytically tractable covariance functions, we consider a
Gaussian-mixture density with $K$ components,
$$
    g_K(z;\eta)
    = \sum_{k=1}^{K}\frac{p_k}{s_k}
    \phi\left(\frac{z-m_k}{s_k}\right),
    \qquad
    p_k>0,\quad s_k>0,\quad \sum_{k=1}^{K}p_k=1,
$$
where $\phi(\cdot)$ denotes the standard normal density and
the component weights $p_k$, means $m_k$, and standard
deviations $s_k$ depend on a shape parameter $\eta$.
The mean and variance of this mixture are
$$
    M=\sum_{k=1}^{K}p_km_k,
    \qquad
    V=\sum_{k=1}^{K}p_k\left\{s_k^2+(m_k-M)^2\right\}.
$$

To parameterize the transfer function directly by its mean
$\tau$ and standard deviation $\omega$, we define
$$
    \mu_k=\tau+\frac{\omega(m_k-M)}{\sqrt{V}},
    \qquad
    \sigma_k=\frac{\omega s_k}{\sqrt{V}},
$$
and construct the transfer function as
\begin{equation}
    \Psi_K(u;\tau, \omega,\eta)
    = \sum_{k=1}^{K}\frac{p_k}{\sigma_k}
    \phi\left(\frac{u-\mu_k}{\sigma_k}\right).
    \label{eq:gaussian_mixture_tf}
\end{equation}
By construction, this transfer function has mean $\tau$
and variance $w^2$, regardless of the value of $\eta$.
Its skewness is
\begin{equation}
    \gamma_1(\eta)
    = \frac{
        \sum_{k=1}^{K}p_k
        \left\{(m_k-M)^3+3(m_k-M)s_k^2\right\}
    }{V^{3/2}},
    \label{eq:mixture_skewness}
\end{equation}
which depends only on the shape parameter $\eta$ and is
invariant to the location-scale transformation.
The single Gaussian transfer function is a special case
of Equation~\eqref{eq:gaussian_mixture_tf} with $K=1$,
$p_1=1$, $\mu_1=\tau$, and $\sigma_1=\omega$.

\subsection{Five-component Gaussian-mixture Transfer Function (SkewG5)}

To accommodate moderately right-skewed temporal responses,
we construct a five-component Gaussian-mixture family
motivated by skew-normal distributions
\citep{o1976bayes,azzalini1985class}.
The construction uses five equally spaced Gaussian components
with a common standard deviation and geometrically decreasing
weights. Specifically, the component parameters in the
unstandardized mixture are given by
$$
    p_k(q)=\frac{(1-q)q^{k-1}}{1-q^5},
    \qquad
    m_k=r(k-1),
    \qquad
    s_k=1,
    \qquad k=1,\ldots,5,
$$
where $r=1.496986729$ is the ratio of the spacing between
adjacent component means to their common standard deviation,
and $q\in[0.363216,0.5]$ is a shape parameter.

Let $\bar{j}$, $v_j$, and $c_j$ denote the first moment,
variance, and third central moment of the discrete distribution
on $\{0,1,2,3,4\}$ with probabilities $\{p_1,\ldots,p_5\}$,
respectively, i.e.,
$$
    \bar{j}=\sum_{k=1}^{5}p_k(k-1),
    \qquad
    v_j=\sum_{k=1}^{5}p_k(k-1-\bar{j})^2,
    \qquad
    c_j=\sum_{k=1}^{5}p_k(k-1-\bar{j})^3.
$$
Applying the location-scale transformation described above
yields the component means and common standard deviation,
$$
    \mu_k=\tau+r\sigma_*(k-1-\bar{j}),
    \qquad
    \sigma_*=\frac{\omega}{\sqrt{1+r^2v_j}}.
$$
The resulting transfer function is
$$
    \Psi_{\mathrm{SG5}}(u;\tau,\omega,q)
    =\sum_{k=1}^{5}\frac{p_k(q)}{\sigma_*}
    \phi\left(\frac{u-\mu_k}{\sigma_*}\right),
$$
whose mean, variance, and skewness are given by
$$
    \mathrm{E}(U)=\tau,
    \qquad
    \mathrm{Var}(U)=\omega^2,
    \qquad
    \gamma_1(q)=\frac{r^3c_j}{(1+r^2v_j)^{3/2}},
$$
where $U$ denotes a random variable with density
$\Psi_{\mathrm{SG5}}$.

This construction provides a three-parameter family of moderately
right-skewed transfer functions without requiring individual
estimation of the component weights, means, and standard deviations.
Over the admissible range of $q$, the skewness $\gamma_1(q)$
numerically decreases from approximately $0.862$ to $0.765$.
In the simulation study in Section~\ref{sec:simulation}, we fix
$q=0.5$, corresponding to a skewness of approximately $0.765$.

\subsection{Seven-component Gaussian-mixture Transfer Function (SkewG7)}

To accommodate more strongly right-skewed temporal responses,
we construct a seven-component Gaussian-mixture family
motivated by inverse-gamma distributions.
The construction is based on precomputed Gaussian-mixture
approximations at six anchor values of the inverse-gamma
shape parameter, $a_\ell\in\{4,5,6,8,10,12\}$ for
 $\ell=1,\ldots,6$.

At each anchor value, the Gaussian mixture is represented
by a 21-dimensional vector,
$$
    \boldsymbol{\zeta}(a_\ell)
    =
    \left(
        m_1,\ldots,m_7,\,
        \log s_1,\ldots,\log s_7,\,
        \lambda_1,\ldots,\lambda_7
    \right)^\top,
$$
where $m_k$ and $s_k$ denote the component means and
standard deviations, respectively, and $\lambda_k$
denotes an unnormalized log-weight. The numerical values of the 21-dimensional anchor vectors
are provided in Table~\ref{tab:skewg7_anchors}, allowing
the entire transfer-function family to be reproduced
independently of our software implementation. The six anchor values are used solely to construct a continuous
family of transfer functions through interpolation.
For any real-valued shape parameter $a\in[4,12]$, we obtain
$\boldsymbol{\zeta}(a)$ by applying shape-preserving piecewise
cubic Hermite interpolation (PCHIP) separately to each of the
21 elements of the anchor vectors.

\begin{table*}[t!]
\centering
\caption{Component parameters of the unstandardized seven-component
Gaussian mixtures at the six anchor values of the shape parameter
$a$. The component means, log-standard deviations, and unnormalized
log-weights are interpolated separately using piecewise cubic
Hermite interpolation.}
\label{tab:skewg7_anchors}
\small
\renewcommand{\arraystretch}{0.95}
\setlength{\tabcolsep}{8pt}
\begin{tabular}{crrrrrr}
\hline\hline
 & \multicolumn{6}{c}{Shape parameter $a$} \\
Parameter & 4 & 5 & 6 & 8 & 10 & 12 \\
\hline
$m_1$ & 0.381747704 & 0.428219756 & 0.463677139 & 0.515641677 & 0.552978032 & 0.581819817 \\
$m_2$ & 0.517920466 & 0.564597314 & 0.598277087 & 0.645004430 & 0.676890247 & 0.700688797 \\
$m_3$ & 0.695787202 & 0.737867881 & 0.765684810 & 0.800901940 & 0.822864257 & 0.838240868 \\
$m_4$ & 0.938959698 & 0.967770189 & 0.982736250 & 0.996238353 & 1.001355673 & 1.003309653 \\
$m_5$ & 1.288820121 & 1.288002113 & 1.277502278 & 1.251742446 & 1.228521565 & 1.209081282 \\
$m_6$ & 1.833174726 & 1.768446754 & 1.707215911 & 1.608491068 & 1.535764312 & 1.480560637 \\
$m_7$ & 2.840920773 & 2.617613098 & 2.438727898 & 2.181382787 & 2.007511268 & 1.882214738 \\
\hline
$\log s_1$ & -2.655262817 & -2.612468110 & -2.593439511 & -2.584659097 & -2.591389088 & -2.603527817 \\
$\log s_2$ & -2.296263747 & -2.278481118 & -2.278610407 & -2.298154894 & -2.325636114 & -2.354491909 \\
$\log s_3$ & -1.931495187 & -1.939053801 & -1.958603904 & -2.006526351 & -2.054321160 & -2.098569943 \\
$\log s_4$ & -1.547609142 & -1.582017184 & -1.622133506 & -1.699937427 & -1.769158427 & -1.829545962 \\
$\log s_5$ & -1.127812251 & -1.192447215 & -1.255420642 & -1.366325217 & -1.459019714 & -1.537320940 \\
$\log s_6$ & -0.636898955 & -0.739041027 & -0.829821147 & -0.980457387 & -1.100929118 & -1.200357512 \\
$\log s_7$ &  0.042238098 & -0.119317485 & -0.252525682 & -0.461770825 & -0.621921417 & -0.750623135 \\
\hline
$\lambda_1$ & -2.812381045 & -2.914921988 & -3.008812345 & -3.117796080 & -3.204865670 & -3.246807567 \\
$\lambda_2$ & -1.682108871 & -1.710583663 & -1.742463683 & -1.753902014 & -1.767291619 & -1.754090696 \\
$\lambda_3$ & -1.285304963 & -1.268742422 & -1.261409138 & -1.208336716 & -1.170187387 & -1.114553230 \\
$\lambda_4$ & -1.318665949 & -1.285349980 & -1.261810342 & -1.178952835 & -1.115464208 & -1.036921741 \\
$\lambda_5$ & -1.674450332 & -1.654932036 & -1.639777373 & -1.565608450 & -1.505422015 & -1.427568641 \\
$\lambda_6$ & -2.311226535 & -2.344529643 & -2.369392128 & -2.353503474 & -2.334204537 & -2.287348472 \\
$\lambda_7$ & -3.243281540 & -3.403719414 & -3.527517435 & -3.659903165 & -3.748005150 & -3.783093346 \\
\hline
\end{tabular}
\end{table*}

The component standard deviations and normalized weights
are then obtained as
$$
    s_k(a)=\exp\{\zeta_{7+k}(a)\},
    \qquad
    p_k(a)=
    \frac{\exp\{\zeta_{14+k}(a)\}}
    {\sum_{j=1}^{7}\exp\{\zeta_{14+j}(a)\}},
    \qquad k=1,\ldots,7,
$$
with component means $m_k(a)=\zeta_k(a)$.
Interpolating the log-standard deviations and unnormalized
log-weights ensures that the resulting component standard
deviations and weights remain positive.

Applying the location-scale transformation described above
yields
$$
    \mu_k(a)=\tau+
    \frac{\omega\{m_k(a)-M(a)\}}{\sqrt{V(a)}},
    \qquad
    \sigma_k(a)=\frac{\omega s_k(a)}{\sqrt{V(a)}}.
$$
The resulting transfer function is
$$
    \Psi_{\mathrm{SG7}}(u;\tau, \omega,a)
    =\sum_{k=1}^{7}\frac{p_k(a)}{\sigma_k(a)}
    \phi\left(\frac{u-\mu_k(a)}{\sigma_k(a)}\right),
$$
whose mean and variance are exactly $\tau$ and $\omega^2$,
respectively. Its skewness can be obtained from
Equation~\eqref{eq:mixture_skewness}.

Although motivated by inverse-gamma distributions, the resulting
transfer functions are Gaussian mixtures rather than exact
inverse-gamma densities. In particular, their support extends
over the entire real line.
Over the admissible range of $a$, the skewness $\gamma_1(a)$
numerically decreases from approximately $2.311$ to $1.293$.
In the simulation study in Section~\ref{sec:simulation}, we fix
$a=4$, corresponding to a skewness of approximately $2.311$.
Thus, SkewG7 complements SkewG5 by accommodating more strongly
right-skewed temporal responses.

\subsection{Characteristic Delays of Gaussian-mixture
Transfer Functions}

For the Gaussian-mixture transfer function in
Equation~\eqref{eq:gaussian_mixture_tf}, the mean delay
is $\tau$ by construction.
The median delay $\tau_{\mathrm{med}}$ is the unique
solution to
$$
    \sum_{k=1}^{K}p_k
    \Phi\left(\frac{\tau_{\mathrm{med}}-\mu_k}{\sigma_k}\right)
    =\frac{1}{2},
$$
where $\Phi(\cdot)$ denotes the standard normal cumulative
distribution function.
The modal delay is defined as
$$
    \tau_{\mathrm{mode}}
    =\underset{u\in\mathbb{R}}{\arg\max}\,
    \Psi_K(u;\tau,w,\eta).
$$
Any mode satisfies
$$
    \sum_{k=1}^{K}
    \frac{p_k(\mu_k-u)}{\sigma_k^3}
    \phi\left(\frac{u-\mu_k}{\sigma_k}\right)=0.
$$
These characteristic delays can be computed numerically
for each posterior draw of the transfer-function parameters,
thereby providing posterior distributions for the mean,
median, and modal delays.

Because these Gaussian-mixture transfer functions
are parameterized as location-scale families,
their median and modal delays can equivalently
be expressed as
\[
\tau_{\rm med}=\tau+\omega h_{\rm med}(\eta),\qquad
\tau_{\rm mode}=\tau+\omega h_{\rm mode}(\eta),
\]
where $h_{\rm med}(\eta)$ and $h_{\rm mode}(\eta)$
are the median and mode of the corresponding
standardized transfer function.
Evaluating these expressions for each posterior draw
provides posterior distributions for the characteristic
delays.

%%%%%%%%%%%%%%%%%%%%%%%%%%%%%%%%%%%%%%%%%%%%%%%%%%%%%%%%%%%%%%%%%%%%%%%%%%
\section{Covariance Functions}\label{appendixb}

This appendix derives the covariance functions of
the continuum and response processes under the
transfer-function families introduced in Appendix \ref{appendixa}.

\subsection{Autocovariance Function of a CARMA Process}

Consider a zero-mean stationary CARMA$(p,q)$ process satisfying
$$
    a(D)X_c(t)=b(D)\dot{W}(t),
$$
where $D$ denotes the differential operator, $\dot{W}(t)$ denotes
Gaussian white noise with intensity $\sigma^2$, and
$$
    a(z)=z^p+a_{p-1}z^{p-1}+\cdots+a_1z+a_0,
    \qquad
    b(z)=1+b_1z+\cdots+b_qz^q,
    \qquad q<p.
$$
Let $r_1,\ldots,r_p$ denote the roots of $a(z)$, all of which
are assumed to have strictly negative real parts to ensure
stationarity.

When the autoregressive roots are distinct, the autocovariance
function of the continuum process can be expressed as
\begin{equation}
    C_{cc}(h)
    \equiv \mathrm{Cov}\{X_c(t),X_c(t+h)\}
    = \sum_{j=1}^{p}c_j\exp(r_j|h|),
    \label{eq:carma_autocovariance}
\end{equation}
where
$$
    c_j
    = \sigma^2\frac{b(r_j)b(-r_j)}
    {a'(r_j)a(-r_j)}
    = \sigma^2
    \frac{b(r_j)b(-r_j)}
    {-2r_j\displaystyle\prod_{\ell\ne j}
    (r_\ell-r_j)(r_\ell+r_j)}.
$$
Although some roots and coefficients may be complex-valued,
their contributions occur in complex-conjugate pairs, ensuring
that $C_{cc}(h)$ is real-valued.

For example, the DRW process corresponds to $p=1$ and $q=0$,
with $r_1=-1/\tau_{\mathrm{DRW}}$, yielding
$$
    C_{cc}(h)
    = \frac{\sigma^2\tau_{\mathrm{DRW}}}{2}
    \exp\left(-\frac{|h|}{\tau_{\mathrm{DRW}}}\right).
$$
The covariance functions derived below exploit the linearity
of Equation~\eqref{eq:carma_autocovariance} and therefore apply
to stationary CARMA processes of arbitrary orders with
distinct autoregressive roots.

\subsection{General Covariance Structure}

By stationarity and linearity of the convolution
in Equation~\eqref{eq:convolution}, the continuum--response
cross-covariance and response autocovariance
functions are given by
\begin{align}
    C_{cr}(h)
    &\equiv \mathrm{Cov}\{X_c(t),X_r(t+h)\}
    =\alpha\int_{\mathbb{R}}\Psi(u)C_{cc}(h-u)\,du,\notag\\
    C_{rr}(h)
    &\equiv \mathrm{Cov}\{X_r(t),X_r(t+h)\}
    =\alpha^2\int_{\mathbb{R}}\int_{\mathbb{R}}
    \Psi(u)\Psi(v)C_{cc}(h+u-v)\,du\,dv.
    \notag
\end{align}
Equivalently, letting $U$ and $V$ be independent random variables
with transfer-function distribution $\Psi$, we can express
these covariance functions as
$$
    C_{cr}(h)=\alpha\,\mathrm{E}\{C_{cc}(h-U)\},
    \qquad
    C_{rr}(h)=\alpha^2\,\mathrm{E}\{C_{cc}(h+U-V)\}.
$$
Substituting Equation~\eqref{eq:carma_autocovariance} yields
\begin{equation}
    C_{cr}(h)=\alpha\sum_{j=1}^{p}c_j
    \mathrm{E}\{\exp(r_j|h-U|)\},
    \qquad
    C_{rr}(h)=\alpha^2\sum_{j=1}^{p}c_j
    \mathrm{E}\{\exp(r_j|h+U-V|)\}.
    \label{eq:general_carma_covariances}
\end{equation}
Thus, it suffices to derive the two expectations in
Equation~\eqref{eq:general_carma_covariances} for each
transfer-function family.

Given these covariance functions, the elements of the
covariance matrices in Section~\ref{sec:likelihood} are
obtained as
$$
    [K_{cc}]_{ij}=C_{cc}(t_{cj}-t_{ci}),
    \qquad
    [K_{cr}]_{ij}=C_{cr}(t_{rj}-t_{ci}),
    \qquad
    [K_{rr}]_{ij}=C_{rr}(t_{rj}-t_{ri}),
$$
with $K_{rc}=K_{cr}^{\top}$.

\subsection{Dirac-delta Transfer Function}

Under the Dirac-delta transfer function,
$\Psi(u)=\delta(u-\tau)$, both $U$ and $V$ in
Equation~\eqref{eq:general_carma_covariances} are equal to
$\tau$ almost surely.
Consequently, the covariance functions reduce to
$$
    C_{cr}(h)=\alpha C_{cc}(h-\tau)
    =\alpha\sum_{j=1}^{p}c_j\exp(r_j|h-\tau|),
    \qquad
    C_{rr}(h)=\alpha^2 C_{cc}(h)
    =\alpha^2\sum_{j=1}^{p}c_j\exp(r_j|h|).
$$
Thus, the Dirac-delta transfer function preserves the
autocovariance structure of the continuum process up to
a multiplicative factor of $\alpha^2$.

\subsection{Top-hat Transfer Function}

Under the top-hat transfer function with mean delay $\tau$
and full width $\omega$, the random variables $U$ and $V$ in
Equation~\eqref{eq:general_carma_covariances} independently
follow a uniform distribution on
$[\tau-\omega/2,\tau+\omega/2]$.

To evaluate the expectations in
Equation~\eqref{eq:general_carma_covariances}, we introduce
two auxiliary functions for an autoregressive root $r$,
\begin{equation}
    F_r(x)=\frac{\mathrm{sgn}(x)}{r}
    \left\{\exp(r|x|)-1\right\},
    \qquad
    G_r(x)=\frac{\exp(r|x|)-1-r|x|}{r^2},
    \label{eq:tophat_auxiliary}
\end{equation}
which satisfy $F_r'(x)=\exp(r|x|)$ and $G_r'(x)=F_r(x)$.

The expectation associated with the cross-covariance function
can then be evaluated as
$$
    \mathrm{E}\{\exp(r|h-U|)\}
    =\frac{1}{\omega}\int_{\tau-\omega/2}^{\tau+\omega/2}
    \exp(r|h-u|)\,du =\frac{1}{\omega}
    \left\{F_r(h-\tau+\omega/2)-F_r(h-\tau-\omega/2)\right\}.
$$
Substituting this expression into
Equation~\eqref{eq:general_carma_covariances} yields
$$
    C_{cr}(h)
    =\frac{\alpha}{\omega}\sum_{j=1}^{p}c_j
    \left\{F_{r_j}(h-\tau+\omega/2)
    -F_{r_j}(h-\tau-\omega/2)\right\}.
$$

For the response autocovariance function, applying the two
successive antiderivatives in
Equation~\eqref{eq:tophat_auxiliary} yields
\begin{align}
    \mathrm{E}\{\exp(r|h+U-V|)\}
    &=\frac{1}{\omega^2}
    \int_{\tau-\omega/2}^{\tau+\omega/2}
    \int_{\tau-\omega/2}^{\tau+\omega/2}
    \exp(r|h+u-v|)\,du\,dv =\frac{1}{\omega^2}
    \left\{G_r(h+\omega)-2G_r(h)+G_r(h-\omega)\right\}.\notag
\end{align}
Therefore, the response autocovariance function is given by
$$
    C_{rr}(h)
    =\frac{\alpha^2}{\omega^2}\sum_{j=1}^{p}c_j
    \left\{G_{r_j}(h+\omega)-2G_{r_j}(h)+G_{r_j}(h-\omega)\right\}.
$$
Note that the response autocovariance function depends on
the width $\omega$ but not on the mean delay $\tau$, because
shifting the transfer function in time does not alter the
autocovariance structure of the stationary response process.

When the continuum process is a CARMA$(1,0)$ process,
the above covariance functions reduce to those
derived by \citet{ZuEtAl2011} for the
DRW continuum model with a top-hat transfer function,
as implemented in JAVELIN.

\subsection{Gaussian-mixture Transfer Functions}

Consider the general Gaussian-mixture transfer function
introduced in Equation~\eqref{eq:gaussian_mixture_tf},
$$
    \Psi_K(u)
    =\sum_{k=1}^{K}\frac{p_k}{\sigma_k}
    \phi\left(\frac{u-\mu_k}{\sigma_k}\right),
    \qquad \sum_{k=1}^{K}p_k=1.
$$
To derive the corresponding covariance functions, we first
consider the following expectation for a Gaussian random
variable $Z\sim\mathcal{N}(d,s^2)$:
$$
    \mathcal{G}_r(d,s)
    \equiv \mathrm{E}\{\exp(r|Z|)\}.
$$
Splitting the expectation into two integrals at zero yields
$$
    \mathcal{G}_r(d,s)
    =\int_{-\infty}^{0}\exp(-rz)
    \frac{1}{s}\phi\left(\frac{z-d}{s}\right)\,dz
    +\int_{0}^{\infty}\exp(rz)
    \frac{1}{s}\phi\left(\frac{z-d}{s}\right)\,dz.
$$
Completing the square in each integral, we obtain
$$
    \mathcal{G}_r(d,s)
    =\exp\left(\frac{r^2s^2}{2}+rd\right)
    \Phi\left(\frac{d}{s}+rs\right)
    +\exp\left(\frac{r^2s^2}{2}-rd\right)
    \Phi\left(-\frac{d}{s}+rs\right),
$$
where $\Phi(\cdot)$ denotes the standard normal cumulative
distribution function, extended to complex arguments when
the autoregressive root $r$ is complex-valued.

Conditional on the $k$th mixture component,
$h-U$ follows a Gaussian distribution with mean $h-\mu_k$
and variance $\sigma_k^2$.
Consequently, the expectation associated with the
cross-covariance function is given by
$$
    \mathrm{E}\{\exp(r|h-U|)\}
    =\sum_{k=1}^{K}p_k
    \mathcal{G}_r(h-\mu_k,\sigma_k).
$$
Substituting this expression into
Equation~\eqref{eq:general_carma_covariances} yields
$$
    C_{cr}(h)
    =\alpha\sum_{j=1}^{p}c_j
    \sum_{k=1}^{K}p_k
    \mathcal{G}_{r_j}(h-\mu_k,\sigma_k).
$$

Similarly, conditional on the $k$th and $\ell$th mixture
components of $U$ and $V$, respectively, the random variable
$h+U-V$ follows a Gaussian distribution with mean
$h+\mu_k-\mu_\ell$ and variance $\sigma_k^2+\sigma_\ell^2$.
Therefore,
$$
    \mathrm{E}\{\exp(r|h+U-V|)\}
    =\sum_{k=1}^{K}\sum_{\ell=1}^{K}p_kp_\ell
    \mathcal{G}_r\left(
        h+\mu_k-\mu_\ell,
        \sqrt{\sigma_k^2+\sigma_\ell^2}
    \right),
$$
and the response autocovariance function is given by
$$
    C_{rr}(h)
    =\alpha^2\sum_{j=1}^{p}c_j
    \sum_{k=1}^{K}\sum_{\ell=1}^{K}p_kp_\ell
    \mathcal{G}_{r_j}\left(
        h+\mu_k-\mu_\ell,
        \sqrt{\sigma_k^2+\sigma_\ell^2}
    \right).
$$
When the continuum process is a CARMA$(1,0)$ process,
the above covariance functions reduce to those
derived by \citet{li2016} for the DRW continuum model
with a Gaussian-mixture transfer function, as
implemented in MICA and MICA2.

The covariance functions for the single Gaussian transfer
function follow as a special case with $K=1$, $p_1=1$,
$\mu_1=\tau$, and $\sigma_1=\omega$, yielding
$$
    C_{cr}(h)
    =\alpha\sum_{j=1}^{p}c_j
    \mathcal{G}_{r_j}(h-\tau,\omega),
    \qquad
    C_{rr}(h)
    =\alpha^2\sum_{j=1}^{p}c_j
    \mathcal{G}_{r_j}(h,\sqrt{2}\omega).
$$
The covariance functions for SkewG5 and SkewG7 are obtained
by substituting the corresponding component parameters
derived in Appendix~\ref{appendixa}, with $K=5$ and $K=7$,
respectively.

These expressions eliminate the need for numerical integration
of the transfer function in evaluating the joint Gaussian
likelihood. For a given autoregressive order $p$, the number
of component contributions to each cross-covariance and
response autocovariance evaluation increases linearly and
quadratically with $K$, respectively.
This additional computational cost is consistent with the
results reported in Section~\ref{sec:discussion_computation}.

\subsection{Extension to Repeated Autoregressive Roots}

The preceding derivations assume distinct autoregressive roots.
When an autoregressive root is repeated, the corresponding
contribution to the continuum autocovariance function takes
a polynomial--exponential form.
In particular, for a CARMA$(2,q)$ process with a repeated
autoregressive root $r=-a_1/2$, where $q\in\{0,1\}$,
the continuum autocovariance function is given by
$$
    C_{cc}(h)=(c_0+c_1|h|)\exp(r|h|),
    \label{eq:repeated_root_covariance}
$$
where
$$
    c_0=C_{cc}(0),
    \qquad
    c_1=C_{cc}'(0^+)-rC_{cc}(0).
$$
Here, $C_{cc}'(0^+)$ denotes the right derivative of the
continuum autocovariance function at zero.

To extend the covariance expressions derived above to this case,
define
$$
    A_r(h)=\mathrm{E}\{\exp(r|h-U|)\},
    \qquad
    B_r(h)=\mathrm{E}\{\exp(r|h+U-V|)\},
$$
where $U$ and $V$ are independent random variables with
transfer-function distribution $\Psi$.
Using the identity
$$
    \frac{\partial}{\partial r}\exp(r|x|)
    =|x|\exp(r|x|),
$$
we obtain
$$
    C_{cr}(h)
    =\alpha\left\{c_0 A_r(h)
    +c_1\frac{\partial A_r(h)}{\partial r}\right\},
    \qquad
    C_{rr}(h)
    =\alpha^2\left\{c_0 B_r(h)
    +c_1\frac{\partial B_r(h)}{\partial r}\right\}.
$$
Since explicit expressions for $A_r(h)$ and $B_r(h)$
are available for all transfer-function families considered
in this paper, their derivatives also yield analytic covariance
functions for the repeated-root case.
\\

For all transfer-function families considered in this paper,
the response autocovariance function is invariant to the mean
delay $\tau$, whereas the continuum--response cross-covariance
function depends on $\tau$ through a temporal shift.
This property follows from stationarity of the continuum
process and the location parameterization of the transfer
functions.

%%%%%%%%%%%%%%%%%%%%%%%%%%%%%%%%%%%%%%%%%%%%%%%%%%%%%%%%%%%%%%%%%%%%%%%%%%
\section{Analytical Marginalization of Mean-related Parameters}
\label{appendixc}

Recall that, conditional on the mean-related parameters
$\boldsymbol{\beta}$ and the remaining model parameters
$\boldsymbol{\theta}$, the combined observation vector follows
\[
\boldsymbol{x}\mid\boldsymbol{\beta},\boldsymbol{\theta},
\mathcal{M}
\sim
\mathcal{N}(H\boldsymbol{\beta},\Sigma_{\boldsymbol{\theta}}).
\]
Under the Gaussian prior
$\boldsymbol{\beta}\sim\mathcal{N}(\boldsymbol{b}_0,B_0)$,
where $B_0$ is positive definite, integrating out
$\boldsymbol{\beta}$ yields
\begin{equation}
\boldsymbol{x}\mid\boldsymbol{\theta},\mathcal{M}
\sim
\mathcal{N}\left(
H\boldsymbol{b}_0,\,
\Sigma_{\boldsymbol{\theta}}+HB_0H^\top
\right).
\label{eq:marginal_gaussian_distribution}
\end{equation}

For computational purposes, define
\[
\boldsymbol{y}=\boldsymbol{x}-H\boldsymbol{b}_0,
\qquad
A_{\boldsymbol{\theta}}
=B_0^{-1}+H^\top\Sigma_{\boldsymbol{\theta}}^{-1}H,
\qquad
\boldsymbol{v}_{\boldsymbol{\theta}}
=H^\top\Sigma_{\boldsymbol{\theta}}^{-1}\boldsymbol{y}.
\]
Completing the square with respect to $\boldsymbol{\beta}$
gives
\begin{equation}
(\boldsymbol{x}-H\boldsymbol{\beta})^\top
\Sigma_{\boldsymbol{\theta}}^{-1}
(\boldsymbol{x}-H\boldsymbol{\beta})
+(\boldsymbol{\beta}-\boldsymbol{b}_0)^\top
B_0^{-1}(\boldsymbol{\beta}-\boldsymbol{b}_0)
\nonumber=(\boldsymbol{\beta}-\boldsymbol{b}_{\boldsymbol{\theta}})^\top
A_{\boldsymbol{\theta}}
(\boldsymbol{\beta}-\boldsymbol{b}_{\boldsymbol{\theta}})
+Q_{\boldsymbol{\theta}},
\label{eq:marginal_complete_square}
\end{equation}
where
$\boldsymbol{b}_{\boldsymbol{\theta}}
=\boldsymbol{b}_0+
A_{\boldsymbol{\theta}}^{-1}
\boldsymbol{v}_{\boldsymbol{\theta}}$
and
$Q_{\boldsymbol{\theta}}
=\boldsymbol{y}^\top
\Sigma_{\boldsymbol{\theta}}^{-1}\boldsymbol{y}
-\boldsymbol{v}_{\boldsymbol{\theta}}^\top
A_{\boldsymbol{\theta}}^{-1}
\boldsymbol{v}_{\boldsymbol{\theta}}$.
Integrating the product of the likelihood and the prior
over $\boldsymbol{\beta}$ yields the marginal log-likelihood
\[
\log\tilde{g}(\boldsymbol{x}\mid\boldsymbol{\theta},\mathcal{M})
=-\frac{1}{2}\left\{
N\log(2\pi)
+\log|\Sigma_{\boldsymbol{\theta}}|
+\log|B_0|
+\log|A_{\boldsymbol{\theta}}|
+Q_{\boldsymbol{\theta}}
\right\}.
\]
This expression is equivalent to the log-density of the
Gaussian distribution in
Equation~\eqref{eq:marginal_gaussian_distribution}
by the matrix determinant lemma and the Woodbury matrix identity.

Although $\boldsymbol{\beta}$ is analytically marginalized
out before nested sampling, its posterior distribution
can be recovered by integrating the conditional posterior
\[
\boldsymbol{\beta}\mid\boldsymbol{x},
\boldsymbol{\theta},\mathcal{M}
\sim
\mathcal{N}\left(
\boldsymbol{b}_{\boldsymbol{\theta}},
A_{\boldsymbol{\theta}}^{-1}
\right),
\]
which follows from
Equation~\eqref{eq:marginal_complete_square},
over $\pi(\boldsymbol{\theta}\mid\boldsymbol{x},\mathcal{M})$.

\bibliography{reference}

\begin{thebibliography}{}
\expandafter\ifx\csname natexlab\endcsname\relax\def\natexlab#1{#1}\fi
\providecommand{\url}[1]{\href{#1}{#1}}
\providecommand{\dodoi}[1]{doi:~\href{http://doi.org/#1}{\nolinkurl{#1}}}
\providecommand{\doeprint}[1]{\href{http://ascl.net/#1}{\nolinkurl{http://ascl.net/#1}}}
\providecommand{\doarXiv}[1]{\href{https://arxiv.org/abs/#1}{\nolinkurl{https://arxiv.org/abs/#1}}}

% type= article
\bibitem[{A. Azzalini(1985)Azzalini}]{azzalini1985class}
Azzalini, A. 1985, \bibinfo{title}{A class of distributions which includes the
  normal ones,} Scand. J. Stat., 171

% type= article
\bibitem[{M.~C. {Bentz} {et~al.}(2013){Bentz}, {Denney}, {Grier}, {Barth},
  {Peterson}, {Vestergaard}, {Bennert}, {Canalizo}, {De Rosa}, {Filippenko},
  {Gates}, {Greene}, {Li}, {Malkan}, {Pogge}, {Stern}, {Treu}, \&
  {Woo}}]{BentzEtAl2013}
{Bentz}, M.~C., {Denney}, K.~D., {Grier}, C.~J., {et~al.} 2013,
  \bibinfo{title}{{The Low-luminosity End of the Radius-Luminosity Relationship
  for Active Galactic Nuclei},} \apj, 767, 149,
  \dodoi{10.1088/0004-637X/767/2/149}

% type= article
\bibitem[{R.~D. {Blandford} \& C.~F. {McKee}(1982){Blandford} \&
  {McKee}}]{Blandford1982}
{Blandford}, R.~D., \& {McKee}, C.~F. 1982, \bibinfo{title}{{Reverberation
  mapping of the emission line regions of Seyfert galaxies and quasars},} \apj,
  255, 419, \dodoi{10.1086/159843}

% type= misc
\bibitem[{J. {Buchner}(2016){Buchner}}]{2016ascl.soft06005B}
{Buchner}, J. 2016, {PyMultiNest: Python interface for MultiNest},,
  Astrophysics Source Code Library, record ascl:1606.005 \doeprint{1606.005}

% type= article
\bibitem[{E.~M. {Cackett} {et~al.}(2021){Cackett}, {Bentz}, \&
  {Kara}}]{cackett2021}
{Cackett}, E.~M., {Bentz}, M.~C., \& {Kara}, E. 2021,
  \bibinfo{title}{{Reverberation Mapping of Active Galactic Nuclei},} Nat.
  Astron., 5, 693, \dodoi{10.1038/s41550-021-01401-4}

% type= misc
\bibitem[{S. Das {et~al.}(2026)Das, Shi, Hamayouni, Tak, \& Woo}]{das2026}
Das, S., Shi, L., Hamayouni, Y., Tak, H., \& Woo, J.-H. 2026, Modeling
  Dependence Structures in Astronomical Multi-Band Time Series Data via
  Multi-Output Gaussian Processes, \doarXiv{2607.21431}

% type= article
\bibitem[{F.~R. {Donnan} {et~al.}(2021){Donnan}, {Horne}, \& {Hern{\'a}ndez
  Santisteban}}]{2021MNRAS.508.5449D}
{Donnan}, F.~R., {Horne}, K., \& {Hern{\'a}ndez Santisteban}, J.~V. 2021,
  \bibinfo{title}{{Bayesian analysis of quasar light curves with a running
  optimal average: new time delay measurements of COSMOGRAIL gravitationally
  lensed quasars},} \mnras, 508, 5449, \dodoi{10.1093/mnras/stab2832}

% type= article
\bibitem[{M.~M. Fausnaugh {et~al.}(2016)Fausnaugh, Denney, Barth, Bentz,
  Bottorff, Carini, Croxall, Rosa, Goad, Horne, Joner, Kaspi, Kim, Klimanov,
  Kochanek, Leonard, Netzer, Peterson, Schnülle, Sergeev, Vestergaard, Zheng,
  Zu, Anderson, Arévalo, Bazhaw, Borman, Boroson, Brandt, Breeveld, Brewer,
  Cackett, Crenshaw, Bontà, Lorenzo-Cáceres, Dietrich, Edelson, Efimova, Ely,
  Evans, Filippenko, Flatland, Gehrels, Geier, Gelbord, Gonzalez, Gorjian,
  Grier, Grupe, Hall, Hicks, Horenstein, Hutchison, Im, Jensen, Jones, Kaastra,
  Kelly, Kennea, Kim, Korista, Kriss, Lee, Lira, MacInnis, Manne-Nicholas,
  Mathur, McHardy, Montouri, Musso, Nazarov, Norris, Nousek, Okhmat, Pancoast,
  Papadakis, Parks, Pei, Pogge, Pott, Rafter, Rix, Saylor, Schimoia, Siegel,
  Spencer, Starkey, Sung, Teems, Treu, Turner, Uttley, Villforth, Weiss, Woo,
  Yan, \& Young}]{Fausnaugh_2016}
Fausnaugh, M.~M., Denney, K.~D., Barth, A.~J., {et~al.} 2016,
  \bibinfo{title}{SPACE TELESCOPE AND OPTICAL REVERBERATION MAPPING PROJECT.
  III. OPTICAL CONTINUUM EMISSION AND BROADBAND TIME DELAYS IN NGC 5548,} \apj,
  821, 56, \dodoi{10.3847/0004-637X/821/1/56}

% type= article
\bibitem[{F. {Feroz} {et~al.}(2009){Feroz}, {Hobson}, \&
  {Bridges}}]{2009MNRAS.398.1601F}
{Feroz}, F., {Hobson}, M.~P., \& {Bridges}, M. 2009,
  \bibinfo{title}{{MULTINEST: an efficient and robust Bayesian inference tool
  for cosmology and particle physics},} \mnras, 398, 1601,
  \dodoi{10.1111/j.1365-2966.2009.14548.x}

% type= article
\bibitem[{C.~M. Gaskell \& B.~M. Peterson(1987)Gaskell \&
  Peterson}]{GaskellPeterson1987}
Gaskell, C.~M., \& Peterson, B.~M. 1987, \bibinfo{title}{The Accuracy of
  Cross-Correlation Estimates of Quasar Emission-Line Region Sizes,} \apjs, 65,
  1, \dodoi{10.1086/191216}

% type= article
\bibitem[{Y. {Homayouni} {et~al.}(2023){Homayouni}, {De Rosa}, {Plesha},
  {Kriss}, {Barth}, {Cackett}, {Horne}, {Kara}, {Landt}, {Arav}, \&
  et~al.}]{2023ApJ...948...85H}
{Homayouni}, Y., {De Rosa}, G., {Plesha}, R., {et~al.} 2023,
  \bibinfo{title}{{AGN STORM 2. II. Ultraviolet Observations of Mrk 817 with
  the Cosmic Origins Spectrograph on the Hubble Space Telescope},} \apj, 948,
  85, \dodoi{10.3847/1538-4357/acc45a}

% type= article
\bibitem[{T. Homma \& A. Saltelli(1996)Homma \& Saltelli}]{HommaSaltelli1996}
Homma, T., \& Saltelli, A. 1996, \bibinfo{title}{Importance Measures in Global
  Sensitivity Analysis of Nonlinear Models,} Reliability Engineering \& System
  Safety, 52, 1, \dodoi{10.1016/0951-8320(96)00002-6}

% type= article
\bibitem[{K. Horne {et~al.}(2004)Horne, Peterson, Collier, \&
  Netzer}]{Horne2004}
Horne, K., Peterson, B.~M., Collier, S.~J., \& Netzer, H. 2004,
  \bibinfo{title}{Observational Requirements for High‐Fidelity Reverberation
  Mapping,} \pasp, 116, 465, \dodoi{10.1086/420755}

% type= article
\bibitem[{S. Jung \& J.-H. Woo(2026)Jung \& Woo}]{Jung_2026}
Jung, S., \& Woo, J.-H. 2026, \bibinfo{title}{Unveiling Accretion-disk
  Reverberation beneath Broad-line Region Contamination with TILDE,} \apj,
  1011, 94, \dodoi{10.3847/1538-4357/aeac1f}

% type= article
\bibitem[{R.~E. Kass \& A.~E. Raftery(1995)Kass \& Raftery}]{kass1995bayes}
Kass, R.~E., \& Raftery, A.~E. 1995, \bibinfo{title}{Bayes factors,} J. Am.
  Stat. Assoc., 90, 773

% type= article
\bibitem[{B.~C. Kelly {et~al.}(2009)Kelly, Bechtold, \&
  Siemiginowska}]{KellyEtAl2009}
Kelly, B.~C., Bechtold, J., \& Siemiginowska, A. 2009, \bibinfo{title}{{Are the
  Variations in Quasar Optical Flux Driven by Thermal Fluctuations?},} \apj,
  698, 895

% type= article
\bibitem[{B.~C. Kelly {et~al.}(2014)Kelly, Becker, Sobolewska, Siemiginowska,
  \& Uttley}]{KellyEtAl2014}
Kelly, B.~C., Becker, A.~C., Sobolewska, M., Siemiginowska, A., \& Uttley, P.
  2014, \bibinfo{title}{Flexible and Scalable Methods for Quantifying
  Stochastic Variability in the Era of Massive Time-domain Astronomical Data
  Sets,} \apj, 788, 33, \dodoi{10.1088/0004-637X/788/1/33}

% type= article
\bibitem[{I.-H. {Li} {et~al.}(2019){Li}, {Shen}, {Brandt}, {Grier}, {Hall},
  {Ho}, {Homayouni}, {Horne}, {Schneider}, {Trump}, \&
  et~al.}]{2019ApJ...884..119L}
{Li}, Jennifer, I.-H., {Shen}, Y., {Brandt}, W.~N., {et~al.} 2019,
  \bibinfo{title}{{The Sloan Digital Sky Survey Reverberation Mapping Project:
  Comparison of Lag Measurement Methods with Simulated Observations},} \apj,
  884, 119, \dodoi{10.3847/1538-4357/ab41fb}

% type= article
\bibitem[{Y.-R. Li {et~al.}(2016)Li, Wang, \& Bai}]{li2016}
Li, Y.-R., Wang, J.-M., \& Bai, J.-M. 2016, \bibinfo{title}{A Non-parametric
  Approach to Constrain the Transfer Function in Reverberation Mapping,} \apj,
  831, 206, \dodoi{10.3847/0004-637X/831/2/206}

% type= article
\bibitem[{C. MacLeod {et~al.}(2010)MacLeod, Ivezi{\'c}, Kochanek, Koz{\l}owski,
  Kelly, Bullock, Kimball, Sesar, Westman, Brooks, Gibson, Becker, \&
  de~Vries}]{MacLeodEtAl2010}
MacLeod, C., Ivezi{\'c}, {\v{Z}}., Kochanek, C., {et~al.} 2010,
  \bibinfo{title}{Modeling the Time Variability of SDSS Stripe 82 Quasars as a
  Damped Random Walk,} \apj, 721, 1014

% type= article
\bibitem[{A.~K. Mandal {et~al.}(2025)Mandal, Woo, \& Wang}]{Mandal_2025}
Mandal, A.~K., Woo, J.-H., \& Wang, S. 2025, \bibinfo{title}{The Size of the
  Continuum Emission Region and Its Scaling Relations with Active Galactic
  Nucleus Luminosity and the Broad-line Region Size,} \apj, 985, 30,
  \dodoi{10.3847/1538-4357/adc56e}

% type= article
\bibitem[{S.~W. Mangham {et~al.}(2019)Mangham, Knigge, Williams, Horne,
  Pancoast, Matthews, Long, Sim, \& Higginbottom}]{mangham2019}
Mangham, S.~W., Knigge, C., Williams, P., {et~al.} 2019, \bibinfo{title}{Do
  reverberation mapping analyses provide an accurate picture of the broad-line
  region?} \mnras, 488, 2780, \dodoi{10.1093/mnras/stz1713}

% type= article
\bibitem[{H.~G. {McDougall} {et~al.}(2026){McDougall}, {Pope}, \&
  {Davis}}]{2026PASA...43...18M}
{McDougall}, H.~G., {Pope}, B., \& {Davis}, T.~M. 2026,
  \bibinfo{title}{{LITMUS: Bayesian lag recovery in reverberation mapping with
  fast differentiable models},} \pasa, 43, e018,
  \dodoi{10.1017/pasa.2026.10149}

% type= article
\bibitem[{A.~D. {Meyer} {et~al.}(2023){Meyer}, {van Dyk}, {Tak}, \&
  {Siemiginowska}}]{meyer2023}
{Meyer}, A.~D., {van Dyk}, D.~A., {Tak}, H., \& {Siemiginowska}, A. 2023,
  \bibinfo{title}{{TD-CARMA: Painless, Accurate, and Scalable Estimates of
  Gravitational Lens Time Delays with Flexible CARMA Processes},} \apj, 950,
  37, \dodoi{10.3847/1538-4357/acbea1}

% type= book
\bibitem[{D.~C. Montgomery(2019)Montgomery}]{Montgomery2019}
Montgomery, D.~C. 2019, Design and Analysis of Experiments, 10th edn. (Wiley)

% type= article
\bibitem[{J. {Moreno} {et~al.}(2019){Moreno}, {Vogeley}, {Richards}, \&
  {Yu}}]{2019PASP..131f3001M}
{Moreno}, J., {Vogeley}, M.~S., {Richards}, G.~T., \& {Yu}, W. 2019,
  \bibinfo{title}{{Stochastic Modeling Handbook for Optical AGN Variability},}
  \pasp, 131, 063001, \dodoi{10.1088/1538-3873/ab1597}

% type= article
\bibitem[{J. Myong {et~al.}(2026)Myong, Woo, Naddaf, Czerny, \&
  Kim}]{Myong_2026}
Myong, J., Woo, J.-H., Naddaf, M.~H., Czerny, B., \& Kim, J. 2026,
  \bibinfo{title}{The Broad-line Region Size–Luminosity Relation in Active
  Galactic Nuclei Constrained by the Viewing Angle with the FRADO Model,} \apj,
  1012, 92, \dodoi{10.3847/1538-4357/aeb936}

% type= article
\bibitem[{M.~H. Naddaf {et~al.}(2025)Naddaf, Martinez-Aldama, Hutsem{\'e}kers,
  Savic, \& Czerny}]{naddaf2025}
Naddaf, M.~H., Martinez-Aldama, M.~L., Hutsem{\'e}kers, D., Savic, D., \&
  Czerny, B. 2025, \bibinfo{title}{{H}$\beta$ line shape and radius-luminosity
  relation in {2.5D FRADO},} \aap, 702, A46,
  \dodoi{10.1051/0004-6361/202555767}

% type= article
\bibitem[{A. O'hagan \& T. Leonard(1976)O'hagan \& Leonard}]{o1976bayes}
O'hagan, A., \& Leonard, T. 1976, \bibinfo{title}{Bayes estimation subject to
  uncertainty about parameter constraints,} Biometrika, 63, 201

% type= article
\bibitem[{A. Pancoast {et~al.}(2014)Pancoast, Brewer, \& Treu}]{pancoast2014}
Pancoast, A., Brewer, B.~J., \& Treu, T. 2014, \bibinfo{title}{Modelling
  reverberation mapping data -- {I}. Improved geometric and dynamical models
  and comparison with cross-correlation results,} \mnras, 445, 3055,
  \dodoi{10.1093/mnras/stu1809}

% type= article
\bibitem[{B.~M. {Peterson}(1993){Peterson}}]{Peterson1993}
{Peterson}, B.~M. 1993, \bibinfo{title}{{Reverberation Mapping of Active
  Galactic Nuclei},} \pasp, 105, 247, \dodoi{10.1086/133140}

% type= article
\bibitem[{B.~M. Peterson {et~al.}(1998)Peterson, Wanders, Horne, Collier,
  Alexander, Kaspi, \& Maoz}]{PetersonEtAl1998}
Peterson, B.~M., Wanders, I., Horne, K., {et~al.} 1998, \bibinfo{title}{On
  Uncertainties in Cross-Correlation Lags and the Reality of
  Wavelength-dependent Continuum Lags in Active Galactic Nuclei,} \pasp, 110,
  660, \dodoi{10.1086/316177}

% type= article
\bibitem[{B.~M. {Peterson} {et~al.}(2004){Peterson}, {Ferrarese}, {Gilbert},
  {Kaspi}, {Malkan}, {Maoz}, {Merritt}, {Netzer}, {Onken}, {Pogge},
  {Vestergaard}, \& {Wandel}}]{PetersonEtAl2004}
{Peterson}, B.~M., {Ferrarese}, L., {Gilbert}, K.~M., {et~al.} 2004,
  \bibinfo{title}{{Central Masses and Broad-Line Region Sizes of Active
  Galactic Nuclei. II. A Homogeneous Analysis of a Large Reverberation-Mapping
  Database},} \apj, 613, 682, \dodoi{10.1086/423269}

% type= misc
\bibitem[{I. Schmidlkofer {et~al.}(2026{\natexlab{a}})Schmidlkofer, Hu, Shi,
  Yu, \& Tak}]{schmidlkofer2026mcarma}
Schmidlkofer, I., Hu, Z., Shi, L., Yu, W., \& Tak, H. 2026{\natexlab{a}},
  Multivariate Continuous-Time Autoregressive Moving Average Processes for
  Astronomical Multiband Time Series, \doarXiv{2609.28419}

% type= misc
\bibitem[{I. Schmidlkofer {et~al.}(2026{\natexlab{b}})Schmidlkofer, Hu, Yu, \&
  Tak}]{schmidlkofer2026mcarma2}
Schmidlkofer, I., Hu, Z., Yu, W., \& Tak, H. 2026{\natexlab{b}}, Beyond the
  Damped Random Walk: Multiband AGN Variability from SDSS to Rubin LSST,
  \doarXiv{2610.14618}

% type= article
\bibitem[{Y. {Shen} {et~al.}(2024){Shen}, {Grier}, {Horne}, {Stone}, {Li},
  {Yang}, {Homayouni}, {Trump}, {Anderson}, {Brandt}, {Hall}, {Ho}, {Jiang},
  {Petitjean}, {Schneider}, {Tao}, {Donnan}, {AlSayyad}, {Bershady}, {Blanton},
  {Bizyaev}, {Bundy}, {Chen}, {Davis}, {Dawson}, {Fan}, {Greene},
  {Gr{\"o}ller}, {Guo}, {Ibarra-Medel}, {Jiang}, {Keenan}, {Kollmeier},
  {Lejoly}, {Li}, {de la Macorra}, {Moe}, {Nie}, {Rossi}, {Smith}, {Tee},
  {Weijmans}, {Xu}, {Yue}, {Zhou}, {Zhou}, \& {Zou}}]{shen2024}
{Shen}, Y., {Grier}, C.~J., {Horne}, K., {et~al.} 2024, \bibinfo{title}{{The
  Sloan Digital Sky Survey Reverberation Mapping Project: Key Results},} \apjs,
  272, 26, \dodoi{10.3847/1538-4365/ad3936}

% type= article
\bibitem[{A. Skielboe {et~al.}(2015)Skielboe, Pancoast, Treu, Park, Barth, \&
  Bentz}]{skielboe2015}
Skielboe, A., Pancoast, A., Treu, T., {et~al.} 2015,
  \bibinfo{title}{Constraints on the broad line region from regularized linear
  inversion: velocity–delay maps for five nearby active galactic nuclei,}
  \mnras, 454, 144, \dodoi{10.1093/mnras/stv1917}

% type= article
\bibitem[{J. Skilling(2006)Skilling}]{skilling2006nested}
Skilling, J. 2006, \bibinfo{title}{Nested sampling for general Bayesian
  computation,} Bayesian analysis, 1, 833

% type= article
\bibitem[{D.~A. {Starkey} {et~al.}(2023){Starkey}, {Huang}, {Horne}, \&
  {Lin}}]{2023MNRAS.519.2754S}
{Starkey}, D.~A., {Huang}, J., {Horne}, K., \& {Lin}, D. N.~C. 2023,
  \bibinfo{title}{{Rimmed and rippled accretion disc models to explain AGN
  continuum lags},} \mnras, 519, 2754, \dodoi{10.1093/mnras/stac3579}

% type= misc
\bibitem[{H. Tak(2026)Tak}]{snupenn2026}
Tak, H. 2026, {SNUPENN}: Bayesian reverberation mapping and model comparison,
  1.0.0 PyPI.
\newblock \url{https://pypi.org/project/snupenn/1.0.0/}

% type= article
\bibitem[{H. Tak {et~al.}(2018)Tak, Ghosh, \& Ellis}]{tak2018how}
Tak, H., Ghosh, S.~K., \& Ellis, J.~A. 2018, \bibinfo{title}{How proper are
  Bayesian models in the astronomical literature?} \mnras, 481, 277,
  \dodoi{10.1093/mnras/sty2326}

% type= article
\bibitem[{H. Tak {et~al.}(2017)Tak, Mandel, van Dyk, Kashyap, Meng, \&
  Siemiginowska}]{tak2017bayesian}
Tak, H., Mandel, K., van Dyk, D.~A., {et~al.} 2017, \bibinfo{title}{{Bayesian
  Estimates of Astronomical Time Delays between Gravitationally Lensed
  Stochastic Light Curves},} Ann. Appl. Stat., 11, 1309,
  \dodoi{10.1214/17-AOAS1027}

% type= article
\bibitem[{S. Wang \& J.-H. Woo(2024)Wang \& Woo}]{Wang_2024}
Wang, S., \& Woo, J.-H. 2024, \bibinfo{title}{Revisiting the Hβ
  Size–Luminosity Relation Using a Uniform Reverberation-mapping Analysis,}
  \apjs, 275, 13, \dodoi{10.3847/1538-4365/ad74f2}

% type= article
\bibitem[{J.-H. Woo {et~al.}(2026)Woo, Kim, Cho, \& Wang}]{Woo_2026}
Woo, J.-H., Kim, J., Cho, H., \& Wang, S. 2026, \bibinfo{title}{New Black Hole
  Mass Calibrations and the Fundamental Plane of the Broad-line Region Size,
  Luminosity, and Velocity,} \apj, 1003, 123, \dodoi{10.3847/1538-4357/ae6109}

% type= article
\bibitem[{J.-H. {Woo} {et~al.}(2019){Woo}, {Son}, {Gallo}, {Hodges-Kluck},
  {Jeon}, {Shin}, {Bae}, {Cho}, {Cho}, {Kang}, \& et~al.}]{2019JKAS...52..109W}
{Woo}, J.-H., {Son}, D., {Gallo}, E., {et~al.} 2019, \bibinfo{title}{{Seoul
  National University AGN Monitoring Project. I. Strategy And Sample},} J.
  Korean Astron. Soc., 52, 109, \dodoi{10.5303/JKAS.2019.52.4.109}

% type= article
\bibitem[{J.-H. {Woo} {et~al.}(2024){Woo}, {Wang}, {Rakshit}, {Cho}, {Son},
  {Bennert}, {Gallo}, {Hodges-Kluck}, {Treu}, {Barth}, \&
  et~al.}]{2024ApJ...962...67W}
{Woo}, J.-H., {Wang}, S., {Rakshit}, S., {et~al.} 2024, \bibinfo{title}{{The
  Seoul National University AGN Monitoring Project. III. H{\ensuremath{\beta}}
  Lag Measurements of 32 Luminous Active Galactic Nuclei and the
  High-luminosity End of the Size─Luminosity Relation},} \apj, 962, 67,
  \dodoi{10.3847/1538-4357/ad132f}

% type= article
\bibitem[{W. {Yu} {et~al.}(2025){Yu}, {Richards}, {Ruan}, {Vogeley}, {Bauer},
  \& {Graham}}]{2025ApJ...992..130Y}
{Yu}, W., {Richards}, G.~T., {Ruan}, J.~J., {et~al.} 2025,
  \bibinfo{title}{{Examining Active Galactic Nucleus UV/Optical Variability
  beyond the Simple Damped Random Walk. II. Insights from 22 yr Observations of
  SDSS, PS1, and ZTF},} \apj, 992, 130, \dodoi{10.3847/1538-4357/adfdd2}

% type= article
\bibitem[{W. {Yu} {et~al.}(2022){Yu}, {Richards}, {Vogeley}, {Moreno}, \&
  {Graham}}]{YuRichards2022}
{Yu}, W., {Richards}, G.~T., {Vogeley}, M.~S., {Moreno}, J., \& {Graham}, M.~J.
  2022, \bibinfo{title}{{Examining AGN UV/Optical Variability beyond the Simple
  Damped Random Walk},} \apj, 936, 132, \dodoi{10.3847/1538-4357/ac8351}

% type= article
\bibitem[{W. Yu {et~al.}(2026)Yu, Ruan, Burke, {et~al.}}]{YuEtAl2026}
Yu, W., Ruan, J.~J., Burke, C.~J., {et~al.} 2026, \bibinfo{title}{Scalable and
  Robust Multiband Modeling of AGN Light Curves in Rubin-LSST,} \apj, 998, 144,
  \dodoi{10.3847/1538-4357/ae28d3}

% type= article
\bibitem[{Z. {Yu} {et~al.}(2020){Yu}, {Kochanek}, {Peterson}, {Zu}, {Brandt},
  {Cackett}, {Fausnaugh}, \& {McHardy}}]{2020MNRAS.491.6045Y}
{Yu}, Z., {Kochanek}, C.~S., {Peterson}, B.~M., {et~al.} 2020,
  \bibinfo{title}{{On reverberation mapping lag uncertainties},} \mnras, 491,
  6045, \dodoi{10.1093/mnras/stz3464}

% type= article
\bibitem[{Y. Zu {et~al.}(2016)Zu, Kochanek, Koz{\l}owski, \&
  Peterson}]{ZuEtAl2016}
Zu, Y., Kochanek, C.~S., Koz{\l}owski, S., \& Peterson, B.~M. 2016,
  \bibinfo{title}{{APPLICATION} {OF} {STOCHASTIC} {MODELING} {TO} {ANALYSIS}
  {OF} {PHOTOMETRIC} {REVERBERATION} {MAPPING} {DATA},} \apj, 819, 122,
  \dodoi{10.3847/0004-637x/819/2/122}

% type= article
\bibitem[{Y. Zu {et~al.}(2011)Zu, Kochanek, \& Peterson}]{ZuEtAl2011}
Zu, Y., Kochanek, C.~S., \& Peterson, B.~M. 2011, \bibinfo{title}{{AN}
  {ALTERNATIVE} {APPROACH} {TO} {MEASURING} {REVERBERATION} {LAGS} {IN}
  {ACTIVE} {GALACTIC} {NUCLEI},} \apj, 735, 80,
  \dodoi{10.1088/0004-637x/735/2/80}

\end{thebibliography}
\bibliographystyle{aasjournalv7}



\end{document}